\documentclass[reprint,superscriptaddress,amsmath,amssymb,aps,prl,nofootinbib,floatfix]{revtex4-2}

\usepackage{graphicx}
\usepackage{amsthm,mathtools,bm}
\usepackage{enumitem}
\usepackage{xcolor}
\usepackage{hyperref}
\hypersetup{colorlinks=true,urlcolor=blue,linkcolor=blue,citecolor=red}

\usepackage[most]{tcolorbox}
\usepackage{tikz}
\usetikzlibrary{arrows.meta,positioning,calc,fit,backgrounds}
\usepackage{pgfplots}
\pgfplotsset{compat=1.16}
\usepackage{booktabs}
\usepackage{pifont}
\newcommand{\legsw}[2]{{\color{#1}\vrule width 2.4pt height 9pt depth 3.5pt}\colorbox{#1!8}{\rule[-1pt]{0pt}{9.5pt}\footnotesize\sffamily #2\hspace{0.9cm}}}

\definecolor{resC}{HTML}{1F4E79}  
\definecolor{asmC}{HTML}{B45F06}  
\definecolor{ideaC}{HTML}{2E7D32} 
\definecolor{ruleC}{HTML}{8A9097} 
\definecolor{symC}{HTML}{2E7D32}  
\definecolor{numC}{HTML}{1565C0}  
\definecolor{heuC}{HTML}{8E24AA}  

\tcbset{
 sidebar/.style={enhanced,breakable,boxrule=0pt,frame hidden,arc=0pt,outer arc=0pt,
   left=8pt,right=6pt,top=5pt,bottom=5pt,before skip=9pt plus 2pt,after skip=9pt plus 2pt,
   grow to left by=8pt,grow to right by=6pt,
   parbox=false},
 resultbox/.style={sidebar,colback=resC!7,borderline west={2.4pt}{0pt}{resC}},
 assumbox/.style={sidebar,colback=asmC!8,borderline west={2.4pt}{0pt}{asmC}},
 ideabox/.style={sidebar,colback=ideaC!6,borderline west={2.4pt}{0pt}{ideaC!85!black},top=4pt,bottom=4pt},
 proofrule/.style={blanker,breakable,left=9pt,borderline west={0.9pt}{0pt}{ruleC},
   before skip=6pt plus 1pt,after skip=10pt plus 2pt,parbox=false},
}

\newcommand{\MTeqDiff}{Eq.~\eqref{eq:info_error_parties}}
\newcommand{\MTeqPriv}{Eq.~\eqref{eq:private_bound_kappa}}
\newcommand{\MTeqGauss}{Eq.~\eqref{eq:GaussWorstCase}}
\newcommand{\MTeqQubit}{Eq.~\eqref{eq:bounds_eve_qubit}}
\newcommand{\MTfigCVEve}{Fig.~\ref{fig:eve}(a)}
\newcommand{\MTfigQubitEve}{Fig.~\ref{fig:eve}(b)}
\newcommand{\MTfigQubitBobs}{Fig.~\ref{fig:bobs}(a)}
\newcommand{\MTfigCVBobs}{Fig.~\ref{fig:bobs}(b)}
\newcommand{\repoURL}{\href{https://doi.org/10.5281/zenodo.25202009}{doi:10.5281/zenodo.25202009}}

\newcommand{\inwords}[1]{\par\smallskip\noindent{\normalfont\small\textbf{\sffamily\textcolor{resC}{In words.}}\ #1\par}}

\newtcolorbox{idea}[1][Proof idea]{ideabox,fontupper=\small,
  before upper={\textbf{\sffamily\textcolor{ideaC!85!black}{#1.}}\ }}

\newtcolorbox{standing}[1]{assumbox,fontupper=\small,
  before upper={\textbf{\sffamily\textcolor{asmC}{#1}}\par\smallskip}}

\newtcbox{\stagbox}[1]{on line,arc=1.5pt,outer arc=1.5pt,colback=#1!10,colframe=#1!75!black,
  boxrule=0.35pt,boxsep=0pt,left=2.5pt,right=2.5pt,top=1.6pt,bottom=1.6pt}
\newcommand{\stag}[2]{\stagbox{#1}{\normalfont\sffamily\bfseries\fontsize{6}{7}\selectfont\textcolor{#1!70!black}{#2}}}
\newcommand{\tagknown}{\stag{ruleC}{KNOWN}}
\newcommand{\tagcond}[1]{\stag{asmC}{CONDITIONAL: #1}}
\newcommand{\tagsketch}{\stag{heuC}{SKETCH}}
\newcommand{\tagheur}{\stag{heuC}{HEURISTIC}}
\newcommand{\tagorder}{\stag{heuC}{LEADING ORDER}}

\newcommand{\lab}[2]{\overset{\textsf{\tiny\textcolor{resC}{(#1)}}}{#2}}
\newcommand{\labref}[1]{\textsf{\small\textcolor{resC}{(#1)}}}

\newlength{\mckx}
\AtBeginDocument{\setlength{\mckx}{\dimexpr 1in+\hoffset+\oddsidemargin+\textwidth+9pt\relax}}
\newcommand{\mcA}[1]{\hyperlink{chk:A#1}{\textcolor{symC}{\ding{51}\,A#1}}}
\newcommand{\mcN}[1]{\hyperlink{chk:N#1}{\textcolor{numC}{\ding{51}\,N#1}}}
\newcommand{\mck}[1]{\tikz[remember picture,overlay,baseline=0pt]{%
  \node[anchor=west,inner sep=0pt,align=left,font=\sffamily\fontsize{6}{7.5}\selectfont]
  at ($(current page.west |- 0,0)+(\mckx,0.5ex)$) {#1};}}
\newcommand{\chkrow}[4]{\leavevmode\hypertarget{chk:#1}{}\textsf{\textbf{#1}} & #2 & #3 & {\scriptsize #4}}

\tikzset{
 dep/.style={draw=black!55,rounded corners=2pt,fill=white,font=\sffamily\scriptsize,align=center,
   inner sep=3pt,text width=2.45cm,minimum height=0.8cm},
 depmain/.style={dep,draw=resC,fill=resC!9,line width=0.9pt},
 depext/.style={dep,dashed,fill=black!4},
 depout/.style={dep,draw=ideaC!80!black,fill=ideaC!8},
 darr/.style={-{Stealth[length=4.5pt]},black!65,line width=0.55pt,rounded corners=3pt},
 qline/.style={line width=0.7pt},
 cline/.style={double,double distance=1pt,line width=0.4pt},
 gate/.style={draw,fill=white,font=\sffamily\scriptsize,inner sep=3pt,minimum height=0.55cm,align=center},
 det/.style={draw,fill=black!8,font=\sffamily\scriptsize,inner sep=3pt,minimum height=0.55cm,rounded corners=4pt},
}

\makeatletter
\newenvironment{herefig}{\par\addvspace{10pt}\noindent\begin{minipage}{\textwidth}\centering\def\@captype{figure}}{\end{minipage}\par\addvspace{10pt}}
\newenvironment{heretab}{\par\addvspace{10pt}\noindent\begin{minipage}{\textwidth}\centering\def\@captype{table}%
  \let\sm@startpbox\@startpbox\def\@startpbox##1{\sm@startpbox{##1}\rightskip\z@ plus 3em\relax}}{\end{minipage}\par\addvspace{10pt}}
\makeatother

\newcommand{\R}{\mathbb R}
\newcommand{\Z}{\mathbb Z}
\newcommand{\E}{\mathbb E}
\newcommand{\1}{\mathbb I}
\newcommand{\bTheta}{\bm\Theta}
\newcommand{\btheta}{\bm\theta}
\newcommand{\bu}{\bm u}
\newcommand{\bU}{\bm U}
\newcommand{\bv}{\bm v}
\providecommand{\bell}{}\renewcommand{\bell}{\bm\ell}
\newcommand{\bt}{\bm t}

\newcommand{\bz}{\bm z}
\newcommand{\bb}{\bm b}

\newcommand{\bx}{\bm x}
\newcommand{\by}{\bm y}
\newcommand{\br}{\bm r}
\newcommand{\bxi}{\bm\xi}
\newcommand{\bphi}{\bm\phi}
\newcommand{\bdelta}{\bm\delta}

\newcommand{\bzero}{\bm 0}
\newcommand{\Tr}{\operatorname{Tr}}
\newcommand{\Cov}{\operatorname{Cov}}
\newcommand{\Var}{\operatorname{Var}}
\newcommand{\diag}{\operatorname{diag}}
\newcommand{\ket}[1]{\lvert #1\rangle}
\newcommand{\bra}[1]{\langle #1\rvert}
\newcommand{\braket}[2]{\langle #1\vert #2\rangle}

\newcommand{\proj}[1]{\lvert #1\rangle\!\langle #1\rvert}
\newcommand{\Iacc}{I^{\rm acc}}
\newcommand{\SG}{S_{\rm G}}
\newcommand{\rhoG}{\rho_{\rm G}}
\newcommand{\cL}{\mathcal L}
\newcommand{\cJ}{\mathcal J}
\newcommand{\cC}{\mathcal C}
\newcommand{\cN}{\mathcal N}
\newcommand{\cH}{\mathcal H}
\newcommand{\cD}{\mathcal D}
\newcommand{\cX}{\mathcal X}
\newcommand{\cY}{\mathcal Y}

\newcommand{\cst}[1]{\rho_{A|#1}}
\newcommand{\tp}{^{\mathsf T}}
\newcommand{\TV}{\mathrm{TV}}
\newcommand{\optfig}[2][0.6\linewidth]{\IfFileExists{#2}{\includegraphics[width=#1]{#2}}{\fbox{\parbox{0.6\linewidth}{\centering\small [figure file \texttt{\detokenize{#2}} not found]}}}}

\theoremstyle{plain}
\newtheorem{theorem}{Theorem}[section]
\newtheorem{lemma}[theorem]{Lemma}
\newtheorem{proposition}[theorem]{Proposition}
\newtheorem{corollary}[theorem]{Corollary}
\theoremstyle{definition}
\newtheorem{definition}[theorem]{Definition}
\newtheorem{assumption}[theorem]{Assumption}
\theoremstyle{remark}
\newtheorem{remark}[theorem]{Remark}

\theoremstyle{plain}
\newtheorem{mainthm}[theorem]{Theorem}
\newtheorem{mainlem}[theorem]{Lemma}
\newtheorem{mainprop}[theorem]{Proposition}
\newtheorem{maincor}[theorem]{Corollary}
\tcolorboxenvironment{mainthm}{resultbox}
\tcolorboxenvironment{mainlem}{resultbox}
\tcolorboxenvironment{mainprop}{resultbox}
\tcolorboxenvironment{maincor}{resultbox}
\tcolorboxenvironment{assumption}{assumbox}
\tcolorboxenvironment{proof}{proofrule}

\begin{document}

\title{Information bounds on private quantum sensing}

\author{Matteo Rosati}
\affiliation{Dipartimento di Ingegneria Civile, Informatica e delle Tecnologie Aeronautiche, Universit\`a degli Studi Roma Tre, Via della Vasca Navale 79, 00146 Rome, Italy}

\author{Marco Barbieri}
\affiliation{Dipartimento di Scienze, Universit\`a degli Studi Roma Tre, Via della Vasca Navale 84, 00146 Rome, Italy}
\affiliation{Istituto Nazionale di Ottica - CNR  (CNR-INO), Via Nello Carrara 1, Sesto F.no 50019, Italy}
\affiliation{INFN, Sezione di Roma Tre, Via Della Vasca Navale 84, 00146 Roma, Italy}

\begin{abstract}
Efforts towards understanding private network quantum sensing are hindered by the lack of a shared conceptual framework between quantum metrology and quantum communications. Here we show that the exponential of the difference of the information held by 
an eavesdropper and that of the legitimate users bounds the ratio between their estimation errors. The metrological performance is thus evaluated in terms akin to a secret-key rate. Thanks to the general applicability of our method, we evaluate the bound for qubit and continuous-variable sensor networks using check-round data alone; we show that Gaussian attacks are optimal in the latter case, and also limit what untrusted nodes can learn.
\end{abstract}

\maketitle

{\it Introduction}--The success of quantum information science resides in its interpretation of physical processes through the lens of the exchange of information~\cite{nChuangBOOK}. This has established a common framework for operations as different in their physics as the propagation of a photon in a fiber and the manipulation of the energy levels of an atom, now conceived as the communication of quantum bits and their processing, respectively. Owing to this shared ground, hybrid and synergic solutions have emerged embracing elements from disparate subfields, with blind quantum computation~\cite{Barz2012,Fitzsimons2017,Polacchi23} and digital quantum simulation~\cite{Lanyon11,Barends15,Martinez16,Smith2019,Fauseweh2024} being outstanding examples.

By contrast, quantum sensing has enjoyed so far a lesser degree of integration with other quantum technologies, but a stimulating challenge is emerging from distributed sensing. It is thus natural to ask to what extent methods from quantum communications can ensure privacy of quantum sensing tasks, in the perspective of versatile and diffused quantum networks enabling integrated sensing and communication~\cite{Hassani2024,Kianvash2025a,Alushi2025,Rosati2026,laurentpuig2026,Spencer2026,Ho2024,He2024,Bizzarri2025a,Moore2025,Shettell22,Yin2020,Takeuchi2019,Huang2019a,Rosati2021,Cacioppo2021a,Ahmadipour2024a}. This comes with its own challenges, due to their different approaches dictated by distinct needs: more informational-theoretical for communications with the aim of security; more physics-inspired in sensing with the aim of assessing precision and resources. Their differences translates into the commonplace use of separate figures for the information exchange. Quantum communications normally adopt Shannon or Von Neumann entropy at its basis, whereas the standard tool for metrology is the Fisher information. The two can be related via quantum information geometry~\cite{BraunsteinCaves1994,Amari2007,Hayashi2017a}, but the link does not immediately translate into an operational connection between different tasks~\cite{Shettell22,Bizzarri2025a}.
An effort has thus started in reinterpreting quantum sensing in terms of more conventional informational figures~\cite{Hall2012,Maccone2017,Gorecki2025,Caruccio26}. This has been rewarded with novel insight in metrology, especially in the nonlinear regime~\cite{Hall2012a} and within the paradigm of global estimation~\cite{Gorecki2025}, as opposed to the ordinary local case. 

\begin{figure}[b]
    \centering
    \includegraphics[width=0.65\columnwidth]{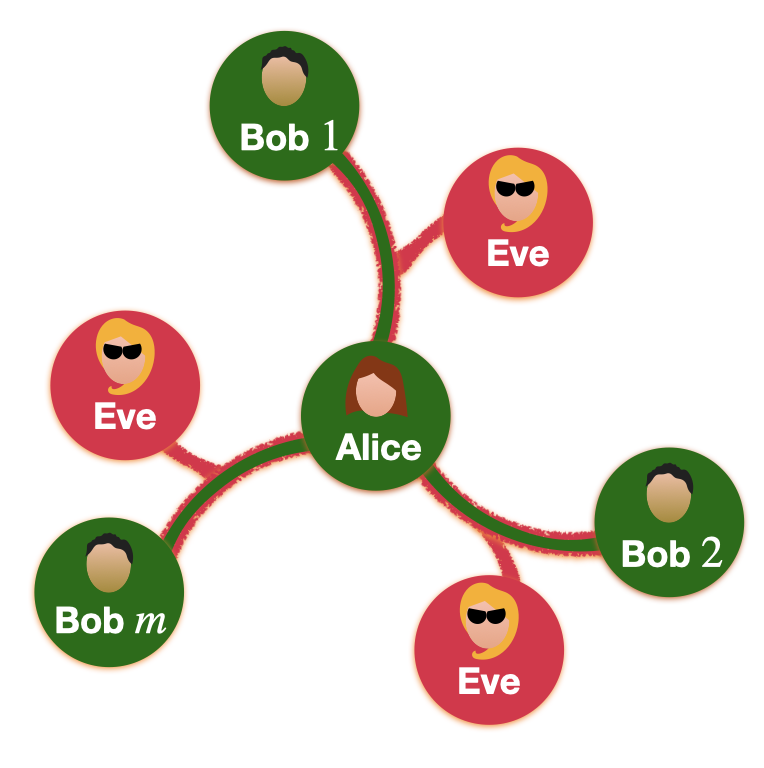}
    \caption{General scheme of the network with a central node Alice, $m$ peripheral legitimate users Bobs, and an eavesdropper Eve, accessing all classical and quantum communication channels.}
    \label{fig:scheme}
\end{figure}

In this work, we establish new informational bounds on the measurement precision that extend those capabilities in the direction of sensing by private quantum remote resources (SPQR). While the topic has recently received intense scrutiny~\cite{Hassani2024,Kianvash2025a,Alushi2025,Rosati2026,Ho2024,He2024,Bizzarri2025a,Moore2025,Shettell22,Yin2020,Takeuchi2019,Huang2019a,Rosati2021,laurentpuig2026,Spencer2026}, these investigations have suffered from said distinction between informational and metrological figures of merit. Our results contribute to a unified vision for the two disciplines, and now allow to adopt methods and ideas from communication to draw useful comparisons between the precision achieved by legitimate users and that achievable by mischievous intruders.  

We apply our general methods to two SPQR cases of interest: distributed sensing with qubits and with continuous-variable Gaussian (CVG) systems. Thanks to our methods, in the CVG case we show that Gaussian attacks are
optimal for the eavesdropper, so that privacy certified from the measured
covariance matrix holds against arbitrary, possibly non-Gaussian, collective attacks.  Surprisingly, we show that the same tools also bound the attainable precision of a network's legitimate users, thus providing a unified approach to sensing privacy. Finally, our framework  incorporates naturally the Bayesian approach to metrology, allowing to include prior and updated knowledge in the analysis, and to draw useful asymptotic comparisons with the pointwise approach. We anticipate that further progress in SPQR will be brought about by the availability of these tools.

{\it Information-theoretic bounds on precision}--Our analysis starts with a quantum state $\rho(\btheta)$, where $\btheta\in\R^d$ is the vector of values taken by the parameters, i.e., a random variable $\bTheta$, in a realization of the experiment. This task is shared among a number of parties, including legal users and eavesdropper, and we assume that classical information $C$ is publicly available.  Furthermore, each party $i$ gets the classical information $X_i$ upon performing a measurement on their subsystem $\rho_i(\btheta)$.  Conditioned on $C$, the Bayesian minimum posterior-error
covariance for the parameters $\bTheta$ is $\bar\Sigma(\bTheta| C) :=\mathbb E_c\!\left[\Cov(\bTheta| C=c)\right]$, with $\Cov(\bTheta| C=c)$ the conditional covariance for $C=c$; the conditional-mean estimator attains $\bar\Sigma$. Its error volume is defined as $V(\bTheta| C)
 :=\det\!\left(\bar\Sigma(\bTheta| C)\right)^{1/d},$ yielding the ordinary Bayesian minimum mean-square-error (MMSE) for $d=1$, and the per-parameter MMSE for $d>1$ and isotropic covariance, $\bar\Sigma\propto \1$.  Given a prior distribution for $\bTheta$, we can calculate its conditional entropy $H(\bTheta|C)$ and define its entropy power as $N(\bTheta| C)
 := \exp\!\left(\frac{2}{d}H(\bTheta| C)\right)/(2\pi e)$; this quantifies the width of the distribution and coincides with the variance for a normal density.

We recall, in our setting, the established result on information-error conversion~\cite{CoverThomasBook,Hall2012a,Gorecki2025} stating that for any party $i$ it holds  $V(\bTheta| C,X_i) \geq  N(\bTheta| C) \exp\left(-\frac2d I(\bTheta:X_i|C)\right)$.
Here $I(\bTheta:X_i|C)$ is the mutual information between the parameters $\bTheta$ and the classical variable $X_i$, conditioned on the information $C$. This relation can be interpreted loosely as an update of the uncertainty following the measurement result $X_i$. Then, expressing the entropy power $N(\bTheta|C)$ in terms of the information available to another party $X_j$, we can establish that, for any two parties $i$ and $j$, it holds
\begin{equation}\label{eq:info_error_parties}
    V(\bTheta| C,X_i) \geq N(\bTheta | C,X_j)\, e^{\frac2d [I(\bTheta:X_j| C) -I(\bTheta:X_i| C)]}.
\end{equation}
Note that the information difference in \eqref{eq:info_error_parties} can be equivalently computed jointly with $C$ rather than conditionally on it, since by the chain rule both terms then acquire the same contribution $I(\bTheta:C)$.

We now consider a network in which several legitimate users, a hub Alice and peripheral nodes Bobs, collaborate to provide Alice with an estimate of $\bTheta$, but the operation is hampered by the presence of an eavesdropper Eve (Fig.~\ref{fig:scheme}). For this context, we can make use of \eqref{eq:info_error_parties} to demonstrate our central result. Let $C$ be the public information made available by the Bobs, $X_A, X_E$ be Alice's and Eve's classical random variables upon measurement of their quantum states, and let $M_E$ represent Eve's POVM whose outcome produces $X_E$. Define Eve's accessible information ${I_E^{\rm acc}(\bTheta| C)}:=\sup_{M_E} {I(\bTheta : X_E| C)}$ and minimum error volume $ V_E^{\min}(\bTheta|C):=\min_{M_E}  V(\bTheta | C, X_E)$, where the maximum and minimum are over all (potentially collective) POVM's. Then, with $\kappa_A:=N(\bTheta| C,X_A)/V(\bTheta| C,X_A)\leq 1$, it holds (see Theorem~\ref{thm:privacy} of the Supplemental Material)
\begin{equation}\label{eq:private_bound_kappa}
    \frac{V_E^{\min}(\bTheta | C)}{V(\bTheta| C,X_A)} \geq \kappa_A\, e^{\frac2d [I(\bTheta:X_A| C) - I_{E}^{\rm acc}(\bTheta| C)]}=:\kappa_A {\cal R},
\end{equation}
This result establishes that the ratio of error volumes between Eve and Alice can be lower-bounded using the difference between the information of Alice and the accessible information of Eve, i.e., the maximum information on the parameter that the eavesdropper can extract from her quantum state; we call the exponential of this difference the information factor $\cal R$. Such a difference is akin to the private capacity or secret key rate of a quantum channel, with notable differences. In that context, a tighter bound is obtained by introducing Eve's Holevo information $\chi_E$, which is asymptotically achieved by coding on the $\bTheta$ parameter. In the conventional metrology setting, however, $\bTheta$ is kept fixed for all iterations of the experiment, thus making the Holevo bound not achievable in general. The factor $\kappa_A$ equals one when Alice's posterior is Gaussian with an outcome-independent covariance; its asymptotic and finite-size behaviour is studied in detail in Sec.~\ref{sec:asymptotics} of the Supplemental Material.  
In the following, we apply our method to several examples (see details in Secs.~\ref{sec:cv} and~\ref{sec:qubit} of the Supplemental Material); the users always divide their rounds among check rounds, verifying the integrity of the resource, and estimation rounds proper. The Bobs' outcomes $Y^n$ are publicly announced, while Alice's outcomes $X^n$ are kept private.

{\it Example 1: CV displacement estimation}--We consider an instance of SPQR in which Alice and the Bobs use $n$ rounds for the estimation of a displacement $D(\btheta)$ applied to the Bobs' modes of a shared CV state; the components of $\btheta$ are Gaussian-distributed, with zero mean and covariance $\Sigma$.  In all round types, the parties always perform heterodyne measurements to their modes. 

The finite-energy $n$-round probe state $\omega$ need not be Gaussian: check rounds only provide its means, irrelevant for our treatment, and its covariance matrix (CM) $\Gamma^{(n)}$. 
Eve is allowed a purification of the source and an arbitrary collective measurement, possibly depending on the public outcomes with accessible information $ I_{E,n}^{\rm acc}(\omega)=I(\btheta:Y^n)_\omega+I_{E}^{\rm acc}(\btheta| Y^n)_\omega$. Then we can prove an extremality result akin to Wolf, Giedke and Cirac~\cite{WolfGiedkeCirac2006}: for any $\omega$ with CM $\Gamma^{(n)}$ on Alice's and the Bobs' systems, $I_{E,n}^{\rm acc}(\omega)\le I_{E,n}^{\rm acc}(\Gamma^{(n)};\Sigma)$, the latter being the accessible information of the Gaussian state with the same mean and CM as $\omega$.

For collective attacks, $\Gamma^{(n)}=\1_n\otimes\Gamma$, hence it suffices to consider $n$ copies of a Gaussian state, for which $I_{E,n}^{\rm acc}(\Gamma;\Sigma)= I_{E,1}^{\rm acc}(\Gamma;n\Sigma)$ and bracketed as follows: 
\begin{align}\label{eq:GaussWorstCase}
\sup_{\substack{\gamma\preceq \Gamma\\ \gamma+i\Omega\succeq 0}} I_{\rm het}(\gamma_B;n\Sigma)\leq I_{E,n}^{\rm acc}\leq
 I_{\rm het}(\Gamma_B;n\Sigma) + \chi_{E}.
\end{align}
In the lower-bound, $\Omega$ is the symplectic form, ${I_{\rm het}(\gamma_B\, ;\Sigma)=\frac12\log \det\left[\1+2\Sigma(\gamma_B+\1)^{-1}\right]}$ is the information gathered by the Bobs' heterodyne measurements, and we optimize over all global states steered by Eve to have CM $\gamma$. This also corresponds to the maximum accessible information achievable with Gaussian measurements, and it becomes an equality when they are optimal (labelled Gaussian Measurement Optimality, GMO) among all POVMs. GMO holds when Holevo's threshold conditions are met~\cite{Holevo2019,Holevo2023,Mishra2023a}, but otherwise remains, to our knowledge, an open problem.
One can then use the upper-bound \eqref{eq:GaussWorstCase}: the first term is the information actually gathered by the Bobs; while $\chi_E$ is the Holevo information of Eve's ensemble of displaced Gaussian states, weighted by the posterior of $\btheta$ given the Bobs' record.

On Alice's side, her error volume is at most that of the linear estimator
built from her and the Bobs' outcomes, which depends only on second moments and
is therefore the same for every compatible attack; the corresponding information is $I_{\rm het}(F_A;n\Sigma)$, with $F_A^{-1}=\Gamma_B+\1-\Gamma_{AB}\tp(\Gamma_A+\1)^{-1}\Gamma_{AB}$ the Bobs' CM after Alice's heterodyne measurement. Combined with extremality, this reduces to Gaussian attacks and sets $\kappa_A=1$ in \eqref{eq:private_bound_kappa}.

\begin{figure}[t]
  \centering
  \includegraphics[width=0.9\linewidth]{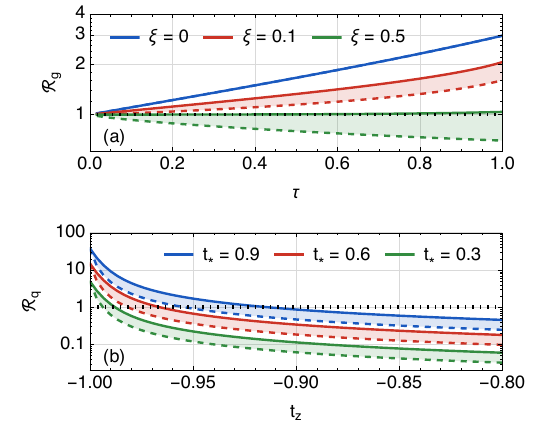}
  \caption{Privacy against Eve: information factor ${\cal R} = \exp\left(I_A-I_{E,n}^{\rm acc}\right)$ of Eq.~(\ref{eq:private_bound_kappa}) for $n=100$.  Dashed: $I_{E,n}^{\rm acc}$ replaced by the Holevo information $\chi_{E}$ (certificate); solid: by a specific measurement (Gaussian for panel (a), covariant for panel (b)). (a) CV displacement sensing: vs. $\tau$ for any collective attack compatible with the measured CM; $b=5$, $\sigma=2$. (b) Qubits, uniform prior: vs. $t_z$, for several values of the matched $x,y$ correlators $t_* $.}
  \label{fig:eve}
\end{figure}

We then apply our general results assuming a single Bob ($d=2$) with a check CM in standard form, $\Gamma=\bigl(\begin{smallmatrix} a\,\1 & c\,\sigma_z\\ c\,\sigma_z& b\,\1\end{smallmatrix}\bigr)$, with $\sigma_z={\rm diag}(1,-1)$, $a,b\ge1$ and $c\ge0$.
As customary in QKD analysis~\cite{Lodewyck07}, this is understood as the outcome of Eve's attack on an ideal two-mode squeezed state: depending on the value of $\tau:=c^2/(a^2-1)$, Eve is introducing a beamsplitter ($\tau<1$) or a phase-insensitive amplifier ($\tau>1$); moreover, the equivalent noise referred to the input, $\xi:=(b-1)/\tau-(a-1)$, is attributed to Eve injecting half of a two-mode squeezed state of in the second input of her device. Assuming that the displacement's components are iid with prior covariance $\Sigma=\sigma \1$, Fig.~\ref{fig:eve}(a) shows the
privacy bound as a function of $\tau$. For
$\xi=0$ Holevo's condition holds, the lower-bound is exact and privacy is guaranteed at any loss. For
$\xi>0$ we report both sides of \eqref{eq:GaussWorstCase}: privacy is certified unconditionally at small noise ($\xi=0.1$), and barely only under GMO at intermediate noise ($\xi=0.5$).

{\it Example 2: qubit channels protected by Pauli twirling}--We shift our attention to a two-party SPQR protocol in which Alice and Bob share qubit pairs, with the aim of estimating a phase $\theta$ generated on Bob's qubit by the Pauli $\sigma_z$ observable, with prior $\pi(\theta)$. They adopt Pauli twirling as a way to protect their estimation~\cite{Rosati2026}; in a subset of check rounds both parties measure $\sigma_{z}$ on their joint state, yielding the joint statistics $p_{AB}(a,b)$ for the outcomes  $a,b\in\{0,1\}$ of Alice and Bob, Alice's marginal $p_A(a)=\sum_bp_{AB}(a,b)$ and the conditional distributions $p_{B|A}(b|a)=p(a,b)/p_A(a)$.  

Assuming that Bob performs equatorial measurements also during estimation rounds, we can show that Eve's information admits the expression $ I_{E,n}^{\rm acc} = \sum_{k=0}^n\binom nk p_A(0)^k p_A(1)^{n-k}
 I^{\rm acc}\bigl(\pi;\ket{\zeta_{k,p}(\theta)}\bigr)$; this is the accessible information of an effective compressed ensemble of states $\ket{\zeta_{k,p}(\theta)}=\sum_{\ell=0}^n
 \sqrt{P_{k,p}(\ell)}\,
 e^{i\ell\theta}\ket{\ell}$, with $P_{k,p}$ the distribution of the number of outcomes $b=1$ among $k$ independent draws from $p_{B|C}(\cdot|0)$ and $n-k$ from $p_{B|C}(\cdot|1)$. In particular, for a uniform prior, we can bracket each term of the sum as follows:
 \begin{equation}\label{eq:bounds_eve_qubit}
 I_{\rm cov}\bigl({\rm unif};\ket{\zeta_{k,p}(\theta)}\bigr)\leq  I^{\rm acc}\bigl(\pi;\ket{\zeta_{k,p}(\theta)}\bigr)\leq H(P_{k,p}).
 \end{equation}
The upper bound is the Holevo information of the ensemble, which is maximised by a uniform prior; $H$ is the Shannon entropy. Instead, the lower bound employs a specific covariant measurement with standard seed; the two bounds differ asymptotically by the constant $1-\log2$~\cite{SkotiniotisGour2012}.

As for Alice's information, Bob and she can also reconstruct the correlators $\langle \sigma_{x,A} \sigma_{x,B} \rangle$, $\langle \sigma_{y, A} \sigma_{y, B} \rangle$ during check rounds, which we assume are both equal to $t_*$ in modulus, with vanishing local averages. The same Pauli observables are also measured in estimation rounds; then, the product of their outcomes, $w$, is distributed as $P(w|\theta)=(1+w\, t_*\cos\theta)/2$ at each round, while Bob's outcome alone is uniform. Hence the information entering \eqref{eq:private_bound_kappa} is $I(\Theta:X^n|Y^n)=I(\Theta:W^n)$, admitting a closed form for uniform prior.

In Fig.~\ref{fig:eve}(b) we plot the information factor ${\cal R}_q$ governing the right-hand side of  \eqref{eq:private_bound_kappa}, for a uniform prior and unbiased $\sigma_z$ outcomes with correlator $t_z=\langle \sigma_{z, A} \sigma_{z,B}\rangle$, showing both bounds of \eqref{eq:bounds_eve_qubit}. We observe that there is a very narrow window of correlator values that guarantees privacy, starting at $|t_z|\in[0.91,0.95]$ for $t_*=0.9$, for resource states close to a Bell state. Further depolarisation of the state restricts the set of useful resources, as well as reducing the privacy level, with an exponential law. For a uniform prior on the full circle the prefactor $\kappa_A$ vanishes as $n\to\infty$, even if we make further use of non-matched Pauli correlators that diasmbiguate the sign of $\theta$. This is an artefact of measuring errors on the line rather than on the circle, and is cured by replacing the variance with an angular variance, and the max-entropy Gaussian with a Von-Mises distribution.

\begin{figure}[t]
  \centering
  \includegraphics[width=0.9\linewidth]{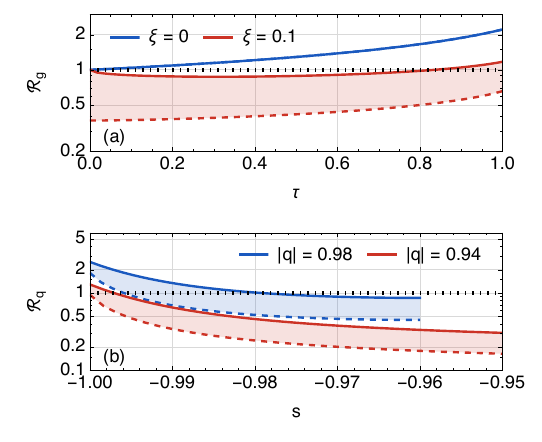}
  \caption{Untrusted nodes: information factor ${\cal R}=\exp\left[\frac2d(I_A-I_{BE}^{\rm acc})\right]$ of Eq.~(\ref{eq:info_error_parties}) for two Bobs holding a purification, $n=100$. Dashed: $I_{BE}^{\rm acc}$ replaced by the Holevo information $\chi_{BE}$ (certificate); solid: by a specific measurement (Gaussian for panel (a), covariant for panel (b)). (b) Qubits, uniform prior, vs. $s = \langle \sigma_{z, 1} \sigma_{z, 2}\rangle$ for $q=v\leq(1+s)/2$. (b) CV, vs. the transmissivity $\tau$ of the Bobs' channels for several $\xi$; $a=9$, $\sigma=2$.}
  \label{fig:bobs}
\end{figure}

{\it Untrusted nodes}--In a multi-user setting, where the Bobs encode the components of $\bTheta$ and Alice estimates a function of them~\cite{Hassani2024}, it becomes also relevant to evaluate how much the peripheral users can learn about the individual parameters if the shared state is non-ideal, possibly by colluding and performing collective measurements. Interestingly, this can also be quantified by our bound~\eqref{eq:info_error_parties} by inserting the Bobs' accessible information $I_B^{\rm acc}$, which we bound by granting them a purification $E$ of the state and discarding Alice: $I_B^{\rm acc}\leq I_{BE}^{\rm acc}$. The latter quantity can then be upper- and lower-bounded similarly to the Eve-only case; moreover, while the inequality can generally overestimate the Bobs' capabilities, it is tight for the ideal resource state and its gap scales with the deviations from it. 

For CV systems, let the Bobs' displacements have a Gaussian prior with covariance $\Sigma$. For every source with CM $\Gamma$ we have $\sup_{M_{\rm s}+i\Omega\succeq0}I_{\rm het}(\Gamma_{BE}+M_s-\1;n\Sigma)\leq I_{BE}^{\rm acc}\leq S_{\rm G}(\Gamma_{S}+2n\Sigma\oplus0_E)-S_{\rm G}(\Gamma_A)$, where the lower-bound is an optimization over Gaussian measurements with seed $M_s$, while the upper bound is the Holevo information of the attackers Gaussian ensemble compatible with the data, and $S_G(\Gamma)$ is the Von Neumann entropy of a Gaussian state with CM $\Gamma$; under GMO, the lower-bound is an equality.
In Fig.~\ref{fig:bobs}(a) we plot the information ratio for the setting where Alice splits one arm of a two-mode squeezed state of variance $a$ evenly between two Bobs, Eve attacks the two channels independently as in Example 1, and $\Sigma=\sigma\1$ with $d=4$. For $\xi=0$, Holevo's conditions hold and $I_{BE}^{\rm acc}$ is known exactly: it stays below Alice's information at any loss; privacy is already lost at small noise ($\xi=0.1$).

For qubits, the bounds have an analogous structure to Example 2, but can be optimized over Alice's measurement basis. We assume that the check rounds return vanishing local means, $\langle \sigma_{z, 1} \sigma_{z, 2}\rangle=s$,
$\langle \sigma_{x, A} \sigma_{z, j}\rangle=\langle \sigma_{y, A} \sigma_{z, j}\rangle=q/\sqrt2$ and
$\langle \sigma_{z, A} \sigma_{x, 1} \sigma_{x, 2}\rangle=-\langle \sigma_{z, A} \sigma_{y, 1} \sigma_{y, 2}\rangle=v$, all other listed correlators
vanishing and the rest unspecified. In an honest run, Alice measures $\sigma_{z, A}$ and the Bobs $\sigma_{x, 1},\sigma_{x, 2}$: the
parity $w$ of the three outcomes is distributed as
$P(w|\btheta)=[1+wv\cos(\theta_1+\theta_2)]/2$ for every compatible state, providing a lower-bound on Alice's mutual information
$I(\bTheta:X^n,Y^n)$. The resulting information ratio bounds are plotted in Fig.~\ref{fig:bobs}(b) for $q=v$; even for the best-case covariant bound, privacy can be guaranteed in a narrow region of values, for large $|q|$.

{\it Conclusions}--We showed that information-theoretic methods can assess estimation variances, providing a strongly relevant tool for certifying privacy in the deployment of SPQR networks. This has allowed us to inspect more general attacks than previously possible~\cite{Kianvash2025a}, avoiding the limitations of  traditional approaches. Conversely, this also established solid foundations for the custom of operationally quantifying privacy by the variance ratio. The generality of our bound also provides means to unifying the treatment of two hitherto distinct problems in secure quantum metrology~\cite{Hassani2024,Rosati2026,Kianvash2025a,Alushi2025,Ho2024,Bizzarri2025a,Moore2025}--{\it viz.} resilience to external attacks and privacy within a network.

The present bounds are typically stricter than other well-established limits, notably the Van Trees bound (see Sec.~\ref{sec:VT} of the Supplemental Material), and may thus lead to broader developments in the assessment of quantum metrology strategies, also outside the context of private sensing.

{\it Acknowledgements}--  M.R. acknowledges support from MUR (project FIS-2023-03472, “SuNRISE” CUP F53C24001760001). M.B. acknowledges discussion with I.~Gianani and support by MUR Dipartimento di Eccellenza 2023-2027. The code employed for the plots and numerical checks is available at~\cite{repo}.

{\it AI use}-- Claude (up to Fable 5.2) and GPT (up to 6.2 Astra) were used for manuscript preparation and editing, plotting, and analytical calculations. These were all checked by the authors, who take full responsibility.

\bibliography{arxiv}

\clearpage
\onecolumngrid
\raggedbottom
\setcounter{equation}{0}
\setcounter{figure}{0}
\setcounter{table}{0}
\setcounter{section}{0}
\setcounter{secnumdepth}{3}
\renewcommand{\thesection}{S\arabic{section}}
\renewcommand{\thesubsection}{\Alph{subsection}}
\renewcommand{\theequation}{S\arabic{equation}}
\renewcommand{\thefigure}{S\arabic{figure}}
\renewcommand{\thetable}{S\arabic{table}}
\makeatletter
\renewcommand{\theHequation}{S\arabic{equation}}
\renewcommand{\theHfigure}{S\arabic{figure}}
\renewcommand{\theHtable}{S\arabic{table}}
\renewcommand{\theHsection}{S\arabic{section}}
\makeatother

\begin{center}
{\large\bfseries Supplemental Material for ``Information bounds on private quantum sensing''}\\[6pt]
Matteo Rosati and Marco Barbieri
\end{center}
\bigskip

\tableofcontents

\bigskip

This Supplemental Material is organized as follows. Section~\ref{sec:general} proves the general information bounds of the main text, defines the adversaries, coalitions of untrusted nodes possibly colluding with an eavesdropper, together with the purification bound that we use for all of them, and discusses the relation with the Van Trees and Holevo Cram\'er--Rao bounds. Section~\ref{sec:asymptotics} treats the asymptotic regime, including the exact expression of the factor $\kappa_A$. Section~\ref{sec:cv} contains the Gaussian-extremality theorem and the evaluation of the bounds for displacement sensing, with one example for the eavesdropper and one for untrusted Bobs. Section~\ref{sec:qubit} does the same for qubit phase sensing. Section~\ref{sec:checks} lists the machine checks of the closed-form expressions.

\section*{How to read this document}

The document can be read at three depths. \emph{(i)~Results only:} Table~\ref{tab:map} lists each statement and figure of the main text, where it is proved, under which hypotheses, and whether it is exact, an unconditional bound or conditional. \emph{(ii)~Ideas:} read the shaded boxes; each main result is followed by a sentence ``in words'' and, when its proof is long, by a proof idea. \emph{(iii)~Full check:} the proofs are set off by a grey rule on the left, and each section opens with a diagram of its logical dependencies. The visual conventions are collected in Table~\ref{tab:legend}.

\begin{heretab}
\caption{Visual conventions.}\label{tab:legend}
\small
\begin{tabular}{@{}p{4.2cm}p{13.0cm}@{}}
\toprule
\legsw{resC}{blue box} & Main result: a statement quoted in the main text or used for its figures. All other numbered statements are auxiliary. \\[3pt]
\legsw{asmC}{amber box} & Assumption: something the reader is asked to accept. \\[3pt]
\legsw{ideaC}{green box} & Proof idea, before the calculation. \\[3pt]
{\color{ruleC}\vrule width 0.9pt height 9pt depth 3.5pt}\ \,{\footnotesize\sffamily grey rule} & Proof. It can be skipped at depths (i) and (ii). \\[3pt]
\labref{a}, \labref{b}, \ldots & Labels on the relations of a chain of (in)equalities; each is justified right after the display. \\[3pt]
\tagknown & Result from the literature, restated in our notation. \\[3pt]
\tagcond{hypothesis} & Holds under the named hypothesis, which is not proved here. \\[3pt]
\tagsketch\ \tagheur\newline\tagorder & The argument is only outlined, is an expectation, or is a leading-order expansion. \\[3pt]
\emph{no tag} & Proved in full in this document. \\[3pt]
\textsf{\footnotesize\textcolor{symC}{\ding{51}\,A$k$}}\quad \textsf{\footnotesize\textcolor{numC}{\ding{51}\,N$k$}} & Margin marks: the expression passed machine check A$k$ (exact, symbolic) or N$k$ (numerical, on random instances). The marks link to Table~\ref{tab:checks}, which says what each check covers. A mark concerns the marked expression only, never the argument around it. \\
\bottomrule
\end{tabular}
\end{heretab}

\begin{standing}{Standing assumptions}
\begin{enumerate}[label=(A\arabic*),leftmargin=*,itemsep=1pt,topsep=2pt]
\item \emph{Finite entropies and second moments} of all the distributions involved; in the continuous-variable part, finite-energy states (Remark~\ref{rem:ratio}).
\item \emph{Collective attacks}: the $n$ rounds are independent and identical, and the adversary may measure them jointly (Secs.~\ref{sec:purification}, \ref{sec:asymptotics}). Theorem~\ref{thm:extremality} is the only exception: it holds for an arbitrary $n$-round covariance matrix.
\item \emph{Honest check rounds}: an untrusted coalition follows the protocol in the check rounds, so that the check data describe the actual source (Sec.~\ref{sec:purification}).
\item \emph{Adversary with the purification}: the information of every receiver, including a coalition of Bobs, is bounded by granting it the purifying system (Sec.~\ref{sec:purification}).
\item \emph{Alice's benchmark}: with untrusted Bobs, Alice's information is the one of an honest estimation run (Remark~\ref{remark_alice_dishonest_bobs}).
\end{enumerate}
Gaussian-measurement optimality (GMO, Proposition~\ref{prop:LG}) is \emph{not} assumed: the statements that use it carry the tag \tagcond{GMO}.
\end{standing}

\begin{heretab}
\caption{Results map. Hypotheses are listed in addition to (A1)--(A5). ``Unconditional'' means that no optimality of Gaussian or covariant measurements is assumed.}\label{tab:map}
\small
\begin{tabular}{@{}p{3.3cm}p{4.3cm}p{4.6cm}p{5.0cm}@{}}
\toprule
\textbf{Main text} & \textbf{Proved in} & \textbf{Further hypotheses} & \textbf{Status} \\
\midrule
\MTeqDiff: information-difference bound & Lemma~\ref{lem:difference} & none & inequality, any measurement and estimator \\[2pt]
\MTeqPriv: privacy bound & Theorem~\ref{thm:privacy} & none & inequality; the factor $\kappa_A\leq1$ is explicit \\[2pt]
Factor $\kappa_A$ of \MTeqPriv: finite-size correction $\Delta_A$ & Proposition~\ref{prop:kappa} & none & exact; the expansion \eqref{eq:kappa_expansion} is leading order \\[2pt]
Factor $\kappa_A$ of \MTeqPriv: asymptotic behaviour & Theorem~\ref{thm:asymptotic}, Remark~\ref{rem:kappa_limit} & Assumption~\ref{ass:regular_attack}, local Gaussian prior & inequality in the limit; for a fixed prior $\kappa_A\to\kappa_\infty\leq1$, Eq.~\eqref{eq:kappa_infty} \\[2pt]
Gaussian attacks are optimal & Theorem~\ref{thm:extremality} (with Theorem~\ref{thm:continuity}) & covariance matrix from the check rounds & inequality, any $n$, any coalition \\[2pt]
\MTeqGauss\ and CV certificate & Corollary~\ref{cor:privacy_cv}, Propositions~\ref{prop:LG} and~\ref{prop:steering} & Gaussian operations of the honest parties & ${\cal R}_\chi$ unconditional; ${\cal R}_{\rm G}$ under GMO \\[2pt]
\MTfigCVEve: CV, eavesdropper & Theorem~\ref{thm:abc}, Lemma~\ref{lem:spectra}, Eq.~\eqref{eq:privband} & standard form $\Gamma(a,b,c)$, isotropic prior & dashed: unconditional; solid: under GMO, proved on the boundary (Remark~\ref{rem:GMO_abc}) \\[2pt]
\MTfigCVBobs: CV, two untrusted Bobs & Theorem~\ref{thm:IG_BE}, Lemma~\ref{lem:spectra_BE}, Corollary~\ref{cor:two_bobs}, Eq.~\eqref{eq:privband_bobs} & exchange-symmetric CM \eqref{eq:balanced}, isotropic prior & dashed: unconditional; solid: under GMO, proved for pure loss (Remark~\ref{rem:GMO_BE}) \\[2pt]
\MTeqQubit, \MTfigQubitEve: qubits, eavesdropper & Propositions~\ref{prop:compression}--\ref{prop:cov} and \ref{thm:reference}, Eq.~\eqref{eq:hierarchy} & $\sigma_z$ statistics \eqref{eq:p_eve}, uniform prior & ensemble attained; ${\cal R}_\chi\leq{\cal R}_q\leq{\cal R}_{\rm cov}$; $\kappa_A$ not included \\[2pt]
\MTfigQubitBobs: qubits, two untrusted Bobs & Proposition~\ref{prop:table}, Eq.~\eqref{eq:R_bounds} & correlators \eqref{eq:table}, uniform prior & ensemble fixed by the data; ${\cal R}_\chi\leq{\cal R}_q\leq{\cal R}_{\rm cov}$; $\kappa_A$ not included \\
\bottomrule
\end{tabular}
\end{heretab}

\paragraph*{Conventions.} All logarithms are natural and informations are in nats. The parameters form a random vector $\bTheta\in\R^d$ with values $\btheta$ and prior $\pi$; for a single parameter we write $\theta$. $C$ is the public classical record and $X_A$ ($X^n$ for $n$ rounds) Alice's private one; in both examples $C=Y^n$ is the record of the Bobs' outcomes. $H(\cdot)$ is the Shannon entropy and $S(\cdot)$ the von Neumann entropy; $D(\cdot\Vert\cdot)$ is the (classical or quantum) relative entropy. $V(\cdot|\cdot)$ always denotes an error volume and $N(\cdot|\cdot)$ an entropy power; covariance matrices of classical variables are denoted by $\Sigma$, those of bosonic quantum states by $\Gamma$ (lower-case $\gamma$ for auxiliary ones), in units where the vacuum has covariance matrix $\1$. $A\succeq B$ is the positive-semidefinite order. As in the main text, the Pauli matrices are $\sigma_x,\sigma_y,\sigma_z$, with a second index for the qubit they act on when needed, e.g., $\sigma_{z,A}$ for Alice's qubit and $\sigma_{z,j}$ for that of Bob $j$; in the continuous-variable sections $\sigma_z=\diag(1,-1)$ is the same $2\times2$ matrix, while $\sigma$ without an index is the prior variance.

\section{General information bounds}\label{sec:general}

\begin{herefig}
\centering
\begin{tikzpicture}[x=1cm,y=1cm]
\node[dep] (NV) at (0,0) {Lemma~\ref{lem:NV}\\ entropy power $\leq$ error volume};
\node[dep] (conv) at (3.6,0) {Theorem~\ref{thm:conversion}\\ information $\to$ error};
\node[depmain] (diff) at (7.2,0) {Lemma~\ref{lem:difference}\\ two parties, \MTeqDiff};
\node[depmain] (priv) at (10.8,0) {Theorem~\ref{thm:privacy}\\ privacy bound, \MTeqPriv};
\node[depmain] (kappa) at (3.6,-1.45) {Proposition~\ref{prop:kappa}\\ exact $\kappa_A$ of \MTeqPriv};
\node[dep] (klim) at (7.2,-1.45) {Remarks~\ref{rem:kappa_limit}, \ref{rem:global_exponent}\\ large-$n$ value of $\kappa_A$};
\node[depext] (ass) at (0,-2.9) {Assumption~\ref{ass:regular_attack}\\ strong LAN and QLAN};
\node[dep] (div) at (3.6,-2.9) {Lemma~\ref{lem:div}\\ divergence bound};
\node[dep] (acc) at (7.2,-2.9) {Lemma~\ref{prop:acc_limit}\\ semicontinuity of $\Iacc$};
\node[depmain] (asym) at (10.8,-2.9) {Theorem~\ref{thm:asymptotic}\\ asymptotic bound};
\node[dep] (adv) at (14.4,0) {Sec.~\ref{sec:purification}\\ receivers $S=B^n_{\mathsf U}E$};
\node[depout] (out) at (14.4,-1.45) {Secs.~\ref{sec:cv}, \ref{sec:qubit}\\ CV and qubit examples};
\draw[darr] (NV) -- (conv);
\draw[darr] (conv) -- (diff);
\draw[darr] (diff) -- (priv);
\draw[darr] (NV.south) |- (kappa.west);
\draw[darr] (kappa) -- (klim);
\draw[darr] (ass) -- (div);
\draw[darr] (div) -- (acc);
\draw[darr] (acc) -- (asym);
\draw[darr] (ass.south) -- ++(0,-0.3) -| (asym.south);
\draw[darr] ([xshift=12pt]conv.south) -- ++(0,-0.3) -| ([xshift=-0.9cm]asym.north);
\draw[darr] (priv.south east) -- (out.north west);
\draw[darr] (adv) -- (out);
\end{tikzpicture}
\caption{Logical dependencies of Secs.~\ref{sec:general} and~\ref{sec:asymptotics}. Blue: results quoted in the main text; dashed: hypotheses.}
\label{fig:dep_general}
\end{herefig}

\subsection{Information-error conversion and the privacy bound}

Let $\rho_{CP}(\btheta)$ be a classical--quantum state shared by parties $P=P_1\cdots P_m$, with $C$ a classical register available to every party, including malicious ones, and let $X_i$ be the classical outcome of a measurement of the $i$-th party on its share, possibly chosen as a function of $C$. For a generic classical record $R$ we define the average posterior covariance, the error volume and the entropy power
\begin{equation}\label{eq:defs}
 \bar\Sigma(\bTheta|R):=\E_r\bigl[\Cov(\bTheta|R=r)\bigr],\qquad
 V(\bTheta|R):=\det\bigl(\bar\Sigma(\bTheta|R)\bigr)^{1/d},\qquad
 N(\bTheta|R):=\frac{1}{2\pi e}\exp\Bigl(\frac2d\,H(\bTheta|R)\Bigr).
\end{equation}
$\bar\Sigma$ is the error covariance attained by the conditional-mean estimator. Any other estimator $\hat\btheta(R)$ has an error second-moment matrix $\E[(\bTheta-\hat\btheta)(\bTheta-\hat\btheta)\tp]\succeq\bar\Sigma(\bTheta|R)$, hence a determinant at least as large: therefore, all lower bounds on $V$ below apply to arbitrary estimators. For $d=1$, $V$ is the Bayesian minimum mean-square error (MMSE).

The following standard~\cite{CoverThomasBook} relation lower-bounds the error volume with the entropy power.
\begin{lemma}[Entropy power and error volume]\label{lem:NV}
\tagknown\ 
For every classical record $R$ for which the quantities are finite, $N(\bTheta|R)\leq V(\bTheta|R)$. Equality holds if and only if the posterior of $\bTheta$ given $R=r$ is Gaussian with a covariance independent of $r$, up to a zero-measure set of values of $r$.
\end{lemma}
\begin{proof}
Let $\Sigma_r:=\Cov(\bTheta|R=r)$. Then
\begin{equation}\label{eq:NVproof}
H(\bTheta|R)=\E_r H(\bTheta|R=r)\lab{a}{\leq}\frac12\,\E_r\log\bigl[(2\pi e)^d\det\Sigma_r\bigr]\lab{b}{\leq}\frac12\log\bigl[(2\pi e)^d\det\E_r\Sigma_r\bigr],
\end{equation}
where \labref{a} holds because the Gaussian distribution maximizes the entropy at fixed covariance, and \labref{b} because $\log\det$ is concave on positive matrices. Exponentiating gives the claim. \labref{a} is an equality iff the posteriors are Gaussian, \labref{b} iff $\Sigma_r$ is actually independent of $r$.
\end{proof}

Using this bound, one can relate the error volume directly to the mutual information with the parameter, as we state here for our multi-party setting.
\begin{theorem}[Information--error conversion~\cite{CoverThomasBook,Hall2012a,Gorecki2025}]\label{thm:conversion}
\tagknown\ 
For any party $i$ and any of its measurements,
\begin{equation}\label{eq:conversion}
 V(\bTheta|C,X_i)\geq N(\bTheta|C)\,\exp\Bigl(-\frac2d\,I(\bTheta:X_i|C)\Bigr).
\end{equation}
\end{theorem}
\begin{proof}
By definition of conditional mutual information, $H(\bTheta|C,X_i)=H(\bTheta|C)-I(\bTheta:X_i|C)$, i.e., $N(\bTheta|C,X_i)=N(\bTheta|C)\,e^{-\frac2dI(\bTheta:X_i|C)}$. Apply Lemma~\ref{lem:NV} to $R=(C,X_i)$.
\end{proof}

Note that, in the bound above, the conversion factor $N(\bTheta|C)$ between error volume and mutual information of a given party is determined by the distribution $p(\btheta|C)$ of the parameter prior to the party's measurement, and not by what the single parties do. This allows one to compare different parties directly in terms of information measures.

\begin{mainlem}[Information-difference bound; Eq.~(1) of the main text]\label{lem:difference}
For any two parties $i,j$,
\begin{equation}\label{eq:difference}
 V(\bTheta|C,X_i)\geq N(\bTheta|C,X_j)\,\exp\Bigl[\frac2d\bigl(I(\bTheta:X_j|C)-I(\bTheta:X_i|C)\bigr)\Bigr].
\end{equation}
\inwords{The error volume of party $i$ is bounded from below by the entropy power left to party $j$, enlarged or reduced exponentially by the difference between their informations on the parameter.}
\end{mainlem}
\begin{proof}
Insert $N(\bTheta|C)=N(\bTheta|C,X_j)\,e^{\frac2dI(\bTheta:X_j|C)}$ in \eqref{eq:conversion}.
\end{proof}
Note that, by the chain rule, $I(\bTheta:C,X)=I(\bTheta:C)+I(\bTheta:X|C)$ for both parties, so that the difference in \eqref{eq:difference} can be computed equivalently with the conditional or with the joint (total) informations with respect to $C$.

We are now in a position to provide bounds on the ratio of error volumes of two parties, in terms of their mutual-information difference. We state the result in terms of Eve and Alice, but the same can be applied to any other choice of (groups of) parties; in particular, replacing $E$ with $B$ one can also bound the precision of the parameter-encoding nodes, i.e., the Bobs, in a network (Sec.~\ref{sec:purification}).

\begin{mainthm}[Privacy bound via information difference; Eq.~(2) of the main text]\label{thm:privacy}
Let $X_A$ be Alice's record and, for a POVM $M_E$ of Eve, possibly collective and depending on $C$, let $X_E$ be its outcome. Define
\begin{equation}\label{eq:IEdef}
 \Iacc_E(\bTheta|C):=\sup_{M_E}I(\bTheta:X_E|C),\qquad V_E^{\min}(\bTheta|C):=\inf_{M_E}V(\bTheta|C,X_E),\qquad
 \kappa_A:=\frac{N(\bTheta|C,X_A)}{V(\bTheta|C,X_A)}\leq1.
\end{equation}
Then
\begin{equation}\label{eq:privacy}
 \frac{V_E^{\min}(\bTheta|C)}{V(\bTheta|C,X_A)}\geq\kappa_A\,\exp\Bigl[\frac2d\bigl(I(\bTheta:X_A|C)-\Iacc_E(\bTheta|C)\bigr)\Bigr].
\end{equation}
Equivalently, $V_E^{\min}(\bTheta|C)\geq N(\bTheta|C)\,e^{-\frac2d\Iacc_E(\bTheta|C)}$. Both statements remain valid if $\Iacc_E$ is replaced by any upper bound, in particular by the conditional Holevo information $\chi_E:=\chi(\bTheta:E|C)\geq\Iacc_E(\bTheta|C)$.
\inwords{The advantage of Alice's information over the largest information that any measurement gives to Eve bounds from below, exponentially, the ratio between Eve's smallest error volume and Alice's. The factor $\kappa_A$ measures how far Alice's posterior is from a Gaussian with outcome-independent covariance (Proposition~\ref{prop:kappa}).}
\end{mainthm}
\begin{idea}
Convert Eve's information into a lower bound on her error with Theorem~\ref{thm:conversion}, and express the common prefactor $N(\bTheta|C)$ through Alice's entropy power. No inequality is used on Alice's side: the distance between her entropy power and her error volume is kept as the explicit factor $\kappa_A$.
\end{idea}
\begin{proof}
For a fixed $M_E$, Lemma~\ref{lem:difference} with $i=E$ and $j=A$ gives $V(\bTheta|C,X_E)\geq N(\bTheta|C,X_A)\exp[\frac2d(I(\bTheta:X_A|C)-I(\bTheta:X_E|C))]$; using $I(\bTheta:X_E|C)\leq\Iacc_E(\bTheta|C)$, the right-hand side no longer depends on $M_E$; take the infimum on the left and divide by $V(\bTheta|C,X_A)$. The equivalent form is Theorem~\ref{thm:conversion} optimized over $M_E$.
\end{proof}
The exponential on the right-hand side of \eqref{eq:privacy} is the \emph{information factor} ${\cal R}$ of the main text; the quantities ${\cal R}_g$ and ${\cal R}_q$ of Secs.~\ref{sec:cv} and~\ref{sec:qubit}, with their bounds, are its values in the examples.

\begin{remark}[Estimation versus coding]\label{rem:coding}
The exponent in \eqref{eq:privacy} is akin to a private capacity or secret-key rate, with two differences. (i) In communication the parameter is a codeword symbol, drawn anew at each use, and coding makes $\chi_E$ asymptotically achievable. In metrology the same $\btheta$ acts on all $n$ rounds, the ensemble is $\{\rho(\btheta)^{\otimes n}\}$ and in general $\Iacc_E<\chi_E$ even asymptotically: when $\Iacc_E$ can be evaluated it should be preferred.%
 (ii) Key rates are extensive in $n$, whereas the information on a continuous parameter grows as $\frac d2\log n$ for all parties [see \eqref{eq:clarke_barron}]: the logarithms cancel in the difference, which has a finite limit and should not be normalized.
\end{remark}

\begin{remark}[Why a ratio bound]\label{rem:ratio}
Two separate lower bounds $V_A\geq L_A$ and $V_E\geq L_E$, e.g., of Cram\'er--Rao type, cannot be merged directly into a single expression for $V_E/V_A$.
Equation~\eqref{eq:privacy} avoids this problem at the price of the factor $\kappa_A$, which cannot be removed in general: experiments with the same mutual information can have different error covariances. Note, however, that $\kappa_A$ and Alice's information enter \eqref{eq:privacy} only through the product $\kappa_A\,e^{\frac2dI(\bTheta:X_A|C)}=N(\bTheta|C)/V(\bTheta|C,X_A)$, as is evident from the equivalent form. When Alice's error volume can be bounded from above independently of the details of the source, $\kappa_A$ disappears; this is the case for CV displacement sensing (Corollary~\ref{cor:privacy_cv} and Remark~\ref{rem:kappa_cv}). The proofs above use only the maximum-entropy property of the Gaussian, the concavity of $\log\det$ and, for $\chi_E$, the Holevo bound; they hold in finite and infinite dimension whenever the entropies and second moments involved are finite.
\end{remark}

\subsection{Adversaries and the purification bound}\label{sec:purification}

Theorem~\ref{thm:privacy} applies to any receiver, once the quantum systems that it holds are specified. Here we specify them for the networks of the main text, in a way that covers at once an external eavesdropper and the parameter-encoding nodes themselves, and we collect the purification argument used to bound the leakage in both cases, in a platform-independent fashion.

We suppose that Alice holds a system $A$ and $m\geq1$ Bobs hold the systems $B=B_1\cdots B_m$. They share the state $\omega_{A^nB^n}$ over $n$ rounds of the protocol, alternating randomly estimation and check rounds ($\omega=\rho_{AB}^{\otimes n}$ for collective attacks). In the check rounds, they estimate properties of $\omega$ that allow to quantify leakage. In the estimation rounds, each Bob $j$ encodes his block $\btheta_j$ of the parameters in every round; then, in an honest run, every Bob performs a declared measurement and publishes the outcome, so that $C=Y^n$ is the record of the Bobs' outcomes, while Alice measures and keeps her outcomes $X^n$ private.

An external eavesdropper holds a system $E$, with $\omega_{A^nB^nE}$ any extension of $\omega$, and may measure collectively, also using the public record. 
Furthermore, there is a coalition of untrusted Bobs, identified by a set $\mathsf U\subseteq\{1,\ldots,m\}$, while $\mathsf H:=\{1,\ldots,m\}\setminus\mathsf U$ is the set of honest Bobs. We write $B_{\mathsf U}$, $\btheta_{\mathsf U}$ and $Y_{\mathsf H}$ for the systems and parameters of the Bobs in $\mathsf U$ and for the records of the Bobs in $\mathsf H$. Importantly, we assume that \emph{the coalition follows the protocol in the check rounds}, so that the check data describe the actual source, but in the estimation rounds it may replace its declared measurement with an arbitrary collective POVM on its $n|\mathsf U|$ systems, using also the public records $Y_{\mathsf H}$ of the honest Bobs; what it announces is irrelevant for its own mutual information. In this latter case, we find it useful to bound the information of the dishonest Bobs by granting them also Eve's register, i.e., we assume that the Bobs are colluding with Eve. 

Therefore, in both cases we need to compute the information of a receiver that holds the quantum system
\begin{equation}\label{eq:cheating_system}
 S:=B_{\mathsf U}^nE
\end{equation}
and the classical record $Y_{\mathsf H}$: the eavesdropper alone corresponds to $\mathsf U=\varnothing$, a coalition of all Bobs to $\mathsf U=B$. We call \emph{total accessible information} of the receiver
\begin{equation}\label{eq:IaccU}
 \Iacc_{S}(\bTheta):=\sup_{\rm POVM\ on\ S}I(\bTheta:Y_{\mathsf H},Z)=I(\bTheta:Y_{\mathsf H})+\Iacc_{S}(\bTheta|Y_{\mathsf H}),
\end{equation}
where $Z$ is the outcome of a POVM on $S$  that may depend on $Y_{\mathsf H}$. This is to be compared in Theorem~\ref{thm:privacy} with Alice's total information $I(\bTheta:X^n,Y^n)$, computed from the records declared by the Bobs. When the coalition has to be specified we write $\Iacc_{\mathsf UE}$ for $\Iacc_S$; the two extreme cases are $\Iacc_E$ ($\mathsf U=\varnothing$) and $\Iacc_{BE}$ (all the Bobs), as in the main text, where the information of the Bobs without the purifying system is denoted by $\Iacc_B\leq\Iacc_{BE}$. If the state of $A^nB^n$ is pure, the purifying system is uncorrelated with it and the last inequality is an equality.
Moreover, the purification bound is monotone in the coalition,
\begin{equation}\label{eq:monotone_U}
 \mathsf U\subseteq\mathsf U'\quad\Longrightarrow\quad\Iacc_{\mathsf UE}\leq\Iacc_{\mathsf U'E},
\end{equation}
because a receiver holding the systems of the Bobs in $\mathsf U'\setminus\mathsf U$ can perform their declared measurements itself. The eavesdropper, $\mathsf U=\varnothing$, is thus the weakest receiver and the coalition of all the Bobs with the purification, $\mathsf U=\{1,\ldots,m\}$, the strongest.

\begin{remark}[Alice's true information with dishonest Bobs]\label{remark_alice_dishonest_bobs}
We note that, for $\mathsf U\neq\varnothing$ the records $Y_{\mathsf U}$ used by Alice are announced by the coalition itself, and a coalition that deviates from its declared measurement will not announce honest outcomes. Moreover, the parameters $\btheta_{\mathsf U}$ act only on the systems $B_{\mathsf U}$, so that all of Alice's information on them passes through these announcements, which the coalition can corrupt at will: for instance, by performing the declared measurement and shifting its announcements by a fixed offset, it makes Alice's data indistinguishable from those of an honest run at a different value of $\btheta_{\mathsf U}$, a change that no test on the check or estimation data can reveal. This is an attack on the integrity of Alice's estimate rather than on privacy, and it cannot be prevented for parameters whose only witnesses are the cheating parties themselves. 

Throughout this work, we therefore consider Alice's information assuming honest-Bob estimation runs, and for $\mathsf U\neq\varnothing$ the privacy ratios bound the precision of any deviating coalition relative to Alice's ideal performance, i.e., they quantify how much a coalition can gain by deviating, compared with what the network is designed to deliver to Alice. 

A better bound that holds in the actual run can be obtained when at least some Bobs are honest, $\mathsf H\neq\varnothing$, by restricting the comparison to their parameters $\btheta_{\mathsf H}$: Alice discards the coalition's announcements and computes her information from her own record and from $Y_{\mathsf H}$ only, which is independent of the coalition's behaviour. This clearly puts the burden on Alice to decide which Bobs are being honest; in the extreme case where they are all dishonest, Alice's information on the parameters correctly goes to zero, highlighting that she has no trust at all in the network.
We do not pursue this robust version here, as it is beyond the scope of our work.
\end{remark}

\subsection{Relation with the Van Trees and Holevo Cram\'er--Rao bounds}\label{sec:VT}
This section is devoted to discussing how the informational bound is connected to well-established limits on precision, especially within the Bayesian estimation framework.

\paragraph*{Van Trees.} Let the prior be regular with Fisher information matrix $F_\pi:=\E_\pi[\nabla\log\pi\,\nabla\log\pi\tp]$, and let a measurement produce a regular classical model $p(r|\btheta)$ with Fisher information $F(\btheta)$, $\bar F:=\E_\pi F$. Efroimovich's inequality~\cite{Efroimovich1980} states that $N(\bTheta|R)\geq\det(F_\pi+\bar F)^{-1/d}$. Together with Lemma~\ref{lem:NV} it gives the hierarchy
\begin{equation}\label{eq:hierarchy_VT}
 V(\bTheta|R)\;\lab{a}{\geq}\;N(\bTheta)\,e^{-\frac2dI(\bTheta:R)}\;\lab{b}{\geq}\;\det\bigl(F_\pi+\bar F\bigr)^{-1/d}\;\lab{c}{\geq}\;\det\bigl(F_\pi+\bar J\bigr)^{-1/d},
\end{equation}
with \labref{a} Lemma~\ref{lem:NV}, \labref{b} Efroimovich's inequality and \labref{c} $\bar J\succeq\bar F$. Here the third expression is the determinant form of the Van Trees (Bayesian Cram\'er--Rao) bound~\cite{GillLevit1995}, and the last one holds for a quantum model with symmetric-logarithmic-derivative (SLD) quantum Fisher information $J(\btheta)\succeq F(\btheta)$~\cite{BraunsteinCaves1994}, $\bar J=\E_\pi J$. Thus, \emph{our information bound is upstream of Van Trees: it is tighter whenever Efroimovich's inequality is strict, and it does not rely on local unbiasedness}. In particular, for a Gaussian prior $\cN(0,\Sigma_0)$ and the Gaussian shift model $R=\bTheta+W$, $W\sim\cN(0,F^{-1})$, all the inequalities of \eqref{eq:hierarchy_VT} but the last are equalities: $V=\det(\Sigma_0^{-1}+F)^{-1/d}$ and $I=\frac12\log\det(\1+\Sigma_0F)$.

The last step of \eqref{eq:hierarchy_VT} is where the multiparameter quantum problem differs from the scalar one. For $d=1$ the SLD information is attainable; for $d>1$ the matrix $J$ need not be attainable by a single POVM when the SLDs do not commute, making the inequality even looser with respect to the information one.

\paragraph*{Holevo Cram\'er--Rao bound.} The error volume is the optimal scalar form of the family of weighted quadratic risks: for every $\Sigma\succ0$,
\begin{equation}\mck{\mcN{19}}\label{eq:variational}
 \det(\Sigma)^{1/d}=\frac1d\inf_{W\succ0:\,\det W=1}\Tr[W\Sigma],
\end{equation}
since for $\det W=1$ the matrix $\Sigma^{1/2}W\Sigma^{1/2}$ has determinant $\det\Sigma$ and trace at least $d(\det\Sigma)^{1/d}$ by the arithmetic--geometric mean inequality, with equality for $W=(\det\Sigma)^{1/d}\Sigma^{-1}$. Let 
\begin{equation}
B(W):=\inf_{\mathsf M}\Tr[W\bar\Sigma_{\mathsf M}]    
\end{equation}
be the optimal weighted Bayes risk, optimized over all measurements $M$, each leading to average covariance matrix $\bar\Sigma_M$. Using the definition of error volume and \eqref{eq:variational}, then exchanging the two infima, we get
\begin{equation}\label{eq:CW}
 V^{\min}(\bTheta|R) =\frac1d\inf_{W\succ0:\,\det W=1}B(W),\qquad\text{hence}\qquad B(W)\geq d\,(\det W)^{1/d}\,V^{\min}(\bTheta|R)\quad\forall\,W\succ0.
\end{equation}
In the local, diffuse-prior limit $B(W)$ is the Holevo Cram\'er--Rao bound $B_H(W)$~\cite{HolevoBook}, which is asymptotically attainable~\cite{YamagataFujiwaraGill2013,GillGuta2013}. Our bounds therefore select one coordinate-independent point of the attainable covariance region described by $W\mapsto B_H(W)$. There is no universal ordering with a fixed-weight Holevo bound, which is tailored to that weight; on the other hand the error-volume ratio of two parties is invariant under linear reparametrizations $\bTheta\to A\bTheta$, a property that weighted traces do not have, while our bound clearly does. 

\section{Asymptotic regime}\label{sec:asymptotics}

Throughout this section the experiment is repeated $n$ times on independent copies, the same $\btheta$ acting on every round, allowing any adversary to perform collective attacks across rounds, i.e., to measure the transmitted states with a joint POVM, but not general-coherent, i.e., each transmitted state is acted upon with the same independent channel, rather than a joint one. We first study the general properties of the correction coefficient $\kappa_A$ and when it can be expected to converge to unit asymptotically, then we study a specific case where local asymptotic normality (LAN) and its quantum counterpart (QLAN) hold, which is of broad applicability in practice.

\subsection{The correction factor \texorpdfstring{$\kappa_A$}{kappa\_A} and large-\texorpdfstring{$n$}{n} behaviour of the limit}\label{sec:kappa}
Here we study the behaviour of the correction factor in the main Theorem~\ref{thm:privacy}. We start with an exact expression, providing the main interpretation of when it differs from unit, and then study general asymptotic properties. 

\begin{mainprop}[Exact finite-size correction; factor $\kappa_A$ of Eq.~(2) of the main text]\label{prop:kappa}
Let $p_a$ be the posterior density of $\bTheta$ given Alice's data $a=(c,x_A)$, with mean $\mu_a$ and covariance $\Sigma_a$; let $g_a$ be the Gaussian density with the same mean and covariance, and $\bar\Sigma=\E_a\Sigma_a$. Then
\begin{equation}\mck{\mcN{17}}\label{eq:kappa_exact}
 \kappa_A=\exp\Bigl(-\frac2d\,\Delta_A\Bigr),\qquad
 \Delta_A=\underbrace{\E_aD(p_a\Vert g_a)}_{\text{non-Gaussianity}}+\underbrace{\tfrac12\bigl(\log\det\bar\Sigma-\E_a\log\det\Sigma_a\bigr)}_{\text{heterogeneity of the covariances}},
\end{equation}
with both terms non-negative, so that \eqref{eq:privacy} reads $V_E^{\min}/V_A\geq\exp[\frac2d(I_A-\Iacc_E-\Delta_A)]$. \tagorder\ To leading order,
\begin{equation}\label{eq:kappa_expansion}
 \Delta_A\simeq\frac1{12}\,\E_a\bigl\Vert\cC^{(3)}_a\bigr\Vert_F^2+\frac14\,\E_a\Tr\bigl[\delta_a^2\bigr],\qquad
 \delta_a:=\bar\Sigma^{-1/2}(\Sigma_a-\bar\Sigma)\bar\Sigma^{-1/2},
\end{equation}
where $\cC^{(3)}_a$ is the third-cumulant tensor of the standardized posterior variable $\Sigma_a^{-1/2}(\bTheta-\mu_a)$, $\Vert\cdot\Vert_F$ is the Frobenius norm, and the neglected terms are of order $\E_a\Vert\cC^{(4)}_a\Vert_F^2$ and $\E_a\Tr[\delta_a^3]$.
\inwords{The price of converting Alice's information into an error is the sum of two non-negative terms: how non-Gaussian her posteriors are, and how much their covariance varies from outcome to outcome.}
\end{mainprop}
\begin{proof}
Since $\log g_a$ is a quadratic form and $p_a$, $g_a$ share first and second moments, $-\int p_a\log g_a=H(g_a)$, hence $H(p_a)=\frac12\log\det(2\pi e\,\Sigma_a)-D(p_a\Vert g_a)$. Averaging over $a$ and using \eqref{eq:defs}, we have
\begin{equation}
     \log N(\bTheta|C,X_A)=\frac1d\E_a\log\det\Sigma_a-\frac2d\E_aD(p_a\Vert g_a),
\end{equation}
while $\log V(\bTheta|C,X_A)=\frac1d\log\det\bar\Sigma$; their difference is \eqref{eq:kappa_exact}. For the expansion, the relative entropy of a density from the Gaussian with the same moments is, to leading order of its Edgeworth expansion, $\frac1{12}$ of the squared norm of its standardized third cumulants~\cite{Comon1994}; and
\begin{equation}
     \log\det\Sigma_a=\log\det\bar\Sigma+\Tr\delta_a-\frac12\Tr\delta_a^2+O(\delta_a^3)
\end{equation}
with $\E_a\delta_a=0$.
\end{proof}

By Proposition~\ref{prop:kappa}, $\kappa_A\to1$ for $n\rightarrow\infty$ if and only if \emph{both} the posteriors become Gaussian \emph{and} their covariances become independent of the outcome. In the following, we analyse when this is the case asymptotically. 

\begin{remark}[Asymptotic value of $\kappa_A$]\label{rem:kappa_limit}
\tagcond{Bernstein--von Mises, uniform integrability}\ 
For a fixed prior $\pi$ and $n$ rounds i.i.d.\ given $\bTheta$, the large-$n$ behaviour of $\kappa_A$ follows from two
standard results, essentially guaranteeing that the posterior becomes Gaussian asymptotically. If the Bernstein--von Mises theorem~\cite{vdVaartBook} holds, including convergence of the posterior
covariance, then $n\,\Sigma(\bTheta|c^n,x_A^n)\to F_A(\btheta_0)^{-1}$, with $F_A$ evaluated at the true value $\btheta_0$. Furthermore, 
provided that $n\Sigma$ is uniformly integrable over the outcomes, we can apply the Clarke--Barron theorem~\cite{Clarke1990}:
\begin{equation}\label{eq:clarke_barron}
    I(\bTheta:C^n,X_A^n)=\frac d2\log\frac{n}{2\pi e}+h(\pi)+\frac12\E_\pi\log\det F_A+o(1),
\end{equation}
 then
$n\,N(\bTheta|C^n,X_A^n)\to\exp(-\frac1d\E_\pi\log\det F_A)$. Taking the ratio of error volume and entropy power, and substituting their limits we get
\begin{equation}\mck{\mcN{18}}\label{eq:kappa_infty}
 \lim_{n\to\infty}\kappa_A=\kappa_\infty:=\frac{\exp\bigl(\frac1d\,\E_\pi\log\det F_A^{-1}\bigr)}{\det\bigl(\E_\pi F_A^{-1}\bigr)^{1/d}}\leq1,
\end{equation}
where the inequality is Jensen's inequality for the strictly concave function $\log\det$, with equality if and only if
$F_A$ is constant over the prior. For $d=1$, $\kappa_\infty$ is the ratio between the geometric and the arithmetic mean
of $1/F_A$ over the prior, and $\kappa_\infty\simeq\exp[-\frac12\Var_\pi(\log F_A)]$ for weakly varying information.
Hence $\kappa_A$ does not approach one asymptotically unless the Fisher information is uniform over the prior; the gap quantifies how much prior-averaging of a non-uniform $F_A$ costs in the conversion between information and error.

In light of \eqref{eq:kappa_infty}, the limit $\kappa_A\to1$ holds in the following situations where a parameter-independent covariance can be guaranteed asymptotically:
\begin{enumerate}
        \item \emph{Homogeneous information}: $F_A$ is constant over the prior, as in covariant (shift) models, under the
    conditions of \eqref{eq:kappa_infty}; the Gaussian
    displacement model of Sec.~\ref{sec:cv} is the extreme instance, with $\kappa_A=1$ at every $n$.
        \item \emph{Local prior}: the prior concentrates around a point $\btheta_0$ in the interior of the parameter space,
 $\bTheta=\btheta_0+r_n\bm U$ with $\bm U$ of fixed density $g$ and $r_n\to0$. Then $F_A$ is asymptotically constant
 on the support of the prior, and $\kappa_A\to1$ provided the posteriors of the limit experiment are Gaussian; we study this in more detail in Sec.~\ref{sec:local} 
\end{enumerate}
For a fixed prior with non-constant $F_A$, instead, the bound \eqref{eq:privacy} retains the prefactor $\kappa_\infty<1$.
\end{remark}

\tagsketch\ We note that the conditions for $\kappa_A\to1$ can fail in practice. A Fisher information $F_A$ that varies over the
prior gives $\kappa_A\to\kappa_\infty<1$ (Remark~\ref{rem:kappa_limit}). More drastically, uniform integrability of
$n\Sigma$ can fail even though the Bernstein--von Mises theorem holds pointwise: the error volume then decays more
slowly than $n^{-1}$ while the entropy power still decays as $n^{-1}$, so that $\kappa_A\to0$. This is the case for
the typical example of a phase uniformly distributed on the whole circle: when the true value lies within a few standard
deviations of the point where the circle is cut, the posterior is split between the two ends of the interval, and its
variance is of order one instead of $n^{-1}$. Although such values have vanishing prior probability, they dominate the
average posterior covariance, giving $V=O(n^{-1/2})$ and $\kappa_A=O(n^{-1/2})$. The bound~\eqref{eq:privacy} remains
valid but loses its strength; this is an artefact of the Euclidean error volume for a periodic parameter, and it is avoided by a prior
supported on an arc or concentrated by a preliminary public estimate. A similar loss, $\kappa_A=O(n^{-1/4})$, occurs at
zeros of $F_A$ within the support of the prior.

\begin{remark}[Asymptotic value of the bound]\label{rem:global_exponent}
\tagheur\ 
Both total informations grow as $\frac d2\log n$, so that the logarithmic terms cancel in \eqref{eq:privacy} and the
bound tends to an $n$-independent value; for Alice, this follows from \eqref{eq:clarke_barron}. 

For example, for $d=1$
and a fixed prior, if Eve's optimal strategy is locally efficient with quantum Fisher information $J_E^{\rm tot}(\theta)$
per round (including the public record and her quantum state), one expects
\begin{equation}\label{eq:global_bound}
 \lim_{n\to\infty}\frac{V_E^{\min}(\Theta|C^n)}{V(\Theta|C^n,X_A^n)}\geq\kappa_\infty\exp\bigl[\E_\pi\log F_A-\E_\pi\log J_E^{\rm tot}\bigr]
 =\frac{\exp\bigl(\E_\pi\log (J_E^{\rm tot})^{-1}\bigr)}{\E_\pi F_A^{-1}}.
\end{equation}
This is consistent with, and by Jensen's inequality weaker than, the ratio $\E_\pi (J_E^{\rm tot})^{-1}/\E_\pi F_A^{-1}$
of the asymptotic Bayesian Cram\'er--Rao bounds, the two coinciding for constant $J_E^{\rm tot}$.
\end{remark}

\subsection{Local asymptotic regime}\label{sec:local}
Here we consider the typical case where a preliminary estimate on $n_0$ rounds is made public and included in $C$, and it leads to an asymptotically local Gaussian prior around $\btheta_0$; then define the local parameter $\bU=\sqrt n(\bTheta-\btheta_0)$, with
prior $\pi_R$ given by $\cN(0,\Sigma_0)$ conditioned on the ball $K_R=\{\Vert\bu\Vert\leq R\}$. Error volumes of $\bU$ are $n$ times those of
$\bTheta$, so that their ratios are unchanged. We write $\rho_{n,\bu}:=\omega_{CE,\btheta_0+\bu/\sqrt n}^{\otimes n}$ for
the state of the public record and of Eve's systems, and $P^n_{\bu}$ for the law of Alice's record $(C,X_A)^n$.

We start with standard assumptions guaranteeing the existence of Gaussian limits for both quantum states and classical random variables:
\begin{assumption}[Regular attack]\label{ass:regular_attack}
(i) The one-round model of $(C,X_A)$ is differentiable in quadratic mean at $\btheta_0$, with Fisher information
$F_A:=F_A(\btheta_0)\succ0$.
(ii) The one-round state $\omega_{CE,\btheta}$ is finite-dimensional, twice continuously differentiable in a
neighbourhood of $\btheta_0$ with $\btheta$-independent support, and satisfies the hypotheses of the strong QLAN
theorem~\cite{KahnGuta2009} at $\btheta_0$.
\end{assumption}
Indeed, under (i), classical LAN in its strong form~\cite{vdVaartBook,LeCamYangBook} gives Markov kernels $T_n$ such that 
\begin{equation}
    \sup_{\bu\in K_R}\Vert T_nP^n_{\bu}-\cN(\bu,F_A^{-1})\Vert_\TV\to0,
\end{equation}
while under (ii), Ref.~\cite{KahnGuta2009} gives a
Gaussian shift experiment $\{\Phi_{\bu}\}$ (classical Gaussian variables and displaced Gaussian states, with means linear
in $\bu$), whose symmetric-logarithmic-derivative (SLD) quantum Fisher information is $J_E^{\rm tot}:=J(\omega_{CE,\btheta_0})$, and quantum channels $\mathsf S_n$ such that
\begin{equation}\label{eq:gaussian_limit_qlan}
    \epsilon_n:=\sup_{\bu\in K_R}\Vert\mathsf S_n(\Phi_{\bu})-\rho_{n,\bu}\Vert_1\to0.
\end{equation}

Based on these assumptions, the only thing we have to check is that the Gaussian limit on states is also inherited by the accessible information of Eve (similar reasoning works also for the Holevo quantity). 
\begin{lemma}[Uniform divergence bound]\label{lem:div}
For every $R$ there are $c_R<\infty$ and $n_R$ such that $D(\rho_{n,\bu}\Vert\rho_{n,\bv})\leq c_R\Vert\bu-\bv\Vert^2$
for all $\bu,\bv\in K_R$ and $n\geq n_R$.
\end{lemma}
\begin{proof}
By additivity, $D(\rho_{n,\bu}\Vert\rho_{n,\bv})=n\,D(\omega_{\btheta_0+\bu/\sqrt n}\Vert\omega_{\btheta_0+\bv/\sqrt n})$.
On the common support $\log\omega_{\btheta'}$ is $C^2$, so $(\btheta,\btheta')\mapsto D(\omega_{\btheta}\Vert\omega_{\btheta'})$
is $C^2$ near $(\btheta_0,\btheta_0)$, and it vanishes with zero gradient at $\btheta=\btheta'$. Hence
$D(\omega_{\btheta}\Vert\omega_{\btheta'})\leq c\Vert\btheta-\btheta'\Vert^2$ on a neighbourhood of $\btheta_0$, which
contains $\btheta_0+K_R/\sqrt n$ for $n\geq n_R$.
\end{proof}

\begin{lemma}[Upper semicontinuity of accessible information]\label{prop:acc_limit}
$\limsup_{n\to\infty}\Iacc(\pi_R;\{\rho_{n,\bu}\})\leq\Iacc(\pi_R;\{\Phi_{\bu}\})$.
\end{lemma}
\begin{proof}
Fix $\delta>0$ and partition $K_R$ into $L$ cells of diameter at most $\delta$; let $Q$ be the index of the cell
containing $\bU$. For any POVM $M$ on $\rho_{n,\bU}$ with outcome $X$, $I(\bU:X)=I(Q:X)+I(\bU:X|Q)$.

The second term is at most the Holevo quantity of the within-cell ensembles, hence at most
\begin{equation}
    \max_q\sup_{\bu,\bv\in{\rm cell}\,q}D(\rho_{n,\bu}\Vert\rho_{n,\bv})\leq c_R\delta^2
\end{equation}
by Lemma~\ref{lem:div}.

For the first term, let $X'$ be the outcome of the same POVM applied to $\mathsf S_n(\Phi_{\bU})$, i.e., of the POVM
$\mathsf S_n^\dagger(M)$ on $\Phi_{\bU}$. Then, by \eqref{eq:gaussian_limit_qlan}, the joint laws of $(Q,X)$ and $(Q,X')$ are within total variation $\epsilon_n/2$. Since $Q$ takes $L$ values, by continuity of the conditional entropy~\cite{CoverThomasBook} we have
$I(Q:X)\leq I(Q:X')+\frac{\epsilon_n}2\log L+h(\epsilon_n)$, with $h(\epsilon)\to0$.
Moreover $I(Q:X')\leq I(\bU:X')\leq\Iacc(\pi_R;\{\Phi_{\bu}\})$ by data processing.

The bounds are uniform in the POVM, so we can take $n\to\infty$ and then $\delta\to0$ to obtain the result.
\end{proof}

As a consequence, we can now construct the Gaussian limit separately for Eve and Alice, and obtain a cancellation of the correction coefficient asymptotically.
\begin{mainthm}[Asymptotic privacy bound]\label{thm:asymptotic}
Under Assumption~\ref{ass:regular_attack},
\begin{equation}\label{eq:asymptotic}
 \lim_{R\to\infty}\liminf_{n\to\infty}\frac{V_E^{\min}(\bU|C^n)}{V(\bU|C^n,X_A^n)}
 \geq\exp\Bigl[\frac2d\bigl(I_A^G-\Iacc_E{}^{\!,G}\bigr)\Bigr],
\end{equation}
where $I_A^G=\frac12\log\det(\1+\Sigma_0F_A)$ is Alice's information in her limit Gaussian shift
model $\cN(\bu,F_A^{-1})$, and $\Iacc_E{}^{\!,G}=\Iacc(\cN(0,\Sigma_0);\{\Phi_{\bu}\})$ is the accessible information of the
limiting Gaussian shift model of the public record and Eve's systems; both are computed with the Gaussian prior
$\cN(0,\Sigma_0)$.
\inwords{For a prior that is locally Gaussian on the scale $n^{-1/2}$ of the statistical error, the ratio of the error volumes is asymptotically bounded by the information difference of the two limiting Gaussian shift experiments, with no correction factor.}
\end{mainthm}
\begin{idea}
Eve and Alice are treated separately, because the bound needs an upper bound on Eve's information but an upper bound on Alice's \emph{error}. For Eve, QLAN maps her states to a Gaussian shift up to a vanishing trace distance, and the accessible information is upper semicontinuous along this limit (Lemma~\ref{prop:acc_limit}). For Alice, the Bayes risk of estimators restricted to the ball $K_R$ is Lipschitz in total variation, so that strong LAN transfers the risk of the Gaussian shift. The limit $R\to\infty$ then removes the truncation of the prior.
\end{idea}
\begin{proof}

For Eve, fix $M_E$, possibly depending on $C^n$. Theorem~\ref{thm:conversion} gives
\begin{equation}
    V(\bU|C^n,X_E)\geq N(\pi_R)\exp[-\frac2d I(\bU:C^n,X_E)].
\end{equation}
Since $(C^n,X_E)$ is the outcome of a POVM on $\rho_{n,\bU}$,
$I(\bU:C^n,X_E)\leq\Iacc(\pi_R;\{\rho_{n,\bu}\})$, a bound uniform in $M_E$. Minimizing over $M_E$ and using the upper
semicontinuity of Lemma~\ref{prop:acc_limit}, we obtain
\begin{equation}
    \liminf_nV_E^{\min}\geq N(\pi_R)\exp[-\frac2d\Iacc(\pi_R;\{\Phi_{\bu}\})].
\end{equation}

For Alice, we cannot use upper semicontinuity as her information quantity requires a lower bound in the main theorem. We thus employ the Bayes-risk formulation of~\eqref{eq:variational}; for any $W\succ0$, restricting estimators to the convex set $K_R$ bounds the loss by $4R^2\Vert W\Vert$, so the
Bayes risk is Lipschitz in total variation; combined with monotonicity under the map $T_n$, this gives
\begin{equation}
    \limsup_n\Tr[W\bar\Sigma(\bU|C^n,X_A^n)]\leq\Tr[W\bar\Sigma^G_R],
\end{equation}
with $\bar\Sigma^G_R$ the average posterior covariance
of $\cN(\bu,F_A^{-1})$ under $\pi_R$. Taking the infimum over $W$ we then get the error-volume bound
\begin{equation}
    \limsup_nV(\bU|C^n,X_A^n)\leq\det(\bar\Sigma^G_R)^{1/d}.
\end{equation}

Finally, in the limit $R\to\infty$ we have $N(\pi_R)\to\det(\Sigma_0)^{1/d}$ and $\bar\Sigma^G_R\to(\Sigma_0^{-1}+F_A)^{-1}$ straightforwardly.
Since mutual information is concave in the prior for every measurement,
$\Iacc(\cN(0,\Sigma_0);\{\Phi_{\bu}\})\geq p_R\,\Iacc(\pi_R;\{\Phi_{\bu}\})$, where $p_R\to1$ is the probability of $K_R$ under $\cN(0,\Sigma_0)$, so that
\begin{equation}
    \limsup_R\Iacc(\pi_R;\{\Phi_{\bu}\})\leq\Iacc_E{}^{\!,G}.
\end{equation}
Collecting the three bounds, and observing that, for Alice's limit Gaussian model it holds
$\det(\Sigma_0)^{1/d}\det(\Sigma_0^{-1}+F_A)^{1/d}=e^{\frac2dI_A^G}$, we obtain \eqref{eq:asymptotic}.
\end{proof}
For example, for $d=1$, Eve's limit experiment has SLD quantum Fisher information $J_E^{\rm tot}$, the sum of the Fisher
information of the public record and the average SLD quantum Fisher information of Eve's conditional states. It is attained by
measuring the SLD quadrature, and by the hierarchy~\eqref{eq:hierarchy_VT} no measurement gives more information, so
that $\Iacc_E{}^{\!,G}=\frac12\log(1+\Sigma_0J_E^{\rm tot})$ and
\begin{equation}\label{eq:scalar_limit}
 \exp\bigl[2(I_A^G-\Iacc_E{}^{\!,G})\bigr]=\frac{\Sigma_0^{-1}+F_A}{\Sigma_0^{-1}+J_E^{\rm tot}}
 \xrightarrow[\Sigma_0\to\infty]{}\frac{F_A}{J_E^{\rm tot}},
\end{equation}
the ratio of the Bayesian Cram\'er--Rao (van Trees) bounds of the two parties. This is a version of the general expectation \eqref{eq:global_bound}, specifically proved in our local Gaussian limit of interest. For $d>1$ and non-commuting SLDs,
$\Iacc_E{}^{\!,G}$ is the accessible information of a multiparameter Gaussian shift, which is limited by the
impossibility of measuring incompatible parameters jointly (Sec.~\ref{sec:VT}).

\section{Continuous-variable displacement sensing}\label{sec:cv}
Here we establish the optimality of Gaussian attacks for displacement sensing in continuous-variable (CV) quantum networks with an arbitrary number of Bobs, where the legitimate users employ only Gaussian operations and use the check rounds to estimate the mean and covariance matrix (CM) of the quantum state they share, honestly. A single theorem covers the eavesdropper and any coalition of untrusted Bobs, in the framework of Sec.~\ref{sec:purification}. We then reduce the Gaussian worst case to a one-round problem, give computable bounds, and work out two examples: for an eavesdropper with a single Bob, and for two untrusted Bobs (Sec.~\ref{sec:cv_tools}).

\begin{herefig}
\centering
\begin{tikzpicture}[x=1cm,y=1cm]
\node[dep] (prop) at (0,0) {Lemma~\ref{lem:properties}\\ structure of the leakage};
\node[dep] (cont) at (3.25,0) {Theorem~\ref{thm:continuity}\\ continuity};
\node[depmain] (ext) at (6.5,0) {Theorem~\ref{thm:extremality}\\ Gaussian attacks\\ are optimal};
\node[dep] (dec) at (9.75,0) {Lemma~\ref{lem:decoupling}\\ public record, one round};
\node[dep] (sand) at (13.0,0) {Proposition~\ref{prop:LG}\\ $I^{\rm G}_{\mathsf U}\leq\Iacc\leq\chi_{\mathsf U}$};
\node[depext] (conv) at (3.25,-1.45) {Theorem~\ref{thm:conversion}\\ information $\to$ error};
\node[dep] (alice) at (6.5,-1.45) {Proposition~\ref{thm:alice_cv}\\ Alice, linear estimator};
\node[depmain] (cor) at (9.75,-1.45) {Corollary~\ref{cor:privacy_cv}\\ certificate ${\cal R}_g$, no $\kappa_A$};
\draw[darr] (prop) -- (cont);
\draw[darr] (cont) -- (ext);
\draw[darr] (prop.north) -- ++(0,0.3) -| (ext.north);
\draw[darr] (dec) -- (sand);
\draw[darr] (ext.south east) -- (cor.north west);
\draw[darr] (dec) -- (cor);
\draw[darr] (sand.south west) -- (cor.north east);
\draw[darr] (alice) -- (cor);
\draw[darr] (conv.south) -- ++(0,-0.3) -| (cor.south);
\node[dep] (steer) at (9.75,-3.5) {Proposition~\ref{prop:steering}\\ Eve steers $AB$\\ to $\gamma\preceq\Gamma$};
\node[depmain] (abc) at (9.75,-4.75) {Theorem~\ref{thm:abc}\\ eavesdropper: $x_\star$};
\node[dep] (iso) at (9.75,-6.0) {Lemma~\ref{lem:isotropic}\\ isotropic prior};
\node[depmain] (bob) at (9.75,-7.25) {Theorem~\ref{thm:IG_BE}\\ untrusted Bob: $\varphi^\star$};
\node[dep] (res) at (0,-6.0) {Lemma~\ref{lem:resolvent}\\ resolvent from\\ $\Gamma$ alone};
\node[dep] (phi) at (3.25,-6.0) {Lemma~\ref{lem:phi}\\ the function $\varphi(\mu)$};
\node[dep] (price) at (6.5,-6.0) {Lemma~\ref{lem:price}\\ price of a\\ measurement};
\node[dep] (spec) at (3.25,-7.9) {Lemmas~\ref{lem:spectra}, \ref{lem:spectra_BE}\\ spectra: $\chi_E$, $\chi_{BE}$};
\node[depout] (bandE) at (13.0,-4.75) {Eq.~\eqref{eq:privband}, \MTfigCVEve\\ ${\cal R}_\chi\leq{\cal R}_g\leq{\cal R}_{\rm G}$};
\node[depout] (bandB) at (13.0,-7.25) {Corollary~\ref{cor:two_bobs},\\ Eq.~\eqref{eq:privband_bobs}, \MTfigCVBobs};
\draw[darr] (res) -- (phi);
\draw[darr] (phi) -- (price);
\draw[darr] (phi) -- (spec);
\draw[darr] (price.east) -- ++(0.35,0) |- (abc.west);
\draw[darr] (price.east) -- ++(0.35,0) |- (bob.west);
\draw[darr] (steer) -- (abc);
\draw[darr] (iso) -- (abc);
\draw[darr] (iso) -- (bob);
\draw[darr] (abc) -- (bandE);
\draw[darr] (bob) -- (bandB);
\draw[darr] (spec.east) -- (11.35,-7.9) |- ([yshift=-5pt]bandB.west);
\draw[darr] (11.35,-7.9) |- ([yshift=-5pt]bandE.west);
\begin{scope}[on background layer]
\node[draw=black!35,dashed,rounded corners=4pt,fit=(steer)(res)(spec)(bandE)(bandB),inner sep=7pt] (exbox) {};
\end{scope}
\node[font=\sffamily\scriptsize,anchor=north west,text=black!70] at (exbox.north west) {\ Sec.~\ref{sec:cv_tools}: evaluation for the standard form $\Gamma(a,b,c)$};
\draw[darr] (cor.east) -| (bandE.north);
\end{tikzpicture}
\caption{Logical dependencies of Sec.~\ref{sec:cv}. Top: results valid for any number of modes and any coalition. Dashed frame: closed-form evaluation for the two examples. Blue: results quoted in the main text; green: quantities plotted there.}
\label{fig:dep_cv}
\end{herefig}

\subsection{Conventions and protocol}\label{sec:cv_conventions}

For $k$ bosonic modes let the quadrature operators vector be $\br=(x_1,p_1,\ldots,x_k,p_k)\tp$ with $[r_j,r_l]=i\Omega_{jl}$, $\Omega=\bigoplus_{j=1}^k\bigl(\begin{smallmatrix}0&1\\-1&0\end{smallmatrix}\bigr)$. The covariance matrix of a state is $\Gamma_{jl}=\langle\{\Delta r_j,\Delta r_l\}\rangle$, with $\Delta r_j = r_j - \langle r_j\rangle$, so that the vacuum has CM $\Gamma=\1$ and physical CMs obey $\Gamma+i\Omega\succeq0$. Displacements are $D(\bxi)=e^{i\br\tp\Omega\bxi}$, acting as $D(\bxi)^\dagger\br D(\bxi)=\br+\bxi$ on quadratures, and heterodyne detection is the POVM $\cH(d\by)=(2\pi)^{-k}\proj{\by}\,d^{2k}\by$ with $\ket{\by}=D(\by)\ket0$. The characteristic function of a CV state is $\chi_\rho(\bxi) = \Tr{D(\bxi) \rho}$. The Gaussian state with CM $\Gamma$ is denoted $\rhoG(\Gamma)$, irrespectively of its mean, which is irrelevant in the following, and its entropy is
\begin{equation}\label{eq:SG}
 \SG(\Gamma)=\sum_{j=1}^kg\Bigl(\frac{\nu_j-1}{2}\Bigr),\qquad g(x)=(x+1)\log(x+1)-x\log x,
\end{equation}
with $\nu_j\geq1$ the symplectic eigenvalues of $\Gamma$. For one mode, a complex displacement $\alpha=(\theta_x+i\theta_p)/\sqrt2$ with circular Gaussian prior of variance $\sigma$ corresponds to two real random variables $(\theta_x,\theta_p)\tp\sim\cN(0,\sigma\1_2)$.

\paragraph*{Protocol.} We use the setting of Sec.~\ref{sec:purification}, with Alice holding $m_A$ modes and each Bob one mode, $B=B_1\cdots B_m$. During check rounds no parameter is encoded, and the measurements are employed to estimate the first and second moments of $\rho_{AB}$, with resulting CM
\begin{equation}\label{eq:Gamma_blocks}
 \Gamma=\begin{pmatrix}\Gamma_A&\Gamma_{AB}\\\Gamma_{AB}\tp&\Gamma_B\end{pmatrix},
\end{equation}
where $\Gamma_A$ is $2m_A\times2m_A$, $\Gamma_{AB}$ is $2m_A\times2m$ and $\Gamma_B$ is $2m\times2m$. During estimation rounds an unknown displacement $D(\btheta_j)$ acts on the mode of Bob $j$, the same in every round; the parameter is $\btheta=(\btheta_1,\ldots,\btheta_m)\in\R^{2m}$, so that $d=2m$, with prior $\cN(0,\Sigma)$, $\Sigma\succ0$, possibly correlated among the Bobs. In an honest run every Bob heterodynes and publishes his outcome, and we write the public record of round $i$ as $\by_i\in\R^{2m}$ ; Alice heterodynes and keeps her outcome $\bx_i\in\R^{2m_A}$ private. For a coalition $\mathsf U$ we denote by $\Sigma_{\mathsf U}$ the block of the prior covariance of $\btheta_{\mathsf U}$, and similarly for $\mathsf H$.

The source is untrusted: $\rho_{AB}$ is an arbitrary finite-energy state compatible with the checked moments, and any deviation from Gaussianity is attributed to whoever controls it. The adversaries are the receivers of Sec.~\ref{sec:purification}; since the check rounds fix only the CM, the main issue is optimizing their total information over all the states compatible with $\Gamma$, which we tackle next.

\subsection{Gaussian extremality for the accessible information}\label{sec:extremality}
We start by defining the functional that we aim to optimize with respect to the choice of the source state for a general coalition $\mathsf U$. All formulas generalize straightforwardly to linear combinations of the parameters.

\begin{definition}[Leakage functional]\label{def:leakage}
Let $\omega$ be a finite-energy state on $A^nB^n$, $n\geq1$, where each round consists of Alice's system $A$ and of the Bobs' modes $B=B_1\cdots B_m$. The parameter $\btheta\sim\cN(0,\Sigma)$ is encoded in every round, $D_B(\btheta):=\bigotimes_{i=1}^n\bigotimes_{j=1}^mD_{B_j}(\btheta_j)$. For a coalition $\mathsf U$, the modes of the Bobs in $\mathsf H$ in all the rounds are \emph{published} and those of the Bobs in $\mathsf U$ are \emph{retained}, as in Sec.~\ref{sec:purification}. Let $\Psi_{ABE}$ be a purification of $\omega$ and let $\cN_{\mathsf U}:=\cH_{B_{\mathsf H}}\otimes{\rm id}_{B_{\mathsf U}}$ be the \emph{cheating} channel that heterodynes the published modes, with classical outcome $Y_{\mathsf H}$, and leaves the retained ones untouched. The output of the cheating channel, representing the dishonest parties, holds the state $R_{\btheta}:=(\cN_{\mathsf U}\otimes{\rm id}_E)[D_B(\btheta)\,\omega_{BE}\,D_B(\btheta)^\dagger]$, with $\omega_{BE}=\Tr_A\Psi_{ABE}$, and we set
\begin{equation}\label{eq:leakage}
 \cL_{\mathsf U}(\omega;\Sigma):=\Iacc\bigl(\cN(0,\Sigma);\{R_{\btheta}\}\bigr)=\sup_{\rm POVM}I(\btheta:Y_{\mathsf H}, Z),
\end{equation}
where the supremum is over POVMs on $B_{\mathsf U}E$ that may depend on $Y_{\mathsf H}$, i.e., the total public information. We omit the dependence on the prior $\Sigma$ when irrelevant or clear from the context.
\end{definition}

The leakage is the total information \eqref{eq:IaccU} of the receiver $S=B_{\mathsf U}^nE$; in the notation of Sec.~\ref{sec:purification}, for collective attacks, $\omega=\rho^{\otimes n}$,
\begin{equation}
\Iacc_{E,n}(\rho)=\cL_{\varnothing}(\rho^{\otimes n}),\qquad \Iacc_{\mathsf U, n}(\rho)\leq \Iacc_{\mathsf U E, n}(\rho)=\cL_{\mathsf U}(\rho^{\otimes n}),
\end{equation}
and $\cL_{\mathsf U}$ is monotone in the coalition by \eqref{eq:monotone_U}. In the main text, $\Iacc_{E,n}(\omega)$ is $\cL_{\varnothing}(\omega;\Sigma)$ and its value for the Gaussian state with the same first and second moments is written $\Iacc_{E,n}(\Gamma^{(n)};\Sigma):=\cL_{\varnothing}\bigl(\rhoG(\Gamma^{(n)});\Sigma\bigr)$.

The proof of Gaussian extremality also uses two independent copies of the parameter. For a state $\omega_{12}$ of two blocks of $n$ rounds each, we denote by $\cL^{(2)}_{\mathsf U}(\omega_{12})$ the leakage of the pair $(\btheta^{(1)},\btheta^{(2)})$ of independent $\cN(0,\Sigma)$ parameters encoded on block 1 and on block 2, respectively, the published and retained modes being those of the Bobs in $\mathsf H$ and in $\mathsf U$ in both blocks.

The following properties of the leakage are needed for the optimality proof:
\begin{lemma}[Structural properties]\label{lem:properties}
For every coalition $\mathsf U$:
\begin{enumerate}[label=(\alph*)]
\item \emph{Purification freedom.} $\cL_{\mathsf U}(\omega)$ does not depend on the chosen purification, and it cannot increase if the cheating channel is applied to an arbitrary extension $\omega_{ABE'}$ of $\omega$ instead of a purification.
\item \emph{Known displacements invariance.} A parameter-independent displacement of $\omega$ does not change $\cL_{\mathsf U}(\omega)$.
\item \emph{Parity and copy-mixing invariance.} Let $U_A$ be any unitary on Alice's systems.
 \begin{enumerate}[label=(\roman*)]
 \item If $P_B$ is the parity of all the Bob modes, $\cL_{\mathsf U}\bigl((U_A\otimes P_B)\,\omega\,(U_A\otimes P_B)^\dagger\bigr)=\cL_{\mathsf U}(\omega)$.
 \item If $U_h$ mixes every Bob mode of block~1 with the corresponding mode (same round, same Bob) of block~2 on a balanced beam splitter, $\cL^{(2)}_{\mathsf U}\bigl((U_A\otimes U_h)\,\omega_{12}\,(U_A\otimes U_h)^\dagger\bigr)=\cL^{(2)}_{\mathsf U}(\omega_{12})$.
 \end{enumerate}
\item \emph{Flag concavity.} For $\bar\omega=\sum_jp_j\omega_j$, it holds $\cL_{\mathsf U}(\bar\omega)\geq\sum_jp_j\cL_{\mathsf U}(\omega_j)$.
\item \emph{Independent-block subadditivity.} If $\omega_{12}$ has block marginals $\omega_1,\omega_2$, then
$\cL^{(2)}_{\mathsf U}(\omega_{12})\leq\cL_{\mathsf U}(\omega_1)+\cL_{\mathsf U}(\omega_2)$,
with equality for $\omega_{12}=\omega_1\otimes\omega_2$.
\item \emph{Finiteness.} $\cL_{\mathsf U}(\omega)<\infty$ for finite second moments.
\end{enumerate}
\end{lemma}
\begin{proof}
(a) Two purifications are related by an isometry on $E$, which can be absorbed in the POVM; an extension is obtained from a purification by a parameter-independent channel on $E$, under which accessible information cannot increase.

(b) A known displacement shifts the published record by a known constant and acts as a known unitary on the receiver's systems.

(c) $U_A$ disappears when $A$ is traced out. $P_B$ and $U_h$ are passive Gaussian unitaries, $D_B(\bxi)U_S=U_SD_B(S\tp\bxi)$, with $S=-\1$ and $S=h\otimes\1$, acting on each Bob's modes separately. The transformed experiment at $\btheta$ is thus the original one at $O\btheta$, with $O=S$ on the parameters, up to a known relabelling of the published record and a known unitary on the retained modes; $O$ preserves the prior, $\Sigma\oplus\Sigma$ in case (ii).

(d) By (a) the receiver can simulate the flagged extension $\sum_jp_j\psi^{(j)}\otimes\proj j_F$ of $\bar\omega$, with $\psi^{(j)}$ purifying $\omega_j$. Since $F$ is independent of $\btheta$, $I(\btheta:Z,F)=\sum_jp_jI(\btheta:Z|F=j)$; optimize each branch.

(e) For every record $R$, independence gives $I(\btheta^{(1)}\btheta^{(2)}:R)\leq I(\btheta^{(1)}:R|\btheta^{(2)})+I(\btheta^{(2)}:R|\btheta^{(1)})$. At $\btheta^{(2)}=\bt$, a receiver holding a purification of $\omega_1$ holds by (a) block 2 and a purification of $\omega_{12}$; it can encode $\bt$, heterodyne the published modes of block 2 and run the joint strategy, so $I(\btheta^{(1)}:R|\btheta^{(2)}=\bt)\leq\cL_{\mathsf U}(\omega_1)$. Product strategies give equality for product states.

(f) By (a) and \eqref{eq:monotone_U}, give the receiver all of $B$ and a purification of $\omega_B$: a pure-state ensemble of finite mean energy, hence of finite Holevo information.
\end{proof}

\begin{idea}[Idea of the extremality proof]
The leakage cannot decrease under parity $P$ and block-combination operations $U_h$, which can be applied iteratively to the initial non-Gaussian state and lead to a Gaussian state with the same CM asymptotically. In order to conclude that also the leakage tends to that of the limit Gaussian state, one first needs to prove continuity (Theorem~\ref{thm:continuity}).
\end{idea}

\begin{theorem}[Energy-constrained continuity]\label{thm:continuity}
Let $\omega_k\to\omega$  as $k\to\infty$ in trace norm on a fixed number of modes, with a common bound on the covariance matrices of the $B$ marginals. Then $\cL_{\mathsf U}(\omega_k)\to\cL_{\mathsf U}(\omega)$ for every coalition $\mathsf U$.
\end{theorem}
\begin{proof}
Choose Uhlmann purifications with $\frac12\Vert\Psi_k-\Psi\Vert_1\leq\varepsilon_k\to0$; for any fixed strategy, the joint laws of $(\btheta,R)$ for $\Psi_k$ and $\Psi$ are then within $\varepsilon_k$ in total variation. Discretize the parameter space and let $Q_\delta$ be the label of the $\delta$-sided cube containing $\btheta$, and $Q_{L,\delta}$ the same label with the cubes outside $[-L,L]^{2m}$ merged into one symbol, so that it takes $N_{L,\delta}<\infty$ values. By the chain rule, using the conditional independence of $Q_{L,\delta}$ on $\btheta$ given $Q_\delta$, we have
\[
 I(\btheta:R)\lab{a}{\leq} I(Q_{L,\delta}:R)+I(Q_\delta:R|Q_{L,\delta})+I(\btheta:R|Q_\delta)
 \lab{b}{\leq} I(Q_{L,\delta}:R)+H(Q_\delta|Q_{L,\delta})+I(\btheta:R|Q_\delta),
\]
where \labref{a} is the chain rule and \labref{b} bounds a mutual information with an entropy. We now show that the only surviving term in the appropriate limits is the first one, which is also continuous and therefore can be calculated on the limiting state $\omega$.

\emph{First term.} Since $Q_{L,\delta}$ is finite-valued, the Alicki--Fannes--Winter bound~\cite{Winter2016} on $H(Q_{L,\delta}|R)$ gives $|I_k(Q_{L,\delta}:R)-I(Q_{L,\delta}:R)|=:\zeta_{L,\delta}(\varepsilon_k)\to0$, for every strategy.

\emph{Second term.} This term becomes small because the size of $Q_{L,\delta}$ grows with $L$. Indeed, the conditional entropy depends only on the prior and vanishes as $L\to\infty$ at fixed $\delta$, since $H(Q_\delta)<\infty$.

\emph{Third term.} This term becomes small because the size of $Q_\delta$ shrinks as $\delta$ decreases. Fix a cube with centre $\btheta_c$, $\bu=\btheta-\btheta_c$. By Lemma~\ref{lem:properties}(a) and \eqref{eq:monotone_U} we may give the receiver all of $B$ and the canonical purification $\Phi_{BB'}$ of $\omega_B$, whose halves have equal energy; after removing the known central displacement, the cheaters hold the ensemble $\{p_\delta(\bu),D_B(\bu)\ket\Phi\}$ with average state $\bar\rho$, so $I(\btheta:R|Q_\delta)\leq S(\bar\rho)$. Furthermore, thanks to the covariance bound and $p_\delta(\bu)$ being supported on the $\delta$-cube, $\bar\rho$ is $O(\delta)$-close in trace norm to the pure state $\Phi$, and it has energy bounded uniformly in $k$. The energy-constrained continuity of the entropy~\cite{Winter2016} then gives $I(\btheta:R|Q_\delta)\leq\eta(\delta)\to0$, uniformly in $k$, in the cube and in the strategy.

\emph{Limit.} Applying the strategy chosen for $\omega_k$ to $\omega$ and using $I(Q_{L,\delta}:R)\leq\cL_{\mathsf U}(\omega)$, we get $\cL_{\mathsf U}(\omega_k)\leq\cL_{\mathsf U}(\omega)+\zeta_{L,\delta}(\varepsilon_k)+H(Q_\delta|Q_{L,\delta})+\eta(\delta)$. Let $k\to\infty$, then $L\to\infty$, then $\delta\to0$.
\end{proof}

We are then ready to prove the main theorem of this section:
\begin{mainthm}[Optimality of Gaussian attacks]\label{thm:extremality}
Let $\omega$ be a finite-energy state on $A^nB^n$, $B=B_1\cdots B_m$, with CM $\Gamma^{(n)}$. For every $m,n\geq1$ and every coalition $\mathsf U\subseteq\{1,\ldots,m\}$,
\begin{equation}\label{eq:extremality}
 \cL_{\mathsf U}(\omega)\leq\cL_{\mathsf U}\bigl(\rhoG(\Gamma^{(n)})\bigr),
\end{equation}
where $\rhoG(\Gamma^{(n)})$ is the Gaussian state with the same first and second moments as $\omega$.
\inwords{Among all the sources with the same covariance matrix, the Gaussian one leaks the most to any coalition holding the purification. A certificate computed for the Gaussian state from the measured covariance matrix therefore covers arbitrary, possibly non-Gaussian, attacks.}
\end{mainthm}

\begin{proof}[Proof of Theorem~\ref{thm:extremality}]
We follow the Gaussification of Ref.~\cite{WolfGiedkeCirac2006}. By Lemma~\ref{lem:properties}(b) we may take $\omega$ with zero mean.

The first step is symmetrization of the state. Let $P=P_A\otimes P_B$ be the parity of all the modes of $A^nB^n$ and define the symmetrized state $\bar\omega:=(\omega+P\omega P)/2$. Parity preserves the CM, so by Lemma~\ref{lem:properties}(c) and~(d) we have
\begin{equation}
    \cL_{\mathsf U}(\omega) = \frac{\cL_{\mathsf U}(\omega) + \cL_{\mathsf U}(P\omega P)}{2} \leq\cL_{\mathsf U}(\bar\omega).
\end{equation}
Furthermore, $\bar\omega$ is parity-invariant by construction, therefore its characteristic function is even, i.e., $\chi_{\bar \omega}(-\bxi)= \chi_{\bar \omega}(\bxi)$. 

The second step is reduction to a Gaussian state. 
Now take two copies of $\bar\omega$ and apply the operation $U_h$ of Lemma~\ref{lem:properties}(c), which mixes the same modes of each copy on a balanced beam splitter. Consider then the output marginals $\bar\omega_\pm$ of  the output state $U_h(\bar\omega\otimes\bar\omega)U_h^\dagger$; their characteristic functions are
\begin{equation}
    \chi_{\bar\omega_\pm}(\bxi)=\chi_{\bar\omega}(\bxi/\sqrt2)\chi_{\bar\omega}(\pm\bxi/\sqrt2) = \chi_{\bar\omega}(\bxi/\sqrt2)^2,
\end{equation}
where we used evenness; therefore $\bar\omega_+=\bar\omega_-=:\bar\omega_1$. 
Then
\begin{equation}\label{eq:gaussstep}
 2\cL_{\mathsf U}(\bar\omega)\lab{a}{=}\cL^{(2)}_{\mathsf U}(\bar\omega\otimes\bar\omega)\lab{b}{=}\cL^{(2)}_{\mathsf U}\bigl(U_h(\bar\omega\otimes\bar\omega)U_h^\dagger\bigr)\lab{c}{\leq}\cL_{\mathsf U}(\bar\omega_+)+\cL_{\mathsf U}(\bar\omega_-)\lab{d}{=}2\cL_{\mathsf U}(\bar\omega_1),
\end{equation}
by \labref{a} Lemma~\ref{lem:properties}(e) for product states, \labref{b} Lemma~\ref{lem:properties}(c) with $U_A$ the beam splitters on Alice's modes, \labref{c} Lemma~\ref{lem:properties}(e), and \labref{d} $\bar\omega_+=\bar\omega_-=\bar\omega_1$.

Finally, iterating this procedure \eqref{eq:gaussstep} $k$ times, we get $\cL_{\mathsf U}(\omega)\leq\cL_{\mathsf U}(\bar\omega_k)$, where the latter state has characteristic function $\chi_{\bar\omega_k}(\bxi)=\chi_{\bar\omega}(2^{-k/2}\bxi)^{2^k}$. By the quantum central limit theorem~\cite{CushenHudson1971,BeckerEtAl2021}, $\bar\omega_k\to\rhoG(\Gamma^{(n)})$ as $k\to\infty$ in trace norm, and all the states of the sequence have the same second moments. The continuity of the leakage under a common energy bound, Theorem~\ref{thm:continuity}, gives $\cL_{\mathsf U}(\bar\omega_k)\to\cL_{\mathsf U}(\rhoG(\Gamma^{(n)}))$.
\end{proof}

We observe that the proof is valid for an arbitrary $n$-round CM $\Gamma^{(n)}$, which includes general-coherent (non-iid) attacks by Eve; however, fixing the CM via independent check rounds becomes easy only with the assumption of collective (iid) attacks; simplifications of the formula in this setting will be studied in the next subsection.
Furthermore, purification is essential to guarantee optimality, which is why all applications of the bound, even those not specifically targeting Eve, grant the purification of the state to the coalition.

\subsection{Explicit bound for collective attacks}\label{sec:reduction}

For collective attacks, $\omega=\rho^{\otimes n}$ with $\rho$ of CM $\Gamma$, we have $\rhoG(\Gamma^{(n)})=\rhoG(\Gamma)^{\otimes n}$, so by Theorem~\ref{thm:extremality} the worst case is the leakage of the Gaussian source, $\cL_{\mathsf U}\bigl(\rhoG(\Gamma)^{\otimes n};\Sigma\bigr)$,
where the prior is shown explicitly because it will be rescaled. We reduce this quantity to a single-round one, then compute relevant bounds for it.

Fix a Gaussian purification of $\rhoG(\Gamma)$ on $ABE$. In each round the receiver holds the quantum system $S=B_{\mathsf U}E$ of \eqref{eq:cheating_system} and the heterodyne record of the honest modes $B_{\mathsf H}$. We label the respective blocks of the CM of the purification by $A$, $S$ and $\mathsf H$; e.g., $\Gamma_S$, $\Gamma_{\mathsf H}:=\Gamma_{B_{\mathsf H}}$ and $\Gamma_{S\mathsf H}=\Gamma_{\mathsf HS}\tp$.
The basic building block of the following formulas is the information carried by a heterodyne record. If $\btheta\sim\cN(0,\Sigma)$ displaces a Gaussian state of CM $\Gamma$, which is then heterodyned, the outcome is $\by=\btheta+N$ with $N\sim\cN(0,(\Gamma+\1)/2)$ independent of $\btheta$, so that the mutual information is~\cite{CoverThomasBook}:
\begin{equation}\label{eq:Phi}
I_{\rm het}(\Gamma;\Sigma):= I(\btheta:\by)=\frac12\log\det\bigl[\1+2\Sigma(\Gamma+\1)^{-1}\bigr].
\end{equation}

We first show how the public measurement record updates the quantum state of the receiver, and concentrate the $n$ rounds into a single one.
\begin{lemma}[Decoupling of the public record and concentration]\label{lem:decoupling}
In one round, the record of the honest Bobs is $Y_{\mathsf H}=\btheta_{\mathsf H}+N_{\mathsf H}$, with $N_{\mathsf H}\sim\cN(0,(\Gamma_{\mathsf H}+\1)/2)$, and carries mutual information $I_{\rm het}(\Gamma_{\mathsf H};\Sigma_{\mathsf H})$. Given $Y_{\mathsf H}=\by$, the state of $S$ is $D_S(M\by)\,\varrho_{\btheta}\,D_S(M\by)^\dagger$, with
\begin{equation}\mck{\mcN{10}}\label{eq:Mdefs}
\begin{gathered}
 \varrho_{\btheta}:=D_S(K\btheta)\,\rhoG(\Gamma_{S|\mathsf H})\,D_S(K\btheta)^\dagger,\\\qquad K\btheta:=(\btheta_{\mathsf U}\oplus0_E)-M\btheta_{\mathsf H},
\qquad\Gamma_{S|\mathsf H}:=\Gamma_S-M\,\Gamma_{\mathsf HS},\qquad
 M:=\Gamma_{S\mathsf H}(\Gamma_{\mathsf H}+\1)^{-1}
\end{gathered}
\end{equation}
and the posterior of $\btheta$ is Gaussian with covariance $\Sigma_{\rm post}:=\bigl(\Sigma^{-1}+2\,(\Gamma_{\mathsf H}+\1)^{-1}\oplus0_{\mathsf U}\bigr)^{-1}$, where $\oplus\,0_{\mathsf U}$ pads the matrix with zeros on the parameters $\btheta_{\mathsf U}$ of the untrusted Bobs. Consequently
\begin{equation}\mck{\mcN{10}}\label{eq:Jsplit}
\cL_{\mathsf U}(\rho_G(\Gamma);\Sigma)=I_{\rm het}(\Gamma_{\mathsf H};\Sigma_{\mathsf H})+\Iacc\bigl(\cN(0,\Sigma_{\rm post});\{\varrho_{\btheta}\}\bigr).
\end{equation}
For $n$ rounds, we can concentrate the extremal Gaussian state into a single-round one:
\begin{equation}\label{eq:1_to_n_rounds}
     \cL_{\mathsf U}(\rho_G(\Gamma)^{\otimes n};\Sigma)=\cL_{\mathsf U}(\rho_G(\Gamma);n\Sigma).
\end{equation}
\end{lemma}
Here $M$ is the regression of $S$ on the public record and $\Gamma_{S|\mathsf H}$ the corresponding conditional CM; once the known displacement $D_S(M\by)$ is undone, $K$ describes how the parameter reaches the receiver: directly on the retained modes, and through $-M\btheta_{\mathsf H}$ via the correlations with the honest modes.

\begin{idea}
Heterodyne detection of the honest modes is a Gaussian measurement of a Gaussian state: it displaces the receiver's state by a known amount and leaves it with an outcome-independent covariance matrix, so that the public record factors out of the problem. Since the same displacement acts on $n$ identical copies, a passive interferometer collects it in a single round, with the prior enlarged to $n\Sigma$.
\end{idea}
\begin{proof}
The heterodyne outcome on the encoded honest modes is $\by=\btheta_{\mathsf H}+\bm\gamma$, with $\bm\gamma$ the outcome on the unencoded Gaussian state, of covariance $(\Gamma_{\mathsf H}+\1)/2$; this gives the first claim by \eqref{eq:Phi}. 

By displacement-covariance, conditioning on $\by$ is the same as conditioning on the centered variable $\boldsymbol \gamma = \by - \btheta_{\mathsf H}$.  Applying the filtering rule for Gaussian measurements~\cite{SerafiniBook}, the heterodyne measurement on $B_{\mathsf H}$ with outcome $\bm\gamma$ leaves $S$ in a Gaussian state with outcome-independent CM $\Gamma_{S|\mathsf H}$ and mean $M\bm\gamma$. Adding also the encoding $\btheta_{\mathsf U}\oplus0_E$ of the retained modes, which commutes with the measurement of the honest ones, the state of $S$ given $\by$ is exactly
\begin{equation}
    D_S(M\boldsymbol\gamma + \btheta_{\mathsf U })\,\rhoG(\Gamma_{S|\mathsf H})\,D_S(M\boldsymbol\gamma + \btheta_{\mathsf U })^\dagger \equiv D_S(M\by)\,\varrho_{\btheta}\,D_S(M\by)^\dagger.
\end{equation}
The receiver can thus undo the known displacement $D_S(M\by)$ and is left with $\varrho_{\btheta}$, which does not depend on $\by$ at fixed $\btheta$. The posterior covariance follows from the Gaussian channel $\btheta\mapsto Y_{\mathsf H}$, and its $\by$-dependent mean can also be corrected by the receiver given $\by$. Applying the chain-rule of mutual information then gives the result.

Finally, use the argument above for each of the $n$ rounds: the noises $N_{\mathsf H}$ are iid and the receiver holds $\varrho_{\btheta}^{\otimes n}$. Apply a corresponding passive balanced mixing interferometer to the $n$ copies to the public outcomes and to the receiver. The centered seed $\rhoG(\Gamma_{S|\mathsf H})^{\otimes n}$ has CM $\1_n\otimes\Gamma_{S|\mathsf H}$ and is invariant under this operation; instead, the displacements and public outcomes are mapped to $K\sqrt n\,\btheta$ in the first copy and to zero in the others. The experiment is thus equivalent to a single-round  one with parameter $\sqrt n\,\btheta\sim\cN(0,n\Sigma)$.
\end{proof}

Even though we established the maximum value of the leakage, its explicit calculation can still be demanding, as it requires an optimization over all POVMs. Nevertheless, thanks to the ensemble being Gaussian, we can establish upper and lower bounds on the maximum leakage. Here we work with the single-round accessible information, for simplicity, as the conversion to $n$-rounds leakage functional is straightforward by applying \eqref{eq:1_to_n_rounds} and summing $I_{\rm het}(\Gamma_{\mathsf H};n\Sigma_{\mathsf H})$.
\begin{proposition}[Sandwich of the extremal accessible information]\label{prop:LG}
\tagcond{GMO, for the equality on the right}\ 
For every coalition $\mathsf U$, the accessible information of the extremal one-round Gaussian ensemble is bounded as $\chi_{\mathsf U} \geq \Iacc\bigl(\cN(0,\Sigma_{\rm post});\{\varrho_{\btheta}\}\bigr) \geq I_{\mathsf U}^{\rm G}$, where
\begin{equation}\label{eq:chiU_IGU}
  \chi_{\mathsf U} :=  \SG(\bar\Gamma_S)-\SG(\Gamma_{S|\mathsf H}), \text{ and  } I_{\mathsf U}^{\rm G}:=\sup_{M_{\rm s}+i\Omega\succeq0}\frac12\log\det\bigl[\1+2\Sigma_{\rm post}K\tp(\Gamma_{S|\mathsf H}+M_{\rm s})^{-1}K\bigr]
\end{equation}
are, respectively, the Holevo information of the same ensemble, whose average state has CM  $\bar\Gamma_S:=\Gamma_{S|\mathsf H}+2K\Sigma_{\rm post}K\tp$, and the largest mutual information that the cheating  parties can obtain with displacement-covariant Gaussian (general-dyne) measurements of seed CM $M_{\rm s}$. 

In particular, the lower-bound is an equality if Gaussian measurement optimality (GMO) holds for the given ensemble.
\end{proposition}
\begin{proof}
For the upper bound, use the Holevo bound~\cite{HolevoBook} on the accessible information in \eqref{eq:Jsplit}. Every signal $\varrho_{\btheta}$ has $\btheta$-independent entropy $\SG(\Gamma_{S|\mathsf H})$, and their average over the posterior has CM $\bar\Gamma_S$. 

For the lower bound, after the correction of Lemma~\ref{lem:decoupling}, a Gaussian measurement of seed $M_{\rm s}$ on $\varrho_{\btheta}$ has outcome $\cN(K\btheta,(\Gamma_{S|\mathsf H}+M_{\rm s})/2)$, and for the prior $\cN(0,\Sigma_{\rm post})$ its mutual information is given precisely by the argument of the supremum~\cite{SerafiniBook}, for every $\by$; the $\by$-dependent correction only translates the outcomes of a displacement-covariant measurement, and is therefore irrelevant. 

GMO is precisely the statement that $\Iacc\bigl(\cN(0,\Sigma_{\rm post});\{\varrho_{\btheta}\}\bigr) = I_{\mathsf U}^{\rm G}$, i.e., that the accessible information of a Gaussian ensemble is attained by a general-dyne Gaussian measurement. 
\end{proof}
We observe that GMO is established for gauge-invariant ensembles~\cite{Holevo2019,Mishra2023a} and, for general Gaussian ensembles, under the threshold condition of~\cite{HolevoAccessible2021}, where a squeezed-heterodyne measurement is optimal. Unfortunately, the ensemble $\{\varrho_{\btheta}\}$ requires some care in this respect: the parameter has $2m$ real components, whereas the receiver generically hold more modes than $m$, so that the modulation is rank-deficient in its phase space. Therefore, when the threshold condition fails, the Holevo bound provides a worst-case leakage certificate, even though we expect it to be loose in general.

\subsection{Privacy bounds}\label{sec:cv_examples}

We now combine the previous results with Alice's information, obtaining bounds on the error-volume ratio via Theorem~\ref{thm:privacy}, and evaluate them in two examples that correspond to the two extreme receivers: the eavesdropper, $\mathsf U=\varnothing$, and the coalition of all the Bobs holding the purification, $\mathsf H=\varnothing$.

As mentioned in Remark~\ref{remark_alice_dishonest_bobs}, we quantify Alice's performance assuming honest estimation runs, i.e., that all the $Y^n$ are produced according to protocol. For the privacy bound we only need an upper bound on her error volume, valid for every source compatible with the measured $\Gamma$; it comes with a lower bound on her information. Both are controlled by the $2m\times2m$ matrix
\begin{equation}\mck{\mcN{12}}\label{eq:WA}
 F_A:=\bigl[\Gamma_B+\1-\Gamma_{AB}\tp(\Gamma_A+\1)^{-1}\Gamma_{AB}\bigr]^{-1},
\end{equation}
i.e., the block on the Bobs' modes of $(\Gamma+\1)^{-1}$. It is the precision matrix of Alice's record: for the Gaussian source, $F_A^{-1}-\1$ is the CM of the Bobs' modes conditional on Alice's heterodyne outcome~\cite{SerafiniBook}, so that, given her outcome, the Bobs' outcomes are $\btheta$ plus a known offset and a noise of covariance $F_A^{-1}/2$.
\begin{proposition}[Alice's error and information]\label{thm:alice_cv}
For every iid source with one-round CM $\Gamma$ and an honest run,
\begin{equation}\mck{\mcN{12}}\label{eq:IA_het}
 V(\btheta|X^n,Y^n)\;\leq\;V_A^{\rm lin}:=\det\bigl(\Sigma^{-1}+2nF_A\bigr)^{-1/d},\text{ hence }
 I(\btheta:X^n,Y^n)\;\geq\;I_A^{\rm het}:=\frac12\log\det\bigl(\1+2n\Sigma F_A\bigr),
\end{equation}
with equality in both for the Gaussian source $\rhoG(\Gamma)$. Moreover, $N(\btheta)/V_A^{\rm lin}=e^{\frac1m I_A^{\rm het}}$.
\end{proposition}
\begin{proof}
Write $Y_i=\btheta+N_i$, with $N_i\in\R^{2m}$ the heterodyne outcome of the Bobs on the unencoded state. Then the outcomes $(X_i,N_i)$ have covariance
\begin{equation}
    \frac12\left(\begin{matrix}\Gamma_A+\1&\Gamma_{AB}\\\Gamma_{AB}\tp&\Gamma_B+\1\end{matrix}\right)
\end{equation}
for every compatible source. Define the residuals
\begin{equation}
    Z_i:=Y_i-\Gamma_{AB}\tp(\Gamma_A+\1)^{-1}X_i=\btheta+\tilde N_i,
\end{equation}
corresponding to Bob's outcomes conditional on Alice's outcome~\cite{SerafiniBook}, with iid noises $\tilde N_i$ of covariance $F_A^{-1}/2$, uncorrelated with $\btheta$; their average is $\bar Z=\btheta+\bar N$, with $\bar N$ of covariance $F_A^{-1}/(2n)$. 

Alice can reconstruct $\btheta$ using a linear estimator from $\bar Z$, with error covariance $(\Sigma^{-1}+2nF_A)^{-1}$, which depends only on second moments and is thus the same for every compatible source; the conditional-mean estimator from $(X^n,Y^n)$ does at least as well, which gives the first inequality. With $N(\btheta)=\det(\Sigma)^{1/d}$ for the Gaussian prior, the identity follows from $d=2m$. Using data-processing and the fact that Gaussian noise is the worst additive noise at fixed covariance, we get
\begin{equation}
    I(\btheta:X^n,Y^n)\geq I(\btheta:\bar Z) \geq I_A^{\rm het}.
\end{equation}
For $\rhoG(\Gamma)$ all the variables are jointly Gaussian, the residuals are independent of the $X_i$, $\bar Z$ is a sufficient statistic and the conditional mean is linear in it, so that all the inequalities are equalities.
\end{proof}
In the notation of \eqref{eq:Phi}, $I_A^{\rm het}=I_{\rm het}(F_A^{-1}-\1;n\Sigma)$: Alice's information is that of a heterodyne record of the Bobs' modes with their conditional CM $F_A^{-1}-\1=\Gamma_B-\Gamma_{AB}\tp(\Gamma_A+\1)^{-1}\Gamma_{AB}$.

Putting together all the previous results, we obtain a privacy bound for any coalition, which does not contain the factor $\kappa_A$.
\begin{maincor}[CV privacy certificate for any coalition]\label{cor:privacy_cv}
For every collective attack with one-round CM $\Gamma$ and every coalition $\mathsf U$, with or without the purification, let $V^{\min}_{\mathsf U}:=\min V(\btheta|Y_{\mathsf H},Z)$ with the minimum over POVMs on $S$ with outcome $Z$, and $V_A:=V(\btheta|X^n,Y^n)$. Then
\begin{equation}\label{eq:privacy_cv}
 \frac{V^{\min}_{\mathsf U}}{V_A}\;\geq
 \;\frac{V^{\min}_{\mathsf U}}{V_A^{\rm lin}}\;\geq
 \;{\cal R}_g:=\exp\Bigl[\frac1m\bigl(I_A^{\rm het}-I_{\rm het}(\Gamma_{\mathsf H};n\Sigma_{\mathsf H})- \Iacc\bigl(\cN(0,\Sigma_{\rm post});\{\varrho_{\btheta}\}\bigr)\bigr)\Bigr],
\end{equation}
The last term is Eve's optimal accessible information conditional on the public announcements, bounded as follows by Proposition~\ref{prop:LG}:
\begin{equation}\label{eq:LGn}
\chi_{\mathsf U} \geq \Iacc\bigl(\cN(0,\Sigma_{\rm post});\{\varrho_{\btheta}\}\bigr) \geq I_{\mathsf U}^{\rm G}.
\end{equation}
with $\Sigma_{\rm post}$, $I^{\rm G}_{\mathsf U}$ and $\chi_{\mathsf U}$ evaluated for the prior $n\Sigma$, and equality on the right under GMO.
\inwords{The measured covariance matrix alone certifies a lower bound on the ratio between the error volume of any coalition and Alice's, for every collective attack and with no factor $\kappa_A$. Its value lies between a Holevo end, which is unconditional, and a Gaussian-measurement end, which is the true value if GMO holds.}
\end{maincor}
\begin{proof}
For every POVM of the coalition,
\begin{equation*}
 V(\btheta|Y_{\mathsf H},Z)\lab{a}{\geq} N(\btheta)\,e^{-\frac1m I(\btheta:Y_{\mathsf H},Z)}\lab{b}{\geq} N(\btheta)\,e^{-\frac1m\cL_{\mathsf U}(\rho^{\otimes n};\Sigma)}\lab{c}{\geq} N(\btheta)\,e^{-\frac1m\cL_{\mathsf U}(\rhoG(\Gamma)^{\otimes n};\Sigma)},
\end{equation*}
by \labref{a} Theorem~\ref{thm:conversion} applied to the record $(Y_{\mathsf H},Z)$, without conditioning, \labref{b} the definition \eqref{eq:leakage} of the leakage and Lemma~\ref{lem:properties}(a), and \labref{c} Theorem~\ref{thm:extremality}. By \eqref{eq:1_to_n_rounds} and \eqref{eq:Jsplit} the last leakage is the sum of the two informations of the adversary in \eqref{eq:privacy_cv}. Divide by $V_A\leq V_A^{\rm lin}$ and use $N(\btheta)/V_A^{\rm lin}=e^{\frac1mI_A^{\rm het}}$ (Proposition~\ref{thm:alice_cv}).
\end{proof}

\begin{remark}[Relation with Theorem~\ref{thm:privacy}]\label{rem:kappa_cv}
Equation~\eqref{eq:privacy_cv} is Theorem~\ref{thm:privacy}, in the form with total informations (see the note after Lemma~\ref{lem:difference}), evaluated on the worst compatible source. Indeed, the right-hand side of \eqref{eq:privacy} is $\kappa_A\,e^{\frac1m(I_A-\Iacc_{\mathsf U})}=N(\btheta)\,e^{-\frac1m\Iacc_{\mathsf U}}/V_A$, with $I_A:=I(\btheta:X^n,Y^n)$, so that the source enters only through Alice's error volume and the adversary's information. At fixed $\Gamma$, both are maximized by the same state $\rhoG(\Gamma)$ (Proposition~\ref{thm:alice_cv} and Theorem~\ref{thm:extremality}), for which Alice's posterior is Gaussian with outcome-independent covariance, $\kappa_A=1$ and $I_A=I_A^{\rm het}$. A non-Gaussian source may give Alice more information than $I_A^{\rm het}$ together with $\kappa_A<1$, but only the product matters. The middle term in \eqref{eq:privacy_cv} is also operational: it is the privacy ratio when Alice uses the linear estimator, which requires only the honest check data. In general models no such extremality is available, and $\kappa_A$ has to be kept and controlled as in Sec.~\ref{sec:asymptotics}; the qubit examples of Sec.~\ref{sec:qubit} are of this kind.
\end{remark}

In particular, in the case where all the Bobs are honest, one can find a simpler expression than \eqref{eq:chiU_IGU} for the lower-bound on Eve's information, $I^{\rm G}_E:=I^{\rm G}_{\varnothing}$ , without constructing the purification explicitly:
\begin{proposition}[Purification-independent expression for Eve's information]\label{prop:steering}
Define the set of CMs that are upper-bounded by the measured CM $\Gamma$ as
\begin{equation}
    \cC(\Gamma):=\{\gamma:\ \gamma+i\Omega\succeq0,\ \gamma\preceq\Gamma\};
\end{equation}
then, Eve's total accessible information optimized over Gaussian measurements can be written as
\begin{equation}\mck{\mcN{11}}\label{eq:LG_steering}
 I_{\rm het}(\Gamma_B;n\Sigma)+I^{\rm G}_E=\max_{\gamma\in\cC(\Gamma)}I_{\rm het}(\gamma_B;n\Sigma),
\end{equation}
which is the lower bound in \MTeqGauss\ of the main text; the upper bound there is $I_{\rm het}(\Gamma_B;n\Sigma)+\chi_E$, by \eqref{eq:privacy_cv} and \eqref{eq:LGn}.
\end{proposition}
\begin{proof}
Indeed, in the one-round description with prior $n\Sigma$, a displacement-covariant Gaussian measurement of $E$ commutes with the Bobs' operations and can be regarded as performed before the encoding. Its outcome is then independent of $\btheta$ and prepares on $AB$ a Gaussian state with outcome-independent CM $\gamma$ and outcome-dependent mean $\bm\mu$; averaging over the outcome must yield the measured CM, hence it holds $\Gamma=\gamma+2\Cov[\bm\mu]$ by the law of total covariance and we conclude that $\gamma\in\cC(\Gamma)$. 
Knowing $\bm\mu$, Eve subtracts its $B$ component from the public record, which becomes $\btheta+N$ with $N\sim\cN(0,(\gamma_B+\1)/2)$ and carries $I_{\rm het}(\gamma_B;n\Sigma)$ nats; this is her total information for any $\gamma_B$ achievable by a Gaussian measurement, which constitutes an upper bound of her maximum total information.

Conversely, for every $\gamma\in\cC(\Gamma)$ the state $\rhoG(\Gamma)$ can be seen as a Gaussian mixture of displaced copies of $\rhoG(\gamma)$, with displacements of covariance $(\Gamma-\gamma)/2$. Providing Eve with the displacement's value is effectively a Gaussian extension of $\rhoG(\Gamma)$, thus attaining the value \eqref{eq:LG_steering}.
\end{proof}

Finally, in both the examples that we study below the Bobs' displacements are independent, each with the isotropic prior $\cN(0,\sigma\1_2)$. In this case the information of a Gaussian record is controlled by its total precision on each displacement:
\begin{lemma}[Isotropic prior]\label{lem:isotropic}
Let $\btheta=(\btheta_1,\dots,\btheta_m)$, with independent $\btheta_j\sim\cN(0,t\,\1_2)$, and let $Z$ be a record with Gaussian noise and a mean that is linear in $\btheta$, i.e., $Z|\btheta\sim\cN(A\btheta,C/2)$. Let $F:=A\tp C^{-1}A\succeq0$ be its precision matrix, with $2\times2$ diagonal blocks $F_j$. Then
\begin{equation}\mck{\mcN{14}}\label{eq:isotropic}
 I(\btheta:Z)=\frac12\log\det(\1_{2m}+2t\,F)\;\lab{a}{\leq}\;\sum_{j=1}^m\frac12\log\det(\1_2+2t\,F_j)\;\lab{b}{\leq}\;\sum_{j=1}^m\log\bigl(1+t\,\Tr F_j\bigr),
\end{equation}
with equality in both places if $F=\bigoplus_j\frac12(\Tr F_j)\1_2$.
\end{lemma}
\begin{proof}
The equality is the mutual information of jointly Gaussian variables; for a general prior $\cN(0,\Sigma)$ it reads $\frac12\log\det(\1+2\Sigma^{1/2}F\Sigma^{1/2})$, and the two properties of the prior enter in the two inequalities.

\labref{a} \emph{Independent displacements.} The block $F_j$ is the precision of the record on $\btheta_j$ when the other displacements are known, so that the $j$-th term of the middle expression is $I(\btheta_j:Z|\btheta_{\neq j})$. Since the $\btheta_j$ are independent, revealing the others can only help: $I(\btheta:Z)=\sum_jI(\btheta_j:Z|\btheta_{<j})\leq\sum_jI(\btheta_j:Z|\btheta_{\neq j})$. In terms of matrices, this is Fischer's inequality for the positive block matrix $\1_{2m}+2tF$~\cite{HornJohnsonBook}, which applies because the prior covariance is block diagonal.

\labref{b} \emph{Isotropic prior of each displacement.} Since the prior covariance of $\btheta_j$ is a multiple of the identity, the $j$-th term depends on $F_j$ only through its eigenvalues $\lambda_1,\lambda_2$, and not on its eigenvectors: $\frac12\log\det(\1_2+2tF_j)=\frac12\log(1+2t\lambda_1)+\frac12\log(1+2t\lambda_2)$. This is a concave and symmetric function of $(\lambda_1,\lambda_2)$, so that at fixed $\lambda_1+\lambda_2=\Tr F_j$ it is largest for $\lambda_1=\lambda_2$, where it equals $\log(1+t\Tr F_j)$. For a non-isotropic prior the best way to split a given total precision between the two quadratures would instead depend on the prior.
\end{proof}
A party whose record has total precision $\phi$ on a displacement with prior $\cN(0,n\sigma\1_2)$ thus has at most $\log(1+n\sigma\phi)$ nats, and exactly as many if the precision is equally split between the two quadratures. Heterodyne records are of this kind: for $Z=\btheta+N$ with $N\sim\cN(0,(\gamma+\1)/2)$, $F=(\gamma+\1)^{-1}$ and $I(\btheta:Z)=I_{\rm het}(\gamma;n\sigma\1)$; so is Alice's record, with $F=F_A$ of \eqref{eq:WA}. In these units the Fisher information matrix of a record is $2F$.

\subsection{Examples}\label{sec:cv_tools}

In both examples below, each displacement is encoded on a mode that, together with Alice's mode, is described by a generic two-mode CM in standard form. We collect here its properties, solving the eigenvalue problem that determines the information of both receivers.
\par\vspace{\baselineskip}

We take one Bob and a single-mode Alice ($m=1$, $d=2$), an isotropic prior $\Sigma=\sigma\1$, and assume that the check rounds return the standard form
\begin{equation}\mck{\mcN{15}}\label{eq:Gamma_abc}
 \Gamma(a,b,c)=\begin{pmatrix}a\,\1&c\,\sigma_z\\c\,\sigma_z&b\,\1\end{pmatrix},\qquad \sigma_z=\diag(1,-1),\qquad a,b\geq1,\quad0\leq c^2\leq\min\{(a+1)(b-1),(a-1)(b+1)\},
\end{equation}
the last condition being equivalent to $\Gamma+i\Omega\succeq0$. 
As customary in CV-QKD~\cite{ScaraniRMP2009,Laudenbach2018}, we read $\Gamma$ as a two-mode squeezed vacuum of variance $a$ whose second mode crossed a phase-insensitive channel, with transmissivity (or gain) $\tau$ and excess noise $\xi$ referred to the channel input:
\begin{equation}\label{eq:tauxi}
 \tau:=\frac{c^2}{a^2-1},\qquad\xi:=\frac{b-1}{\tau}-(a-1),\qquad\text{i.e.}\quad \quad c^2=\tau(a^2-1),\quad b=\tau(a+\xi)+(1-\tau).
\end{equation}
All the conditions on $\Gamma$ that are relevant in the following become conditions on $\xi$, through the identities
\begin{equation}\mck{\mcA{1}}\label{eq:abc_ids}
 (a+1)(b-1)-c^2=\tau(a+1)\,\xi,\qquad(a-1)(b+1)-c^2=\tau(a-1)\Bigl(\xi-2+\frac2\tau\Bigr),\qquad(a-1)(b-1)-c^2=\tau(a-1)(\xi-2).
\end{equation}
By the first two, physicality reads $\xi\geq\max\{0,2-2/\tau\}$, and the two boundaries are pure loss ($\xi=0$, $\tau\leq1$) and quantum-limited amplification ($\xi=2-2/\tau$, $\tau\geq1$). By the third one, $\Gamma\succeq\1$ if and only if $\xi\geq2$; this is also the separability condition for $\Gamma$~\cite{Simon2000,WernerWolf2001}, so that $\xi=2$ is the entanglement-breaking threshold and $\rhoG(\Gamma)$ is entangled if and only if $\xi<2$. 

The symplectic eigenvalues $\nu_{1,2}$ of $\Gamma$ determine the two symplectic invariants $(\nu_1\nu_2)^2=\det\Gamma= (ab-c^2)^2$ and $\nu_1^2+\nu_2^2=  \det A + \det B+ 2 \det C= a^2+b^2-2c^2$. Hence $\nu_{1,2}=[\Delta\pm(a-b)]/2$ with $\Delta:=\sqrt{(a+b)^2-4c^2}$ and 
\begin{equation}\mck{\mcA{2}}\label{eq:abc_invariants}
 \det(\Gamma+i\Omega)=(\nu_1^2-1)(\nu_2^2-1)=\bigl[(a+1)(b-1)-c^2\bigr]\bigl[(a-1)(b+1)-c^2\bigr]=c^2\,\xi\,(2-2\tau+\tau\xi),
\end{equation}
with $\nu_2=1$ for pure loss and $\nu_1=1$ for quantum-limited amplification.
\par\vspace{\baselineskip}

The channel in \eqref{eq:tauxi} can always be decomposed as a pure-loss channel followed by a quantum-limited amplifier. With
\begin{equation}\mck{\mcA{3}\\\mcN{2}}\label{eq:k_def}
 k_1:=\tau,\qquad k_2:=1-\tau+\frac{\tau\xi}2,\qquad k_3:=\frac{\tau\xi}2,
\end{equation}
which are non-negative by the physicality conditions and satisfy $k_1+k_2-k_3=1$, the loss has transmissivity $k_1/(1+k_3)$ and the amplifier has gain $1+k_3$: the output variance is $(1+k_3)\frac{k_1a+k_2}{1+k_3}+k_3=k_1a+k_2+k_3=b$ and the correlation with $A$ is $[k_1(a^2-1)]^{1/2}=c$. The amplifier is trivial on the pure-loss boundary, $k_3=0$, and the loss on the quantum-limited-amplification boundary, $k_2=0$. For $a=1$, where $c=0$ and \eqref{eq:tauxi} does not apply, we set $(k_1,k_2,k_3):=\bigl(0,\frac{b+1}2,\frac{b-1}2\bigr)$. Dilating the loss with a beam splitter and a vacuum mode $L$, and the amplifier with a two-mode squeezer and a vacuum mode $I$, we obtain a Gaussian purification of $\rhoG(\Gamma)$ with $E=LI$; every other Gaussian purification differs by a Gaussian isometry on $E$.

The system $S=BE$ is everything but the arm $A$ of the two-mode squeezed vacuum. Undoing the two-mode squeezer and then the beam splitter, which is a Gaussian unitary on $S$, it becomes three modes in the product of a thermal state of variance $a$ and two vacua. The two-mode squeezer acts as $x_B\mapsto(1+k_3)^{1/2}x_B+k_3^{1/2}x_I$, $p_B\mapsto(1+k_3)^{1/2}p_B-k_3^{1/2}p_I$, so that its inverse maps a displacement $\btheta$ of $B$ to $(1+k_3)^{1/2}\btheta$ on $B$ and $-k_3^{1/2}\sigma_z\btheta$ on $I$; the inverse of the beam splitter then splits the former into $k_1^{1/2}\btheta$ on the thermal mode and $k_2^{1/2}\btheta$ on $L$. After a phase flip of $I$, the three modes are therefore displaced by
\begin{equation}\mck{\mcN{2}}\label{eq:normal_form}
 \sqrt{k_1}\,\btheta,\qquad\sqrt{k_2}\,\btheta,\qquad\sqrt{k_3}\,\sigma_z\btheta,
\end{equation}
respectively. Whoever holds $S$ thus has three copies of the displacement: a \emph{noisy copy}, hidden by the thermal noise of the missing arm $A$, a \emph{quantum-limited copy} leaked by the loss, and a quantum-limited \emph{phase-conjugate copy} produced by the amplifier, in which the momentum displacement has the opposite sign. For $a=1$ there is no noisy copy: $B$ and its purification are a two-mode squeezed vacuum of variance $b$.
\par\vspace{\baselineskip}

For Alice, \eqref{eq:WA} and the first identity in \eqref{eq:abc_ids} give $F_A^{-1}=[b+1-c^2/(a+1)]\1=(2+\tau\xi)\1$ and, by Proposition~\ref{thm:alice_cv},
\begin{equation}\mck{\mcA{5}}\label{eq:IA_abc}
 I_A^{\rm het}=\log\bigl(1+n\sigma\Tr F_A\bigr)=\log\Bigl(1+\frac{2n\sigma}{2+\tau\xi}\Bigr).
\end{equation}

For the adversaries, let $E$ be a Gaussian purification of $\rhoG(\Gamma)$ and $S=BE$, with CM $\Gamma_S$. For a matrix $\cX$ on the phase space of $S$ we denote by $[\cX]_B$ its block on Bob's mode. In the one-round description with prior $n\Sigma$ of \eqref{eq:1_to_n_rounds}, a Gaussian measurement of seed $M_{\rm s}$ on $S$, performed after the encoding, has outcome $\bz\sim\cN(\btheta\oplus0_E,(\Gamma_S+M_{\rm s})/2)$ (Proposition~\ref{prop:LG} with $\mathsf H=\varnothing$). In the notation of Lemma~\ref{lem:isotropic}, this is a record with precision matrix
\begin{equation}\label{eq:F_seed}
 F=\bigl[(\Gamma_S+M_{\rm s})^{-1}\bigr]_B,\qquad M_{\rm s}+i\Omega\succeq0.
\end{equation}
The two receivers of the examples differ only in the seeds that they can use:
\begin{itemize}
\item an \emph{untrusted Bob} who holds the purification can use any seed on $S$;
\item the \emph{eavesdropper}, together with the public record of an honest Bob, corresponds to the seeds $M_{\rm s}=\1_B\oplus M_E$, since heterodyne detection is the seed $\1$. In this case $F=(\gamma_B+\1)^{-1}$, with $\gamma_B=\Gamma_B-\Gamma_{BE}(\Gamma_E+M_E)^{-1}\Gamma_{EB}$ the CM of Bob's mode conditional on Eve's outcome, as in Proposition~\ref{prop:steering}.
\end{itemize}
Both are controlled by the matrix $[(\Gamma_S+i\mu\Omega)^{-1}]_B$, which can be computed from the measured CM alone, for any number of modes:
\begin{lemma}[Purification-independent resolvent]\label{lem:resolvent}
Let $\Gamma$ be the CM \eqref{eq:Gamma_blocks} and $\Gamma_S$ the CM of $S=BE$ in a Gaussian purification of $\rhoG(\Gamma)$. For every real $\mu$ with $|\mu|<1$,
\begin{equation}\mck{\mcN{1}}\label{eq:resolvent}
 \bigl[(\Gamma_S+i\mu\Omega)^{-1}\bigr]_B=\frac{1}{1-\mu^2}\;\Omega\Bigl[\Gamma_B-i\mu\Omega-\Gamma_{AB}\tp\bigl(\Gamma_A-i\mu\Omega\bigr)^{-1}\Gamma_{AB}\Bigr]\Omega\tp,
\end{equation}
where each $\Omega$ is the symplectic form of the corresponding modes. The identity extends to all complex $\mu$ for which both sides are defined.
\end{lemma}
\begin{proof}
Order the modes as $(A,S)$ and let $\Pi$ be the CM of the purification, with blocks
\begin{equation}\label{eq:Pi_blocks}
 \Pi=\begin{pmatrix}\Gamma_A&\Pi_{AS}\\\Pi_{AS}\tp&\Gamma_S\end{pmatrix},
\end{equation}
where the columns of $\Pi_{AS}$ on the Bobs' modes are $\Gamma_{AB}$. Let $N(\mu):=\Pi+i\mu\Omega$; its $S$ block is the matrix $\Gamma_S+i\mu\Omega_S$ that we want to invert.

\emph{Step 1: inverse of the full matrix.} The CM of a pure Gaussian state is symplectic, $\Pi\Omega\Pi=\Omega$, so that $\Pi^{-1}=\Omega\Pi\Omega\tp$. Using also $\Omega^2=-\1$,
\begin{equation}\label{eq:N_inverse}
 N(\mu)\,\Omega N(-\mu)\Omega\tp=(\Pi+i\mu\Omega)(\Pi^{-1}-i\mu\Omega)=(1-\mu^2)\,\1,
 \qquad\text{i.e.,}\qquad P:=N(\mu)^{-1}=\frac{\Omega\,N(-\mu)\,\Omega\tp}{1-\mu^2}.
\end{equation}
Since $\Omega$ is block-diagonal, the blocks of $P$ are those of $N(-\mu)$, each conjugated with the symplectic form of its own modes:
\begin{equation}\label{eq:P_blocks}
 P_{AA}=\frac{\Omega_A(\Gamma_A-i\mu\Omega_A)\Omega_A\tp}{1-\mu^2},\qquad P_{SS}=\frac{\Omega_S(\Gamma_S-i\mu\Omega_S)\Omega_S\tp}{1-\mu^2},\qquad P_{SA}=\frac{\Omega_S\Pi_{AS}\tp\Omega_A\tp}{1-\mu^2},\qquad P_{AS}=\frac{\Omega_A\Pi_{AS}\Omega_S\tp}{1-\mu^2}.
\end{equation}

\emph{Step 2: from the inverse of the full matrix to the inverse of its $S$ block.} Step~1 gives the blocks of the inverse, whereas we need the inverse of a block. The two are related by the block-inversion formula~\cite{HornJohnsonBook}: for an invertible matrix $N$ with inverse $P$,
\begin{equation}\label{eq:block_inversion}
 (N_{SS})^{-1}=P_{SS}-P_{SA}\,P_{AA}^{-1}\,P_{AS},
\end{equation}
i.e., the inverse of the $S$ block of $N$ is the Schur complement of the $A$ block in $N^{-1}$. Inserting \eqref{eq:P_blocks} and noting that $P_{AA}^{-1}=(1-\mu^2)\,\Omega_A(\Gamma_A-i\mu\Omega_A)^{-1}\Omega_A\tp$ we obtain:
\begin{equation}\label{eq:resolvent_S}
 (\Gamma_S+i\mu\Omega_S)^{-1}=\frac{1}{1-\mu^2}\;\Omega_S\Bigl[\Gamma_S-i\mu\Omega_S-\Pi_{AS}\tp\bigl(\Gamma_A-i\mu\Omega_A\bigr)^{-1}\Pi_{AS}\Bigr]\Omega_S\tp.
\end{equation}

\emph{Step 3: the block of the Bobs.} Since $\Omega_S=\Omega_B\oplus\Omega_E$, the $B$ block of $\Omega_S\cX\Omega_S\tp$ is $\Omega_B[\cX]_B\Omega_B\tp$ for every $\cX$. For the bracket of \eqref{eq:resolvent_S}, $[\Gamma_S]_B=\Gamma_B$, $[\Omega_S]_B=\Omega_B$ and $[\Pi_{AS}\tp\,\cY\,\Pi_{AS}]_B=\Gamma_{AB}\tp\,\cY\,\Gamma_{AB}$, because only the columns of $\Pi_{AS}$ on the Bobs' modes contribute. This is \eqref{eq:resolvent}: the purifying modes $E$ have disappeared.

\emph{Existence of the inverses.} For $|\mu|<1$, $\Gamma_S+i\mu\Omega_S=(1-|\mu|)\Gamma_S+|\mu|(\Gamma_S\pm i\Omega_S)\succ0$, because $\Gamma_S\succ0$ and $\Gamma_S\pm i\Omega_S\succeq0$; the same holds for $\Gamma_A$ and for $\Pi$. Finally, both sides of \eqref{eq:resolvent} are rational functions of $\mu$, hence the extension.
\end{proof}

For the standard form the lemma gives a single scalar function:
\begin{lemma}[The function $\varphi$]\label{lem:phi}
Let $\Gamma=\Gamma(a,b,c)$ and $\bm v:=(1,-i)\tp/\sqrt2$, so that $i\Omega\,\bm v=\bm v$ and $i\Omega\,\bm v^*=-\bm v^*$. For every Gaussian purification and $|\mu|<1$,
\begin{equation}\mck{\mcN{3}}\label{eq:phi_blocks}
 \bigl[(\Gamma_S+i\mu\Omega)^{-1}\bigr]_B\,\bm v=\frac{\varphi(\mu)}{2}\,\bm v,\qquad\bigl[(\Gamma_S+i\mu\Omega)^{-1}\bigr]_B\,\bm v^*=\frac{\varphi(-\mu)}{2}\,\bm v^*,
\end{equation}
with
\begin{equation}\mck{\mcA{4}}\label{eq:phi_def}
 \varphi(\mu):=\frac{2}{1-\mu^2}\Bigl(b-\mu-\frac{c^2}{a+\mu}\Bigr)=2\Bigl[\frac{k_1}{a+\mu}+\frac{k_2}{1+\mu}+\frac{k_3}{1-\mu}\Bigr],
\end{equation}
where each term is the contribution of one of the copies \eqref{eq:normal_form}. The function $\varphi$ is positive and convex on $(-1,1)$, and it extends to a continuous function $[-1,1]\to(0,+\infty]$. Moreover, if $S$ has $k$ modes, for every complex $\nu$ and $x_\pm$,
\begin{equation}\mck{\mcN{3}}\label{eq:det_identity}
 \det\bigl(\Gamma_S-i\nu\Omega+\cX\oplus0_E\bigr)=(a^2-\nu^2)(1-\nu^2)^{k-1}\Bigl[1+\frac{x_+}2\,\varphi(-\nu)\Bigr]\Bigl[1+\frac{x_-}2\,\varphi(\nu)\Bigr],\qquad\cX:=x_+\,\bm v\bm v^\dagger+x_-\,\bm v^*\bm v^{*\dagger}.
\end{equation}
\end{lemma}
\begin{proof}
For $\Gamma_A=a\1$, $\Gamma_B=b\1$ and $\Gamma_{AB}=c\,\sigma_z$, using $(a\1-i\mu\Omega)^{-1}=(a\1+i\mu\Omega)/(a^2-\mu^2)$ and $\sigma_z\Omega\sigma_z=-\Omega$, the bracket of \eqref{eq:resolvent} is $b\1-i\mu\Omega-c^2(a\1-i\mu\Omega)/(a^2-\mu^2)$. It is a combination of $\1$ and $i\Omega$: it is thus unchanged by the conjugation with $\Omega$ in \eqref{eq:resolvent}, and it is diagonal in the eigenbasis $\bm v,\bm v^*$ of $i\Omega$. On $\bm v$ we replace $i\Omega$ by $1$, obtaining the eigenvalue $b-\mu-c^2/(a+\mu)$; on $\bm v^*$ we replace it by $-1$, which is the same as changing the sign of $\mu$. Dividing by $1-\mu^2$ gives \eqref{eq:phi_blocks} with the first form of $\varphi$. Inserting \eqref{eq:tauxi}, $b-\mu-c^2/(a+\mu)=(1-\mu)+\tau\xi-\tau(a-1)(1-\mu)/(a+\mu)$, so that $\frac12\varphi(\mu)=\frac1{1+\mu}+\frac{\tau\xi}{1-\mu^2}-\frac{\tau(a-1)}{(a+\mu)(1+\mu)}$, whose expansion in partial fractions is the second form with \eqref{eq:k_def}; for $a=1$ it is that of $(b-\mu)/(1-\mu^2)$. Since $k_j\geq0$, this implies the stated properties of $\varphi$.

For \eqref{eq:det_identity}, the matrix determinant lemma~\cite{HornJohnsonBook} gives $\det(\Gamma_S-i\nu\Omega+\cX\oplus0_E)=\det(\Gamma_S-i\nu\Omega)\,\det\bigl(\1_2+\cX[(\Gamma_S-i\nu\Omega)^{-1}]_B\bigr)$. Since $S$ purifies Alice's mode, the symplectic eigenvalues of $\Gamma_S$ are $a$ and $k-1$ ones, so that $\det(\Gamma_S-i\nu\Omega)=(a^2-\nu^2)(1-\nu^2)^{k-1}$. By \eqref{eq:phi_blocks} with $\mu=-\nu$, extended to all $\nu$ by Lemma~\ref{lem:resolvent}, the matrix $\cX[(\Gamma_S-i\nu\Omega)^{-1}]_B$ has eigenvalues $x_+\varphi(-\nu)/2$ on $\bm v$ and $x_-\varphi(\nu)/2$ on $\bm v^*$.
\end{proof}
The two identities of the lemma allow to compute the two bounds on the adversarial information of Proposition~\ref{prop:LG} . Indeed, the symplectic eigenvalues of a CM $\bar\Gamma$ are the positive solutions $\nu$ of $\det(\bar\Gamma-i\nu\Omega)=0$, so that \eqref{eq:det_identity} determines the spectra of the average states of both receivers, hence their Holevo bounds (Lemmas~\ref{lem:spectra} and~\ref{lem:spectra_BE}). For the Gaussian quantity, \eqref{eq:phi_blocks} bounds the precision of every seed:
\begin{lemma}[Price of a Gaussian measurement]\label{lem:price}
Let $\Gamma=\Gamma(a,b,c)$. For every Gaussian purification, every seed $M_{\rm s}$ on $S$ and every $|\mu|<1$, the precision matrix \eqref{eq:F_seed} satisfies
\begin{equation}\mck{\mcN{7}}\label{eq:price_all}
 \Tr F\leq\varphi(\mu).
\end{equation}
If moreover $M_{\rm s}=\1_B\oplus M_E$, then
\begin{equation}\mck{\mcN{7}}\label{eq:price_eve}
 \Tr F\leq\frac{2}{x(\mu)+1},\qquad x(\mu):=\frac{2}{\varphi(\mu)}-\mu.
\end{equation}
\end{lemma}
\begin{proof}
A seed satisfies the uncertainty relation $M_{\rm s}+i\Omega\succeq0$ and, being a real matrix, also its complex conjugate $M_{\rm s}-i\Omega\succeq0$; hence it satisfies their convex combinations, $M_{\rm s}-i\mu\Omega\succeq0$ for $|\mu|\leq1$; therefore $\Gamma_S+M_{\rm s}\succeq\Gamma_S+i\mu\Omega\succ0$. The inverse reverses the order and the restriction to a block preserves it, so that $F\preceq[(\Gamma_S+i\mu\Omega)^{-1}]_B$, i.e., the noise contribution given by the measurement seed is at least that of $\mu$ units of vacuum noise. Since $F$ is real and symmetric, $\Tr F=2\,\bm v^\dagger F\bm v$, and \eqref{eq:phi_blocks} gives \eqref{eq:price_all}.

If $M_{\rm s}=\1_B\oplus M_E$, the same argument applied to the seed $M_E$ gives $M_{\rm s}-i\mu\Omega\succeq(\1-i\mu\Omega_B)\oplus0_E$, and therefore
\begin{equation}\label{eq:price_eve_step}
 F\preceq\bigl[(N+\cY\oplus0_E)^{-1}\bigr]_B,\qquad N:=\Gamma_S+i\mu\Omega,\qquad\cY:=\1-i\mu\Omega_B.
\end{equation}
The right-hand side follows from $[N^{-1}]_B$, which is given by \eqref{eq:phi_blocks}, because $\cY$ is added to the $B$ block of $N$ only. Indeed, writing $N$ in blocks on $S=BE$, the block-inversion formula \eqref{eq:block_inversion}, with the roles of the matrix and of its inverse exchanged, reads $[N^{-1}]_B=(N_{BB}-N_{BE}N_{EE}^{-1}N_{EB})^{-1}$. Replacing $N_{BB}$ by $N_{BB}+\cY$,
\begin{equation}
 \bigl[(N+\cY\oplus0_E)^{-1}\bigr]_B=\bigl(N_{BB}+\cY-N_{BE}N_{EE}^{-1}N_{EB}\bigr)^{-1}=\Bigl(\bigl([N^{-1}]_B\bigr)^{-1}+\cY\Bigr)^{-1}.
\end{equation}
On $\bm v$, the matrix $([N^{-1}]_B)^{-1}+\cY$ has the eigenvalue $2/\varphi(\mu)+1-\mu=x(\mu)+1$, so that $\Tr F=2\,\bm v^\dagger F\bm v\leq2/(x(\mu)+1)$.
\end{proof}
The parameter $\mu\in(-1,1)$ is the price at which the noise added by the measurement is charged, per unit of commutator: every price gives an upper bound on the precision of all Gaussian measurements, and the theorems below show that the best price is attainable, for both receivers. Furthermore, for the Eve case, since $x(\mu)+1\geq2/\varphi(\mu)$, the bound \eqref{eq:price_eve} is the smaller one: a receiver gains nothing by making Bob's mode public.

Figure~\ref{fig:price} shows the two bounds as functions of the price, and Table~\ref{tab:regimes} summarizes the results of the two examples below in the different regimes of $\Gamma(a,b,c)$.

\begin{herefig}
\centering
\begin{tikzpicture}
\begin{axis}[name=left,width=7.4cm,height=5.0cm,xmin=-1,xmax=1,ymin=0.4,ymax=1.45,
  xlabel={price $\mu$},ylabel={$x(\mu)$},
  tick label style={font=\scriptsize},label style={font=\small},
  title={\small eavesdropper: $\Tr F\leq 2/(x(\mu)+1)$},
  axis lines=left,samples=160,domain=-0.985:0.985,clip=true]
\addplot[resC,line width=1pt] {1/(0.6/(3+x)+0.52/(1+x)+0.12/(1-x))-x};
\addplot[black!50,dashed] coordinates {(-1,1.2466) (1,1.2466)};
\addplot[only marks,mark=*,mark size=1.8pt,asmC] coordinates {(-0.3444,1.2466)};
\node[anchor=south,font=\scriptsize] at (axis cs:-0.3444,1.27) {$x_\star=\sup_\mu x(\mu)$};
\end{axis}
\begin{axis}[at={(left.east)},anchor=west,xshift=2.2cm,width=7.4cm,height=5.0cm,xmin=-1,xmax=1,ymin=0,ymax=5,
  xlabel={price $\mu$},ylabel={$\varphi(\mu)$},
  tick label style={font=\scriptsize},label style={font=\small},
  title={\small untrusted Bob: $\Tr F\leq\varphi(\mu)$},
  axis lines=left,samples=160,domain=-0.985:0.985,clip=true,
  legend style={font=\scriptsize,draw=none,fill=none,at={(0.44,1.0)},anchor=north,legend columns=1,legend cell align=left}]
\addplot[black!55,densely dotted,line width=0.9pt] {2*0.6/(3+x)}; \addlegendentry{noisy copy}
\addplot[black!55,dashed,line width=0.9pt] {2*0.52/(1+x)}; \addlegendentry{quantum-limited copy}
\addplot[black!55,dashdotted,line width=0.9pt] {2*0.12/(1-x)}; \addlegendentry{conjugate copy}
\addplot[resC,line width=1pt,forget plot] {2*(0.6/(3+x)+0.52/(1+x)+0.12/(1-x))};
\addplot[only marks,mark=*,mark size=1.8pt,asmC,forget plot] coordinates {(0.3892,1.4956)};
\node[anchor=south,font=\scriptsize] at (axis cs:0.3892,1.62) {$\varphi^\star=\min_\mu\varphi(\mu)$};
\end{axis}
\end{tikzpicture}
\caption{The two optimisations over the price $\mu$ of Lemma~\ref{lem:price}, for a representative covariance matrix. Every price gives an upper bound on the total precision $\Tr F$ of all Gaussian measurements of a receiver; Theorems~\ref{thm:abc} and~\ref{thm:IG_BE} show that the bound at the best price is attained. Left: for the eavesdropper with the public record the bound $2/(x(\mu)+1)$ is smallest at the maximum $x_\star$ of $x(\mu)$. Right: for an untrusted Bob the bound is the minimum $\varphi^\star$ of $\varphi(\mu)$, the sum of the contributions of the three copies of Fig.~\ref{fig:scheme_bob}, Eq.~\eqref{eq:phi_def}; the minimum is where the commutator of Fig.~\ref{fig:scheme_bob}(b) vanishes.}
\label{fig:price}
\end{herefig}

\begin{heretab}
\caption{Regimes of the standard form $\Gamma(a,b,c)$ at a glance, for the two receivers of Secs.~\ref{sec:cv_example} and~\ref{sec:bobs_cv}. The copies are those of Eq.~\eqref{eq:normal_form}. The last column says whether the Gaussian optimum is known to be the accessible information (GMO).}\label{tab:regimes}
\small
\begin{tabular}{@{}p{2.7cm}p{2.2cm}p{4.8cm}p{4.8cm}p{2.3cm}@{}}
\toprule
\textbf{Regime} & \textbf{Copies} & \textbf{Eavesdropper} (Theorem~\ref{thm:abc}) & \textbf{Untrusted Bob} (Theorem~\ref{thm:IG_BE}) & \textbf{GMO} \\
\midrule
Pure loss\newline $\xi=0$, $\tau\leq1$ & $k_3=0$:\newline no conjugate copy & $x_\star=\frac{a+b}{a-b+2}$; Eve holds the mode $L$, heterodyne detection & $\mu_\star=1$, $\varphi^\star=\varphi(1)=\frac{2k_1}{a+1}+k_2$; the full price of heterodyne detection is paid & proved for both (Remarks~\ref{rem:GMO_abc}, \ref{rem:GMO_BE}) \\[3pt]
Quantum-limited amplification\newline $\xi=2-\frac2\tau$, $\tau\geq1$ & $k_2=0$:\newline no quantum-limited copy & $x_\star=\frac{a+b}{b-a+2}$; Eve holds the mode $I$, heterodyne detection & $\mu_\star\in[-1,1)$; two commuting collective quadratures & Eve: proved (Remark~\ref{rem:GMO_abc}); Bob: not established \\[3pt]
Entangled, interior\newline $\max\{0,2-\frac2\tau\}<\xi<2$ & all three & $x_\star>1$ from Eq.~\eqref{eq:xstar}; Bell-type measurement of two commuting quadratures of $E$, an infinite-squeezing limit & $\mu_\star\in(-1,1)$ with $\varphi'(\mu_\star)=0$; homodyne detection of the commuting $q_x,q_p$ of Eq.~\eqref{eq:qxqp} & not established in general; holds under the threshold condition of~\cite{HolevoAccessible2021} \\[3pt]
Separable\newline $\xi\geq2$ & all three & $x_\star=1$: Eve removes all the noise and leaves Bob with a coherent state & as in the previous row & not established \\[3pt]
Uncorrelated\newline $a=1$, $c=0$ & $k_1=0$:\newline no noisy copy & $x_\star=1$ & $\mu_\star=b-\sqrt{b^2-1}$, $\varphi^\star=b+\sqrt{b^2-1}$; Bell measurement of $x_2+x_3$, $p_2-p_3$ & not addressed \\
\bottomrule
\end{tabular}
\end{heretab}

\subsubsection{Eavesdropper and one honest Bob}\label{sec:cv_example}

We now consider the case of one honest Bob ($m=1$, $d=2$), where Alice is interested to evaluate the privacy with respect to an eavesdropper controlling the network, i.e., the source.  In this case, $\mathsf U=\varnothing$, the objects of Lemma~\ref{lem:decoupling} are $S=E$, and 
\begin{equation}\label{eq:cv_eve_data}
    \Gamma_{\mathsf H}=\Gamma_B, \quad M=-K=\Gamma_{EB}(\Gamma_B+\1)^{-1},\text{ and }\Gamma_{S|\mathsf H}=\Gamma_{E|B}=\Gamma_E-M\Gamma_{BE}
\end{equation}

with $\Gamma_{BE}=\Gamma_{EB}\tp$ the Bob-Eve correlation block of the CM in a Gaussian purification of $\rhoG(\Gamma)$. We write $I^{\rm G}_E:=I^{\rm G}_{\varnothing}$ and $\chi_E:=\chi_{\varnothing}$ for the lower and upper bounds on Eve's optimal accessible information.
\par\vspace{\baselineskip}

We assume that the CM returned by the check rounds is  $\Gamma(a,b,c)$ and the prior is isotropic $\Sigma =\sigma \1$.
For Eve's information, Lemma~\ref{lem:decoupling}, Proposition~\ref{prop:LG} and \eqref{eq:cv_eve_data} give $M=(b+1)^{-1}\Gamma_{EB}$, yielding $\Sigma_{\rm post}=\frac{n\sigma(b+1)}{b+1+2n\sigma}\,\1$, and
\begin{equation}\mck{\mcA{6}\\\mcN{4}}\label{eq:GEB}
 \Gamma_{E|B}=\Gamma_E-\frac{\Gamma_{EB}\Gamma_{BE}}{b+1},\qquad\bar\Gamma_E=\Gamma_{E|B}+2M\Sigma_{\rm post}M\tp=\Gamma_E-\frac{\Gamma_{EB}\Gamma_{BE}}{b+1+2n\sigma}.
\end{equation}
Furthermore, the upper and lower bounds of Proposition~\ref{prop:LG} are invariant under Gaussian unitaries on $E$, so that they can be computed without constructing a purification. 

In particular, the Holevo bound only requires the symplectic spectra of the two CMs in \eqref{eq:GEB}:
\begin{lemma}[Spectra of Eve's covariance matrices]\label{lem:spectra}
For every Gaussian purification of $\rhoG(\Gamma(a,b,c))$ and every $s>0$, the symplectic eigenvalues of $\Gamma_E-\Gamma_{EB}\Gamma_{BE}/(b+s)$ are all equal to one, except possibly for the absolute values of the two roots of
\begin{equation}\mck{\mcA{6}\\\mcN{4}}\label{eq:r_s}
 r_s(\nu):=(b+s)\,\nu^2+\bigl[ab-c^2-1-s\,(b-a)\bigr]\,\nu-\bigl[a+s\,(ab-c^2)\bigr].
\end{equation}
For $\Gamma_{E|B}$, i.e., $s=1$, these are $1$ and
\begin{equation}\mck{\mcA{6}\\\mcN{4}}\label{eq:u_def}
 u:=a-\frac{c^2}{b+1};
\end{equation}
for $\bar\Gamma_E$, i.e., $s=1+2n\sigma$, we denote them by $\bar\nu_\pm$. Consequently,
\begin{equation}\mck{\mcN{4}}\label{eq:chiE_abc}
 \chi_E=\SG(\bar\Gamma_E)-\SG(\Gamma_{E|B})=g\Bigl(\frac{\bar\nu_+-1}2\Bigr)+g\Bigl(\frac{\bar\nu_--1}2\Bigr)-g\Bigl(\frac{u-1}2\Bigr).
\end{equation}
\end{lemma}
\begin{proof}
Let $\Gamma^{(s)}_E:=\Gamma_E-\Gamma_{EB}\Gamma_{BE}/(b+s)$; by \eqref{eq:GEB}, $\Gamma_{E|B}=\Gamma^{(1)}_E$ and $\bar\Gamma_E=\Gamma^{(1+2n\sigma)}_E$. The matrix $\Gamma^{(s)}_E-i\nu\Omega_E$ is the Schur complement of the $B$ block, $(b+s)\1_2$, of the matrix $\Gamma_S-i\nu\Omega+(s\1+i\nu\Omega_B)\oplus0_E$, in which the term $i\nu\Omega_B$ removes the symplectic form from Bob's mode. Hence, by \eqref{eq:det_identity} with $\cX=s\1+i\nu\Omega_B$, i.e., $x_\pm=s\pm\nu$,
\begin{equation}
 (b+s)^2\det\bigl(\Gamma^{(s)}_E-i\nu\Omega_E\bigr)=(a^2-\nu^2)(1-\nu^2)^{k-1}\Bigl[1+\frac{s+\nu}2\,\varphi(-\nu)\Bigr]\Bigl[1+\frac{s-\nu}2\,\varphi(\nu)\Bigr]=(1-\nu^2)^{k-3}\,r_s(\nu)\,r_s(-\nu),
\end{equation}
where in the last step we used the first form of \eqref{eq:phi_def}: $(1-\nu^2)(a+\nu)\bigl[1+\frac{s-\nu}2\varphi(\nu)\bigr]=(1-\nu^2)(a+\nu)+(s-\nu)\bigl[(b-\nu)(a+\nu)-c^2\bigr]=-r_s(\nu)$. The left-hand side vanishes exactly when $\pm\nu$ is a symplectic eigenvalue of $\Gamma^{(s)}_E$, which has $k-1$ modes: these are therefore $k-3$ ones and the absolute values of the roots of $r_s$. Finally, $r_1(\nu)=(\nu-1)\,[(b+1)\nu+a(b+1)-c^2]$, with roots $1$ and $-u$.
\end{proof}

For the lower bound, by Proposition~\ref{prop:steering}, every Gaussian measurement of Eve splits the measured CM as $\Gamma=\gamma+2\Cov[\bm\mu]$ with $\gamma\in\cC(\Gamma)$: Eve learns $\bm\mu$ and subtracts it from Bob's record, while $\gamma_B$ fixes the noise $(\gamma_B+\1)/2$ that remains. If $\rhoG(\Gamma)$ is separable, Eve can remove all the noise and leave Bob with a coherent state. If it is entangled, part of Bob's noise is the local signature of his entanglement with Alice, which a measurement on the purification cannot remove. The least entanglement compatible with $\Gamma$ is fixed by the Gaussian entanglement of formation~\cite{WolfGEoF2004,AdessoIlluminati2005,TserkisRalph2017}: for $\xi<2$, $\rhoG(\Gamma)$ is a two-mode squeezed vacuum (TMSV) plus classical Gaussian noise, and the least entangled such TMSV has local variance
\begin{equation}\mck{\mcA{8}\\\mcN{6}}\label{eq:xstar}
 x_\star:=\begin{cases}\dfrac{(a+b)(ab-c^2+1)-2c\sqrt{\det(\Gamma+i\Omega)}}{(a+b)^2-4c^2},&\xi<2,\\[3mm]1,&\xi\geq2,\end{cases}
\end{equation}
with $\det(\Gamma+i\Omega)$ given in \eqref{eq:abc_invariants}; $g\bigl(\frac{x_\star-1}2\bigr)$ is the Gaussian entanglement of formation of $\rhoG(\Gamma)$. Eve's best Gaussian attack leaves $AB$ in this TMSV:

\begin{mainthm}[Eve's optimal Gaussian information for $\Gamma(a,b,c)$]\label{thm:abc}
For the Gaussian source of CM $\Gamma(a,b,c)$ and every $\sigma>0$,
\begin{equation}\mck{\mcN{6}\\\mcN{8}}\label{eq:IG_abc}
 \max_{\gamma\in\cC(\Gamma)}I_{\rm het}(\gamma_B;n\sigma\1)=\log\Bigl(1+\frac{2n\sigma}{x_\star+1}\Bigr),
\end{equation}
and the maximum is attained by the TMSV of local variance $x_\star$.
Moreover, $x_\star=\sup_{|\mu|<1}x(\mu)$, with $x(\mu)$ as in \eqref{eq:price_eve}.
\inwords{The best Gaussian attack leaves Alice and Bob with the least entangled two-mode squeezed vacuum compatible with the data and gives Eve everything else: her record on $\btheta$ has the noise of a heterodyne measurement of a mode of variance $x_\star$.}
\end{mainthm}

\begin{idea}
For the \emph{achievability}, the TMSV of local variance $x_\star$ is the least entangled one that becomes the measured state by adding classical noise: Eve, who holds the purification, can learn this noise and subtract it from the public record (Fig.~\ref{fig:scheme_eve}). For the \emph{optimality}, Lemma~\ref{lem:price} bounds the total precision of her record for every price $\mu$ of the noise added by her measurement, and the best price gives back $x_\star$ (Fig.~\ref{fig:price}, left): the part of Bob's noise that is the local signature of his entanglement with Alice cannot be removed by a measurement on the purification.
\end{idea}

\begin{herefig}
\centering
\begin{tikzpicture}[x=1cm,y=1cm,font=\sffamily\scriptsize]
\node[font=\sffamily\small\bfseries] at (-0.75,3.05) {(a)};
\node[draw=asmC,fill=asmC!10,rounded corners=3pt,minimum width=1.7cm,minimum height=2.3cm,align=center] (src) at (0.55,1.35) {Eve's source\\[3pt] TMSV of local\\ variance $x_\star$};
\draw[qline] (src.east |- 0,2.15) -- (6.15,2.15);
\draw[qline] (src.east |- 0,0.55) -- (6.15,0.55);
\node[anchor=south west] at (1.5,2.17) {mode $A$};
\node[anchor=south west] at (1.5,0.57) {mode $B$};
\node[gate,draw=asmC] (dA) at (3.3,2.15) {$D(\bm\mu_A)$};
\node[gate,draw=asmC] (dB) at (3.3,0.55) {$D(\bm\mu_B)$};
\node[gate,draw=resC,fill=resC!9] (enc) at (4.9,0.55) {$D(\btheta)$};
\node[det] (hA) at (6.5,2.15) {het};
\node[det] (hB) at (6.5,0.55) {het};
\draw[cline] (hA.east) -- (7.45,2.15) node[right,align=left] {$\bm x$, private};
\draw[cline] (hB.east) -- (7.45,0.55) node[right,align=left] (ypub) {$\bm y$, public};
\node[draw=asmC,dashed,rounded corners=3pt,align=center,inner sep=4pt] (mu) at (3.3,-0.95) {classical noise $\bm\mu=(\bm\mu_A,\bm\mu_B)$,\\ covariance $(\Gamma-\gamma_\star)/2$, kept by Eve};
\draw[cline,asmC] (mu.north) -- (dB.south);
\draw[cline,asmC] (dB.north) -- (dA.south);
\node[draw=asmC,fill=asmC!10,rounded corners=3pt,align=center,inner sep=4pt] (post) at (7.75,-1.05) {$\bm y-\bm\mu_B=\btheta+N$\\ $N\sim\cN\bigl(0,\frac{x_\star+1}{2}\1\bigr)$};
\draw[cline,asmC,-{Stealth[length=4pt]}] (mu.east) -- (post.west);
\draw[line width=0.6pt,-{Stealth[length=4.5pt]}] (7.75,0.22) -- (post.north);
\begin{scope}[shift={(11.45,1.0)}]
\node[font=\sffamily\small\bfseries] at (-2.0,2.05) {(b)};
\fill[black!10] (0,0) circle (1.75);
\draw[black!55] (0,0) circle (1.75);
\fill[asmC!22] (0,0) circle (1.3);
\draw[asmC] (0,0) circle (1.3);
\fill[resC!25] (0,0) circle (0.9);
\draw[resC] (0,0) circle (0.9);
\fill (0,0) circle (1.2pt) node[below=1pt] {$\btheta$};
\draw[black!60] (40:1.75) -- (2.15,1.55) node[right,align=left,text=black] {public record alone:\\ $b+1$};
\draw[asmC] (0:1.3) -- (2.15,0.1) node[right,align=left,text=black] {Eve, after subtracting $\bm\mu_B$:\\ $x_\star+1$};
\draw[resC] (-40:0.9) -- (2.15,-1.35) node[right,align=left,text=black] {Alice, given her outcome:\\ $2+\tau\xi$};
\end{scope}
\end{tikzpicture}
\caption{How Eve attains the bound of Theorem~\ref{thm:abc}. (a) The measured state $\rhoG(\Gamma)$ is the least entangled two-mode squeezed vacuum (TMSV) compatible with the data, of covariance matrix $\gamma_\star\in\cC(\Gamma)$ and local variance $x_\star$, displaced by classical Gaussian noise $\bm\mu$ of covariance $(\Gamma-\gamma_\star)/2$. An eavesdropper holding the purification learns $\bm\mu$ with a Gaussian measurement (Proposition~\ref{prop:steering}) and subtracts its $B$ component from Bob's public heterodyne record. What she cannot remove is the noise of the TMSV itself, the local signature of Bob's entanglement with Alice. (b) Variance per quadrature of the noise on the three estimates of $\btheta$ built from Bob's record (not to scale): $(b+1)/2$ for the public record alone, $(x_\star+1)/2$ for Eve, and $(2+\tau\xi)/2$ for Alice, Eq.~\eqref{eq:IA_abc}. Under GMO, the certificate ${\cal R}_{\rm G}$ of Eq.~\eqref{eq:privband} exceeds one if and only if Alice's disk is strictly inside Eve's, $x_\star>1+\tau\xi$.}
\label{fig:scheme_eve}
\end{herefig}

\begin{proof}
We take $c\geq0$, as in \eqref{eq:xstar}: the phase flip $(x_B,p_B)\mapsto(-x_B,-p_B)$ changes the sign of $c$ and leaves $\gamma_B$ unchanged.

For the standard form \eqref{eq:Gamma_abc} there are no $x$--$p$ correlations: the pair $(x_A,x_B)$ has CM $\Gamma_x=\bigl(\begin{smallmatrix}a&c\\c&b\end{smallmatrix}\bigr)$ and the pair $(p_A,p_B)$ has CM $\sigma_z\Gamma_x\sigma_z=\bigl(\begin{smallmatrix}a&-c\\-c&b\end{smallmatrix}\bigr)$. Finally, let $T_\vartheta:=\bigl(\begin{smallmatrix}\cosh\vartheta&\sinh\vartheta\\ \sinh\vartheta&\cosh\vartheta\end{smallmatrix}\bigr)$, so that $T_\vartheta T_{\vartheta'}=T_{\vartheta+\vartheta'}$, $T_\vartheta^{-1}=T_{-\vartheta}=\sigma_zT_\vartheta\sigma_z$ and $\det T_\vartheta=1$.

\emph{(A) Achievability: the least entangled TMSV below $\Gamma$.} The TMSV of local variance $x=\cosh\vartheta$, $\vartheta\geq0$, has CM $T_\vartheta$ for $(x_A,x_B)$ and $T_{-\vartheta}=\sigma_zT_\vartheta\sigma_z$ for $(p_A,p_B)$. It is therefore below $\Gamma$, i.e., it belongs to $\cC(\Gamma)$, if and only if $\Gamma_x-T_\vartheta\succeq0$. We claim that this is equivalent to
\begin{equation}\mck{\mcA{8}}\label{eq:Fx}
 f(x):=\det(\Gamma_x-T_\vartheta)=h-(a+b)\,x+2c\sqrt{x^2-1}\;\geq\;0,\qquad h:=ab-c^2+1.
\end{equation}
Indeed, a $2\times2$ symmetric matrix with non-negative determinant has two eigenvalues of the same sign, so it is either positive or negative semidefinite. If $\Gamma_x-T_\vartheta$ were negative semidefinite and nonzero, we would have $\Gamma_x\preceq T_\vartheta$ with $\Gamma_x\neq T_\vartheta$, hence $\det\Gamma_x<\det T_\vartheta=1$, against $\det\Gamma_x=ab-c^2=\nu_1\nu_2\geq1$.

We now study $f$ as a function of $\vartheta\geq0$, $f=h-(a+b)\cosh\vartheta+2c\sinh\vartheta$, using $\nu_1+\nu_2=\Delta=\sqrt{(a+b)^2-4c^2}$ and $\nu_1\nu_2=ab-c^2=h-1$ from above \eqref{eq:abc_invariants}:
\begin{itemize}
\item $f$ is concave and tends to $-\infty$ for $\vartheta\to\infty$, because $f''=-(a+b)\cosh\vartheta+2c\sinh\vartheta<0$ by $a+b>2c$.
\item Its maximum is at $\tanh\vartheta=2c/(a+b)$, where $\cosh\vartheta=(a+b)/\Delta$ and $\sinh\vartheta=2c/\Delta$, and it equals $h-\Delta=\nu_1\nu_2+1-\nu_1-\nu_2=(\nu_1-1)(\nu_2-1)\geq0$.
\item At $\vartheta=0$, $f=h-(a+b)=(a-1)(b-1)-c^2$, which by the third identity in \eqref{eq:abc_ids} is non-negative if and only if $\xi\geq2$.
\end{itemize}
Let $\vartheta_\star$ be the smallest $\vartheta\geq0$ with $f\geq0$. For $\xi\geq2$, $\vartheta_\star=0$ and $\cosh\vartheta_\star=1=x_\star$. For $\xi<2$, $f$ is negative at $\vartheta=0$, non-negative at its maximum and negative at infinity, so it has two roots $0<\vartheta_\star\leq\vartheta'_\star$, and at the smaller one the concave function $f$ is non-decreasing:
\begin{equation}\label{eq:tangency}
 f=0\qquad\text{and}\qquad \frac{df}{d\vartheta}=2c\cosh\vartheta_\star-(a+b)\sinh\vartheta_\star\geq0\qquad\text{at }\vartheta=\vartheta_\star.
\end{equation}
To compute the roots, write $f=0$ as $(a+b)x-h=2c\sqrt{x^2-1}$ and square it: $(a+b)^2x^2-2(a+b)hx+h^2=4c^2x^2-4c^2$, i.e.,
\begin{equation}
 \Delta^2x^2-2(a+b)h\,x+h^2+4c^2=0,\qquad x_\pm=\frac{(a+b)h\pm\sqrt{(a+b)^2h^2-\Delta^2(h^2+4c^2)}}{\Delta^2}=\frac{(a+b)h\pm2c\sqrt{h^2-\Delta^2}}{\Delta^2},
\end{equation}
where we used $(a+b)^2-\Delta^2=4c^2$. Moreover, by \eqref{eq:abc_invariants},
\begin{equation}
 h^2-\Delta^2=(\nu_1\nu_2+1)^2-(\nu_1+\nu_2)^2=(\nu_1^2-1)(\nu_2^2-1)=\det(\Gamma+i\Omega).
\end{equation}
Both $\cosh\vartheta_\star\leq\cosh\vartheta'_\star$ solve the quadratic equation, which has only the two solutions $x_-\leq x_+$; hence $\cosh\vartheta_\star=x_-$, which is the expression of $x_\star$ in \eqref{eq:xstar}. In conclusion, the TMSV of local variance $x_\star$ belongs to $\cC(\Gamma)$. For it $\gamma_B=x_\star\1$, and \eqref{eq:Phi} gives $I_{\rm het}(x_\star\1;n\sigma\1)=\log\bigl(1+\frac{2n\sigma}{x_\star+1}\bigr)$, the right-hand side of \eqref{eq:IG_abc}. It remains to prove that no $\gamma\in\cC(\Gamma)$ does better.

\emph{(O) Optimality.} By Proposition~\ref{prop:steering}, the left-hand side of \eqref{eq:IG_abc} is Eve's total information, public record included, optimized over her Gaussian measurements, i.e., the supremum of the information of the seeds $M_{\rm s}=\1_B\oplus M_E$ (Sec.~\ref{sec:cv_tools}). For each of them, Lemma~\ref{lem:isotropic} with $m=1$ and \eqref{eq:price_eve} give, for every $|\mu|<1$,
\begin{equation}\label{eq:Ihet_pT}
 \frac12\log\det(\1_2+2n\sigma F)\lab{a}{\leq}\log\bigl(1+n\sigma\Tr F\bigr)\lab{b}{\leq}\log\Bigl(1+\frac{2n\sigma}{x(\mu)+1}\Bigr),
\end{equation}
with \labref{a} Lemma~\ref{lem:isotropic} and \labref{b} Eq.~\eqref{eq:price_eve}.
It remains to show that $\sup_{|\mu|<1}x(\mu)\geq x_\star$; the opposite inequality then follows from (A). By \eqref{eq:phi_def}, $x(\mu)+\mu=(1-\mu^2)/\varsigma(\mu)$, where $\varsigma(\mu):=b-\mu-c^2/(a+\mu)$ is the Schur complement of the first entry of the positive matrix $\Gamma_x+\mu\sigma_z$. For a TMSV, $T_\vartheta+\mu\sigma_z$ has the Schur complement $(1-\mu^2)/(\cosh\vartheta+\mu)$: its function $x(\mu)$ is constant and equal to its local variance.

For $\xi\geq2$, $x_\star=1$ and $\varsigma(-1)=2k_2>0$ by \eqref{eq:abc_ids}, so that $x(\mu)\to1$ for $\mu\to-1$. For $\xi<2$, by (A) the matrix $\Gamma_x-T_{\vartheta_\star}$ is positive semidefinite with zero determinant, i.e., $\Gamma_x-T_{\vartheta_\star}=\bm r\bm r\tp$ with a real $\bm r=(r_A,r_B)$. If $\bm r=0$ the measured state is the TMSV itself and $x(\mu)=x_\star$ for every $\mu$. Otherwise, we use that the Schur complement of a positive $2\times2$ matrix $P$ is the minimum over real $w$ of $(w,1)P(w,1)\tp$. Evaluating this quadratic form of $\Gamma_x+\mu\sigma_z=T_{\vartheta_\star}+\mu\sigma_z+\bm r\bm r\tp$ at the minimizer $w_\mu=-\sinh\vartheta_\star/(x_\star+\mu)$ of the TMSV,
\begin{equation}\mck{\mcA{11}}\label{eq:schur_sandwich}
 \frac{1-\mu^2}{x_\star+\mu}\;\leq\;\varsigma(\mu)\;\leq\;\frac{1-\mu^2}{x_\star+\mu}+\bigl(w_\mu r_A+r_B\bigr)^2.
\end{equation}
The last term vanishes quadratically at $\mu_0:=\rho\sinh\vartheta_\star-x_\star$, with $\rho:=r_A/r_B$, so that $x(\mu)\to x_\star$ for $\mu\to\mu_0$, provided that $|\mu_0|\leq1$. This is the tangency condition \eqref{eq:tangency}. Indeed, $r_A^2+r_B^2=a+b-2x_\star$ and $r_Ar_B=c-\sinh\vartheta_\star$, and \eqref{eq:tangency} with $a+b\geq2x_\star$ gives $2c\cosh\vartheta_\star\geq(a+b)\sinh\vartheta_\star\geq2\cosh\vartheta_\star\sinh\vartheta_\star$, with equality only for $\bm r=0$; hence $r_Ar_B>0$ and $\rho>0$. Now $|\mu_0|\leq1$ reads $(x_\star-1)/\sinh\vartheta_\star\leq\rho\leq(x_\star+1)/\sinh\vartheta_\star$, and the two bounds are the inverse of each other, so that it is equivalent to
\begin{equation}
 \rho+\frac1\rho=\frac{a+b-2x_\star}{c-\sinh\vartheta_\star}\;\leq\;\frac{2x_\star}{\sinh\vartheta_\star},\qquad\text{i.e.,}\qquad(a+b)\sinh\vartheta_\star\leq2c\cosh\vartheta_\star,
\end{equation}
which is \eqref{eq:tangency}.
\end{proof}

For $\xi<2$ the optimal Gaussian measurement is attained in an infinite-squeezing limit, since Eve has to learn exactly the two classical noise variables that separate the measured state from the optimal TMSV: if each normal mode of $\Gamma$ is purified with a TMSV, Eve holds two modes and steers $AB$ to the optimal TMSV with the Bell-type measurement of the commuting quadratures $x_{E_1}+x_{E_2}$ and $p_{E_1}-p_{E_2}$. Instead, for $\xi>2$ this measurement is no longer optimal.

Theorem~\ref{thm:abc} gives Eve's optimum over Gaussian measurements. Whether it is also her accessible information, i.e., whether GMO holds, depends on where $\Gamma$ lies in the physical region, which we discuss next:
\begin{remark}[Optimality of Gaussian measurements at the boundary]\label{rem:GMO_abc}
\tagsketch\ 
On the boundary of the physical region, $x_\star=(a+b)/(|a-b|+2)$, i.e., where the last of~\eqref{eq:Gamma_abc} is saturated, Eve's ensemble is single-mode and gauge invariant, then Holevo's threshold conditions are satisfied~\cite{Holevo2019} and therefore heterodyne detection is optimal among all measurements:
\begin{equation}\mck{\mcA{8}\\\mcN{16}}\label{eq:Iacc_boundary}
 \Iacc\bigl(\cN(0,\Sigma_{\rm post});\{\varrho_{\btheta}\}\bigr)=\log\Bigl(1+\frac{2 n\sigma}{x_\star+1}\Bigr)=\log\Bigl(1+n\sigma\,\frac{|a-b|+2}{\max\{a,b\}+1}\Bigr).
\end{equation}
Indeed, in this case one symplectic eigenvalue of $\Gamma$ is equal to one, thus Eve holds a single mode of the purification of Sec.~\ref{sec:cv_tools}: $L$ for pure loss, where the amplifier is trivial, or $I$ for quantum-limited amplification, where the loss is. Then it can be seen that the signals $\varrho_{\btheta}$ are thermal states of variance $u$, displaced by a multiple of $\btheta$ (pure loss) or of its reflection $\sigma_z\btheta$ (amplification), and the ensemble is gauge invariant. 
\end{remark}

We are then ready to compute the final privacy ratio. Alice's information is \eqref{eq:IA_abc}, and $I_{\rm het}(\Gamma_B;n\Sigma)=\log\bigl(1+\frac{2n\sigma}{b+1}\bigr)$.
By Corollary~\ref{cor:privacy_cv}, Lemma~\ref{lem:spectra} and Theorem~\ref{thm:abc}, for every collective attack compatible with $\Gamma(a,b,c)$, the lower bound ${\cal R}_g$ on the error-volume ratio is bracketed as
\begin{equation}\mck{\mcN{13}}\label{eq:privband}
 {\cal R}_\chi\leq{\cal R}_g\leq {\cal R}_{\rm G},\qquad {\cal R}_\chi:=\frac{1+\frac{2n\sigma}{2+\tau\xi}}{1+\frac{2n\sigma}{b+1}}\,e^{-\chi_E},\qquad {\cal R}_{\rm G}:=\frac{1+\frac{2n\sigma}{2+\tau\xi}}{1+\frac{2n\sigma}{x_\star+1}}.
\end{equation}
The left end is an unconditional certificate; the right end \tagcond{GMO} is the value of the bound under GMO, and its exact value on the boundary (Remark~\ref{rem:GMO_abc}). They are the dashed and solid curves of \MTfigCVEve\ of the main text.

Both ends can be written as explicit functions of the channel parameters $(\tau,\xi)$ and of one of the two variances, our parametrization of choice for the plots: \MTfigCVEve\ is drawn at fixed $b$, with $a=1+(b-1)/\tau-\xi$ from \eqref{eq:tauxi}, and \MTfigCVBobs\ at fixed $a$.

\subsubsection{Two untrusted Bobs}\label{sec:bobs_cv}

We now consider the other limit case, where the coalition of all the Bobs attempts to read the parameters; by \eqref{eq:monotone_U} it dominates every smaller coalition. Here $\mathsf H=\varnothing$ and $S=BE$, and in the one-round description with prior $n\Sigma$ of \eqref{eq:1_to_n_rounds} the objects of Lemma~\ref{lem:decoupling} are
\begin{equation}\label{eq:cv_bobs_data}
 K\btheta=\btheta\oplus0_E,\qquad\Sigma_{\rm post}=n\Sigma,\qquad\Gamma_{S|\mathsf H}=\Gamma_S,\qquad\varrho_{\btheta}=D_B(\btheta)\,\rhoG(\Gamma_S)\,D_B(\btheta)^\dagger,
\end{equation}
with $\Gamma_S$ the CM of the $BE$ marginal of a Gaussian purification of $\rhoG(\Gamma)$. Since no Bob is honest, there is no public record: the term $I_{\rm het}(\Gamma_{\mathsf H};n\Sigma_{\mathsf H})$ of \eqref{eq:Jsplit} and \eqref{eq:privacy_cv} is absent, and the certificate of Corollary~\ref{cor:privacy_cv} reads
\begin{equation}\label{eq:Rg_bobs}
 {\cal R}_g=\exp\Bigl[\frac1m\Bigl(I_A^{\rm het}-\Iacc\bigl(\cN(0,n\Sigma);\{\varrho_{\btheta}\}\bigr)\Bigr)\Bigr],
\end{equation}
where Alice's term is computed for an honest run, as explained in Remark~\ref{remark_alice_dishonest_bobs}. The information that the declared measurements would have made public is not lost, but included in the optimization over the measurements of the coalition: heterodyning the modes $B$ and then measuring $E$ as the eavesdropper of Sec.~\ref{sec:cv_example} is one particular measurement on $BE$. Hence the accessible information in \eqref{eq:Rg_bobs} is at least the total information of the eavesdropper, i.e., $I_{\rm het}(\Gamma_B;n\Sigma)$ plus her conditional accessible information, in agreement with \eqref{eq:monotone_U}.

As for the eavesdropper, with the notation of Sec.~\ref{sec:purification}, we write $\chi_{BE}$ and $I^{\rm G}_{BE}$ for the upper and lower bound of Proposition~\ref{prop:LG} on the accessible information in \eqref{eq:Rg_bobs}. With $[\cX]_B$ the block of $\cX$ on the Bobs' modes, so that $K\tp\cX K=[\cX]_B$, \eqref{eq:LGn} specializes to
\begin{equation}\label{eq:BE_ext}
\begin{gathered}
 I^{\rm G}_{BE}\;\leq\;\Iacc\bigl(\cN(0,n\Sigma);\{\varrho_{\btheta}\}\bigr)\;\leq\;\chi_{BE},\\
 I^{\rm G}_{BE}=\sup_{M_{\rm s}+i\Omega\succeq0}\frac12\log\det\Bigl(\1_{2m}+2n\Sigma\,\bigl[(\Gamma_S+M_{\rm s})^{-1}\bigr]_B\Bigr),\qquad\chi_{BE}=\SG\bigl(\Gamma_S+2n\Sigma\oplus0_E\bigr)-\SG(\Gamma_A),
\end{gathered}
\end{equation}
where we used $\SG(\Gamma_S)=\SG(\Gamma_A)$, since $ABE$ is pure. The seed $M_{\rm s}$ may entangle the Bobs' modes with the purifying ones.
We first solve the case of one Bob ($m=1$), and then show that two Bobs ($m=2$) with an exchange-symmetric CM are two independent instances of it.
\par\vspace{\baselineskip}

\paragraph*{One untrusted Bob.} We take the CM $\Gamma(a,b,c)$ and the prior of Sec.~\ref{sec:cv_tools}, so that Alice's information is \eqref{eq:IA_abc}. For the Holevo bound we need the symplectic spectrum of the average state of the receiver:
\begin{lemma}[Spectrum of an untrusted Bob's average state]\label{lem:spectra_BE}
For every Gaussian purification of $\rhoG(\Gamma(a,b,c))$ and every $\sigma>0$, the symplectic eigenvalues of $\bar\Gamma_S=\Gamma_S+2n\sigma(\1_B\oplus0_E)$ are all equal to one, except possibly for the absolute values of the roots $\bar\nu_1,\bar\nu_2,\bar\nu_3$ of the cubic polynomial
\begin{equation}\mck{\mcA{7}\\\mcN{5}}\label{eq:cubic}
 p(\nu):=\nu^3+(a+2n\sigma)\,\nu^2-\bigl[1+2n\sigma(b-a)\bigr]\,\nu-\bigl[a+2n\sigma(ab-c^2)\bigr].
\end{equation}
The roots are real, $\bar\nu_1,\bar\nu_2<0<\bar\nu_3$, and given by
\begin{equation}\mck{\mcN{5}}\label{eq:viete}
 \bar\nu_{3-j}=-\frac{\alpha_2}3+2\sqrt{-\frac P3}\,\cos\Bigl[\frac13\arccos\Bigl(\frac{3Q}{2P}\sqrt{-\frac3P}\Bigr)-\frac{2\pi j}3\Bigr],\qquad j=0,1,2,
\end{equation}
where $\alpha_2,\alpha_1,\alpha_0$ are the coefficients of $\nu^2,\nu,1$ in $p(\nu)$, $P:=\alpha_1-\alpha_2^2/3<0$ and $Q:=2\alpha_2^3/27-\alpha_2\alpha_1/3+\alpha_0$. Consequently,
\begin{equation}\mck{\mcN{5}}\label{eq:chiBE_explicit}
 \chi_{BE}=\sum_{j=1}^3g\Bigl(\frac{|\bar\nu_j|-1}2\Bigr)-g\Bigl(\frac{a-1}2\Bigr).
\end{equation}
For $a=1$, where $c=0$, the roots are $-1$ and $-n\sigma\pm\sqrt{(n\sigma)^2+2b\,n\sigma+1}$.
\end{lemma}
\begin{proof}
By \eqref{eq:det_identity} with $\cX=2n\sigma\1$, i.e., $x_\pm=2n\sigma$,
\begin{equation}\mck{\mcA{7}}\label{eq:pq_phi}
 \det(\bar\Gamma_S-i\nu\Omega)=(a^2-\nu^2)(1-\nu^2)^{k-1}\bigl[1+n\sigma\varphi(-\nu)\bigr]\bigl[1+n\sigma\varphi(\nu)\bigr]=(1-\nu^2)^{k-3}\,p(\nu)\,p(-\nu),
\end{equation}
where we used that, by the first form of \eqref{eq:phi_def}, $p(\nu)=(\nu^2-1)(a+\nu)\,[1+n\sigma\varphi(\nu)]$. The left-hand side vanishes exactly when $\pm\nu$ is a symplectic eigenvalue of $\bar\Gamma_S$. Hence the roots of $p$ are real and, up to their sign, they are symplectic eigenvalues of $\bar\Gamma_S$, and all the others are equal to one. The coefficients of $p$ have exactly one sign change, whatever the sign of the linear one, because $ab-c^2=\det\Gamma(a,b,c)^{1/2}\geq1$. By Descartes' rule of signs $p$ has exactly one positive root, and, since $p(0)<0$, the other two are negative; \eqref{eq:viete} is the trigonometric solution of a cubic with three real roots. Finally $\SG(\Gamma_S)=\SG(\Gamma_A)=g\bigl(\frac{a-1}2\bigr)$, and for $a=1$, $p(\nu)=(\nu+1)\,[\nu^2+2n\sigma\,\nu-(1+2n\sigma\,b)]$.
\end{proof}
For the Gaussian bound we have instead:
\begin{mainthm}[Optimal Gaussian information of an untrusted Bob]\label{thm:IG_BE}
For the Gaussian source of CM $\Gamma(a,b,c)$ and every $\sigma>0$,
\begin{equation}\mck{\mcA{9}\\\mcN{8}}\label{eq:IG_BE}
 I^{\rm G}_{BE}=\log\bigl(1+n\sigma\,\varphi^\star\bigr),\qquad\varphi^\star:=\min_{-1\leq\mu\leq1}\varphi(\mu).
\end{equation}
The supremum in \eqref{eq:BE_ext} is approached, for every $n\sigma$, by the homodyne detection of two commuting collective quadratures of $BE$. For $a=1$, $\varphi^\star=b+\sqrt{b^2-1}$.
\inwords{With Gaussian measurements, a Bob who holds the purification reaches at most the total precision $\varphi^\star$ on his own displacement, a function of the measured covariance matrix only; he reaches it by measuring two commuting collective quadratures of his mode and of the purifying ones.}
\end{mainthm}

\begin{idea}
The proof has the same structure as that of Theorem~\ref{thm:abc}. The \emph{optimality} is Lemma~\ref{lem:price}, now for arbitrary seeds (Fig.~\ref{fig:price}, right). For the \emph{achievability}, to estimate the two components $\theta_x,\theta_p$ of the displacement the receiver measures a collective position $q_x$ and a collective momentum $q_p$ of its modes, which should carry as much signal and as little noise as possible, and should be jointly measurable. In the purification of Sec.~\ref{sec:cv_tools} the receiver holds the three copies \eqref{eq:normal_form} of the displacement: a noisy one, hidden by the thermal noise of the arm kept by Alice, a quantum-limited one leaked by the loss, and a quantum-limited phase-conjugate one produced by the amplification. The direct copies and the conjugate one contribute to the commutator of $q_x$ and $q_p$ with opposite signs, for the same reason as the sum of the positions and the difference of the momenta of two modes commute in a Bell measurement: the conjugate copy can thus pay for the joint measurement of the direct ones, and the best weights of the three copies give two commuting quadratures that reach $\varphi^\star$ (Fig.~\ref{fig:scheme_bob}).
\end{idea}

\begin{herefig}
\centering
\begin{tikzpicture}[x=1cm,y=1cm,font=\sffamily\scriptsize]
\node[font=\sffamily\small\bfseries] at (-0.75,3.55) {(a)};
\node[draw,fill=black!6,rounded corners=3pt,minimum width=1.25cm,minimum height=2.5cm,align=center] (src) at (0.3,2.0) {TMSV\\ variance\\ $a$};
\draw[qline] (src.east |- 0,3.0) -- (6.0,3.0) node[right] {$A$: Alice};
\draw[qline] (src.east |- 0,1.0) -- (6.0,1.0) node[right] {$B$};
\draw[qline] (1.55,2.0) node[left] {vac.} -- (6.0,2.0) node[right] {$L$};
\draw[qline] (2.95,0.0) node[left] {vac.} -- (6.0,0.0) node[right] {$I$};
\node[gate,minimum height=1.5cm] (bs) at (2.35,1.5) {loss\\[1pt] $\frac{k_1}{1+k_3}$};
\node[gate,minimum height=1.5cm] (amp) at (3.85,0.5) {gain\\[1pt] $1+k_3$};
\node[gate,draw=resC,fill=resC!9] (enc) at (5.15,1.0) {$D(\btheta)$};
\draw[asmC,dashed,rounded corners=3pt,line width=0.7pt] (5.85,-0.3) rectangle (6.55,2.3);
\node[asmC,anchor=north,align=center] at (5.6,-0.4) {receiver $S=BE$, $E=LI$};
\draw[-{Stealth[length=5pt]},line width=0.8pt,black!60] (6.95,1.0) -- (7.95,1.0);
\node[align=center,text=black!70] at (7.45,1.75) {undo gain\\ and loss\\ on $S$};
\begin{scope}[shift={(9.4,0)}]
\node[font=\sffamily\small\bfseries] at (-1.35,3.55) {(b)};
\foreach \y/\st/\dd/\nm in {2.6/{thermal $a$}/{D(\sqrt{k_1}\,\btheta)}/{noisy copy},
                            1.5/{vacuum}/{D(\sqrt{k_2}\,\btheta)}/{quantum-limited copy},
                            0.4/{vacuum}/{D(\sqrt{k_3}\,\sigma_z\btheta)}/{phase-conjugate copy}}{
  \draw[qline] (-0.25,\y) node[left] {\st} -- (4.3,\y);
  \node[gate,draw=resC,fill=resC!9] at (1.05,\y) {$\dd$};
  \node[anchor=south west,text=black!70] at (-0.25,\y+0.27) {\nm};
}
\node[gate,minimum height=2.9cm,minimum width=1.25cm,draw=asmC,fill=asmC!10] (mix) at (3.3,1.5) {combine\\ with\\ weights\\ $u_1,u_2,u_3$};
\draw[qline] (mix.east |- 0,2.2) -- (4.7,2.2) node[det,right] (hx) {hom};
\draw[qline] (mix.east |- 0,0.8) -- (4.7,0.8) node[det,right] (hp) {hom};
\node[right] at (hx.east) {$q_x\to w\,\theta_x$};
\node[right] at (hp.east) {$q_p\to w\,\theta_p$};
\node[anchor=north west,align=left,draw=asmC,dashed,rounded corners=3pt,inner sep=4pt] at (-1.2,-0.3)
 {commutator ledger: $[q_x,q_p]=i\,(\underbrace{u_1^2+u_2^2}_{\text{direct copies}}-\underbrace{u_3^2}_{\text{conjugate}})=0$ at the best price};
\end{scope}
\end{tikzpicture}
\caption{How an untrusted Bob holding the purification attains the bound of Theorem~\ref{thm:IG_BE}. (a) The purification of Sec.~\ref{sec:cv_tools}: one arm of a two-mode squeezed vacuum goes to Alice, the other one crosses a pure-loss channel and a quantum-limited amplifier, whose environments $L$ and $I$ belong to the receiver together with the encoded mode $B$. (b) Undoing the two operations, a Gaussian unitary on $S$, leaves three copies of the displacement, Eq.~\eqref{eq:normal_form}: one hidden by the thermal noise of the missing arm, one at the quantum limit, and a phase-conjugate one. The receiver measures two collective quadratures $q_x,q_p$, Eq.~\eqref{eq:qxqp}, with the matched-filter weights \eqref{eq:u_opt}. The direct copies and the conjugate one enter the commutator with opposite signs: at the optimal weights the two quadratures commute, and their joint homodyne detection adds no noise, giving the total precision $\varphi^\star$.}
\label{fig:scheme_bob}
\end{herefig}

\begin{proof}
\emph{(O) Optimality.} By Lemma~\ref{lem:isotropic} with $m=1$ and \eqref{eq:price_all}, the information of every seed is $\frac12\log\det(\1_2+2n\sigma F)\leq\log(1+n\sigma\Tr F)\leq\log(1+n\sigma\varphi(\mu))$ for every $|\mu|<1$, hence it is at most $\log(1+n\sigma\varphi^\star)$ by continuity, with equality if $F=\frac12\varphi^\star\1_2$.

\emph{(A) Achievability.} By Lemma~\ref{lem:properties}(a) we may choose the purification of Sec.~\ref{sec:cv_tools}, in which, up to a Gaussian unitary, the receiver holds the three modes \eqref{eq:normal_form}, with quadratures $(x_j,p_j)$ and CM $\Lambda\otimes\1_2$, $\Lambda:=\diag(a,1,1)$.

For real weights $\bu=(u_1,u_2,u_3)$ consider the quadratures
\begin{equation}\mck{\mcN{9}}\label{eq:qxqp}
 q_x=u_1x_1+u_2x_2+u_3x_3,\qquad q_p=u_1p_1+u_2p_2-u_3p_3,\qquad[q_x,q_p]=i\,(u_1^2+u_2^2-u_3^2).
\end{equation}
By \eqref{eq:normal_form} their means are $w\,\theta_x$ and $w\,\theta_p$, with $w:=\sum_ju_j\sqrt{k_j}$, and they have uncorrelated noises of variance $\bu\tp\Lambda\bu$. If they commute, their joint homodyne detection, a limit of general-dyne measurements with infinitely squeezed seeds, adds no noise, and it gives
\begin{equation}\mck{\mcA{9}\\\mcN{9}}\label{eq:F_homodyne}
 F=\frac{w^2}{\bu\tp\Lambda\bu}\,\1_2.
\end{equation}
We choose the weights of a matched filter, each amplitude divided by the noise of its copy, corrected by a price $\mu$ for the joint measurement, with opposite signs for the direct and the conjugate copies:
\begin{equation}\mck{\mcA{9}\\\mcN{9}}\label{eq:u_opt}
 u_1=\frac{\sqrt{k_1}}{a+\mu},\qquad u_2=\frac{\sqrt{k_2}}{1+\mu},\qquad u_3=\frac{\sqrt{k_3}}{1-\mu},\qquad\text{for which}\qquad u_1^2+u_2^2-u_3^2=-\frac12\,\varphi'(\mu),
\end{equation}
by differentiating \eqref{eq:phi_def}. Let $\mu_\star$ be the minimizer of $\varphi$ on $[-1,1]$ and take $\mu=\mu_\star$. If $|\mu_\star|<1$, then $\varphi'(\mu_\star)=0$ and the two quadratures commute. Moreover $w=\varphi^\star/2$ and, adding $-\mu_\star(u_1^2+u_2^2-u_3^2)=0$,
\begin{equation}
 \bu\tp\Lambda\bu=(a+\mu_\star)u_1^2+(1+\mu_\star)u_2^2+(1-\mu_\star)u_3^2=\frac{\varphi^\star}2,\qquad\text{so that}\qquad F=\frac{\varphi^\star}2\,\1_2.
\end{equation}
If $\mu_\star=1$, then $k_3=0$, since otherwise $\varphi$ diverges there: there is no conjugate copy, nothing can compensate the commutator of the direct ones, and the full price of heterodyne detection is paid. Formally, the third mode is an undisplaced vacuum, and with $u_3:=(u_1^2+u_2^2)^{1/2}$ it is the ancilla that makes $q_x$ and $q_p$ commute; the same computation gives $F=\frac12\varphi^\star\1_2$. If $\mu_\star=-1$, then $k_2=0$ and $\varphi'(-1)\geq0$, i.e., $u_3^2\geq u_1^2$: the conjugate copy dominates, the second mode is the ancilla, with $u_2:=(u_3^2-u_1^2)^{1/2}$, and again $F=\frac12\varphi^\star\1_2$. Finally, for $a=1$ the condition $u_2=u_3$ for the two quadratures to commute gives $(1-\mu_\star)/(1+\mu_\star)=\sqrt{k_3/k_2}$, i.e., $\mu_\star=b-\sqrt{b^2-1}$, and $\varphi^\star=(\sqrt{k_2}+\sqrt{k_3})^2=b+\sqrt{b^2-1}$: the direct and the conjugate copy enter with equal weights, in the Bell measurement of $x_2+x_3$ and $p_2-p_3$.
\end{proof}

The two parts of the proof are linked by the weights \eqref{eq:u_opt}: the commutator of the quadratures \eqref{eq:qxqp} is $-\frac i2\varphi'(\mu)$, so that the bound \eqref{eq:price_all} decreases with the price $\mu$ as long as the direct copies dominate the commutator, and increases when the conjugate copy does. The bound, hence $I^{\rm G}_{BE}$, only depends on the measured CM, whereas the purification is needed to identify the measurement that attains it.

As for the eavesdropper (Theorem~\ref{thm:abc}), the optimal measurement does not depend on the prior: $n\sigma$ enters \eqref{eq:IG_BE} only through the logarithm. Moreover, by the remark after Lemma~\ref{lem:price}, $\varphi^\star\geq2/(x_\star+1)$, i.e., the untrusted Bob is at least as informed as the eavesdropper with the public record.

\begin{remark}[Optimality of Gaussian measurements]\label{rem:GMO_BE}
\tagsketch\ 
\emph{Pure loss.} If there is no conjugate copy, $k_3=0$, all the modes of \eqref{eq:normal_form} are displaced by multiples of $\btheta$: the ensemble is gauge invariant and heterodyne detection is optimal among all measurements~\cite{Holevo2019}, so that $I^{\rm G}_{BE}$ is the accessible information, with $\mu_\star=1$:
\begin{equation}\mck{\mcA{4}}\label{eq:exact_xi0}
 \Iacc\bigl(\cN(0,n\Sigma);\{\varrho_{\btheta}\}\bigr)=I^{\rm G}_{BE}=\log\bigl(1+n\sigma\,\varphi(1)\bigr),\qquad\varphi(1)=\frac{2k_1}{a+1}+k_2.
\end{equation}
\end{remark}

\paragraph*{Two untrusted Bobs.}
Assume now there are two Bobs and a single-mode Alice ($m=2$, $d=4$), an isotropic prior $\Sigma=\sigma\1_4$, and the check rounds return a CM that is symmetric under the exchange of the two Bobs. In the ordering $(A,B_1,B_2)$,
\begin{equation}\mck{\mcA{10}}\label{eq:balanced}
 \Gamma=\begin{pmatrix}a\,\1&\frac{c}{\sqrt2}\,\sigma_z&\frac{c}{\sqrt2}\,\sigma_z\\[1.5mm]\frac{c}{\sqrt2}\,\sigma_z&\frac{b_++b_-}{2}\,\1&\frac{b_+-b_-}{2}\,\1\\[1.5mm]\frac{c}{\sqrt2}\,\sigma_z&\frac{b_+-b_-}{2}\,\1&\frac{b_++b_-}{2}\,\1\end{pmatrix}\underset{\;B_\pm=(B_1\pm B_2)/\sqrt2\;}{\simeq}\qquad\Gamma(a,b_+,c)\oplus b_-\1 ,
\end{equation}
where the two expressions are congruent up to a balanced beam splitter on the Bobs' modes, after which the pair $(A,B_+)$ is in the standard form \eqref{eq:Gamma_abc} and the difference mode $B_-$ is uncorrelated with it. Hence $\Gamma$ is physical if and only if $(a,b_+,c)$ satisfy the conditions in \eqref{eq:Gamma_abc} and $b_-\geq1$. The coalition holds both modes and can apply the beam splitter itself. The displacements become $\btheta_\pm=(\btheta_1\pm\btheta_2)/\sqrt2$ on $B_\pm$, again independent and with uncorrelated prior $\cN(0,\sigma\1_2)$, and neither Alice's information \eqref{eq:IA_het} nor the quantities in \eqref{eq:BE_ext} change, because the prior is isotropic. We therefore work with the two \emph{parameter sectors} $\pm$, i.e., with the right-hand side of \eqref{eq:balanced}; all the results below hold for arbitrary $(a,b_+,b_-,c)$.

The two sectors are two instances of the standard form \eqref{eq:Gamma_abc}, $\Gamma(a,b_+,c)$ and $\Gamma(1,b_-,0)$, and we label both with \eqref{eq:tauxi}, with the same transmissivity:
\begin{equation}\label{eq:balanced_attack}
 c^2=\tau(a^2-1),\qquad b_+=\tau(a+\xi_+)+(1-\tau),\qquad b_-=\tau(1+\xi_-)+(1-\tau)=1+\tau\xi_-,
\end{equation}
with $\xi_+\geq\max\{0,2-2/\tau\}$ and $\xi_-\geq0$. This is only a change of variables for $(b_+,b_-,c)$, and it describes the following attack. A two-mode squeezed vacuum of variance $a$ has its travelling arm split on a balanced beam splitter between the two Bobs, and each output crosses a phase-insensitive channel of transmissivity $\tau$; the environments of the two channels can be correlated. The modes $B_\pm$ are obtained by undoing the beam splitter after the two channels. Since the two channels have the same transmissivity, the two beam splitters cancel: $B_+$ is the travelling arm and $B_-$ is the vacuum of the unused port, i.e., a two-mode squeezed vacuum of variance $1$, each after a channel of transmissivity $\tau$, whose excess noises $\xi_\pm$ are those of the sum and of the difference of the two environments. For independent and identical environments, as in the main text and in the plots, the two channels are covariant under every passive unitary $U$ of the two modes, $(\cN_{\tau,\xi}\otimes\cN_{\tau,\xi})(U\rho\,U^\dagger)=U\,(\cN_{\tau,\xi}\otimes\cN_{\tau,\xi})(\rho)\,U^\dagger$, and $\xi_+=\xi_-=\xi$; noises that are correlated between the two environments give $\xi_+>\xi_-$, and anticorrelated ones $\xi_+<\xi_-$. As a pair of channels, the attack also requires $\xi_-\geq2-2/\tau$ for $\tau>1$, which we do not need to assume.

\begin{corollary}[Two untrusted Bobs]\label{cor:two_bobs}
For the CM \eqref{eq:balanced} and the prior $\Sigma=\sigma\1_4$, let $\varphi_\pm$, $\varphi_\pm^\star$ and $\chi_{BE}^\pm$ be the functions \eqref{eq:phi_def}, their minima and the Holevo bounds \eqref{eq:chiBE_explicit} of the two sectors, $\Gamma(a,b_+,c)$ and $\Gamma(1,b_-,0)$. Then
\begin{equation}\mck{\mcA{10}}\label{eq:IA_balanced}
 I_A^{\rm het}=\sum_\pm\log\Bigl(1+\frac{2n\sigma}{2+\tau\xi_\pm}\Bigr),\qquad\chi_{BE}=\chi_{BE}^++\chi_{BE}^-,\qquad I^{\rm G}_{BE}=\sum_\pm\log\bigl(1+n\sigma\,\varphi_\pm^\star\bigr),
\end{equation}
where, for the $-$ sector,
\begin{equation}\mck{\mcA{10}}\label{eq:minus_sector}
 \varphi_-(\mu)=\frac{2+\tau\xi_-}{1+\mu}+\frac{\tau\xi_-}{1-\mu},\qquad\varphi_-^\star=1+\tau\xi_-+\sqrt{\tau\xi_-(2+\tau\xi_-)},\qquad\chi_{BE}^-=\sum_\pm g\Bigl(\frac{\sqrt{(n\sigma)^2+2b_-n\sigma+1}\pm n\sigma-1}2\Bigr).
\end{equation}
\end{corollary}
\begin{proof}
In the basis $B_\pm$ the state, its purification and the prior are products over the two sectors, so that $F_A$, $\bar\Gamma_S$ and $[(\Gamma_S+i\mu\Omega)^{-1}]_B$ are direct sums: the three claims are Proposition~\ref{thm:alice_cv}, Lemma~\ref{lem:spectra_BE} and, by Lemma~\ref{lem:isotropic} with $m=2$, Lemma~\ref{lem:price} and Theorem~\ref{thm:IG_BE}, applied to each sector, with $a=1$ and $b=b_-$ in \eqref{eq:minus_sector}.
\end{proof}
By \eqref{eq:Rg_bobs} with $m=2$, for every collective attack compatible with the CM \eqref{eq:balanced} the lower bound ${\cal R}_g$ on the error-volume ratio is then bracketed as
\begin{equation}\mck{\mcN{13}}\label{eq:privband_bobs}
 {\cal R}_\chi\leq{\cal R}_g\leq{\cal R}_{\rm G},\qquad
 {\cal R}_\chi:=\prod_\pm\Bigl(1+\frac{2n\sigma}{2+\tau\xi_\pm}\Bigr)^{1/2}e^{-\chi_{BE}^\pm/2},\qquad
 {\cal R}_{\rm G}:=\prod_\pm\Biggl[\frac{1+\frac{2n\sigma}{2+\tau\xi_\pm}}{1+n\sigma\,\varphi_\pm^\star}\Biggr]^{1/2}.
\end{equation}
As in \eqref{eq:privband}, the left end is an unconditional certificate and the right end \tagcond{GMO} is the value of the bound under GMO, which is exact for $\xi_+=\xi_-=0$, where neither sector has a conjugate copy (Remark~\ref{rem:GMO_BE}). These are the dashed and solid curves of \MTfigCVBobs\ of the main text, where $\xi_+=\xi_-=\xi$. Alice's mode is correlated with the sum mode only, and the noise of the difference mode, which enters her record entirely, is instead a resource for the coalition: for $\xi_->0$ its optimal measurement in the $-$ sector is the Bell measurement of continuous-variable dense coding, and $\varphi_-^\star>1>2/(2+\tau\xi_-)$. Hence the factor of the $-$ sector in ${\cal R}_{\rm G}$ is smaller than one, and privacy against the coalition can only come from the $+$ sector, where the receiver lacks the arm kept by Alice.

\section{Qubit phase sensing}\label{sec:qubit}

Here we treat phase sensing with qubit probes, for the two extreme receivers of Sec.~\ref{sec:purification}: the eavesdropper with one honest Bob ($\mathsf U=\varnothing$), and the coalition of two untrusted Bobs holding the purification ($\mathsf H=\varnothing$). As in the CV case, both are controlled by the same object, here a family of flagged pure states determined by the check data (Sec.~\ref{sec:reference}): we compress its $n$ rounds exactly, we bound its accessible information from above with the Holevo quantity and, for a uniform prior, from below with a covariant measurement. The two examples of the main text follow in Secs.~\ref{sec:qubit_example} and~\ref{sec:bobs_qubit}.

\begin{herefig}
\centering
\begin{tikzpicture}[x=1cm,y=1cm]
\node[dep] (flags) at (0,0) {Lemma~\ref{lem:flags}\\ data processing, flags};
\node[dep] (flag) at (3.4,0) {Lemma~\ref{lem:flag}\\ flag domination};
\node[dep] (comp) at (6.8,0) {Proposition~\ref{prop:compression}\\ compression\\ of $n$ rounds};
\node[dep] (hol) at (10.2,0.6) {Proposition~\ref{thm:hierarchy}\\ Holevo bound $\chi_{\rm unif}$};
\node[dep] (cov) at (10.2,-0.6) {Proposition~\ref{prop:cov}\\ covariant bound $\cJ^{\rm cov}$};
\node[depout] (R) at (13.8,0) {Eq.~\eqref{eq:R_bounds}\\ ${\cal R}_\chi\leq{\cal R}_q\leq{\cal R}_{\rm cov}$};
\node[depmain] (ref) at (3.4,-1.75) {Proposition~\ref{thm:reference}\\ eavesdropper:\\ ensemble attained};
\node[depmain] (tab) at (6.8,-1.75) {Proposition~\ref{prop:table}\\ two Bobs:\\ ensemble fixed};
\node[depout] (ex) at (13.8,-1.75) {\MTfigQubitEve, \MTfigQubitBobs\\ of the main text};
\draw[darr] (flags) -- (flag);
\draw[darr] (flag) -- (comp);
\draw[darr] (flags.north) -- ++(0,0.3) -| (comp.north);
\draw[darr] (comp.east) -- ++(0.3,0) |- (hol.west);
\draw[darr] (comp.east) -- ++(0.3,0) |- (cov.west);
\draw[darr] (hol.east) -- ++(0.3,0) |- ([yshift=4pt]R.west);
\draw[darr] (cov.east) -- ++(0.3,0) |- ([yshift=-4pt]R.west);
\draw[darr] (flag) -- (ref);
\draw[darr] (flag.south east) -- (tab.north west);
\draw[darr] (tab) -- (ex);
\draw[darr] (ref.south) -- ++(0,-0.3) -| ([xshift=-8pt]ex.south);
\draw[darr] (R) -- (ex);
\end{tikzpicture}
\caption{Logical dependencies of Sec.~\ref{sec:qubit}. Blue: results quoted in the main text; green: quantities plotted there.}
\label{fig:dep_qubit}
\end{herefig}

\subsection{Model}\label{sec:qubit_model}

We consider the protocol of Ref.~\cite{Rosati2026} and its extension to several Bobs. Alice holds a qubit $A$ and $m$ Bobs hold qubits $B=B_1\cdots B_m$; we will need $m=1$ for the eavesdropper and $m=2$ for the untrusted Bobs. Before the encoding the state $\rho_{ABE}$ does not depend on the phases $\btheta=(\theta_1,\ldots,\theta_m)$, which have an arbitrary prior $\pi$ on $[0,2\pi)^m$. Bob $j$ applies $e^{-i\theta_j\sigma_{z,j}/2}$, i.e., $U(\btheta)=\exp[-\frac i2\sum_j\theta_j\sigma_{z,j}]$, with the same $\btheta$ in all the $n$ rounds. We label the eigenstates of $\sigma_z$ by a bit, $\sigma_z\ket b=(-1)^b\ket b$, and those of the Bobs' qubits by $\bb\in\{0,1\}^m$, so that, up to a global phase, $U(\btheta)\ket{\bb}=e^{i\bb\cdot\btheta}\ket{\bb}$. Assuming collective attacks, the pre-encoding marginal of the $n$ rounds on $AB$ is $\rho_{AB}^{\otimes n}$, and $\ket\Psi_{ABE}$ is a purification of $\rho_{AB}$: every extension of $\rho_{AB}^{\otimes n}$ is obtained from $\ket\Psi^{\otimes n}$ by a parameter-independent, possibly collective, channel on $E^n$, which cannot increase the accessible information of its holder (Sec.~\ref{sec:purification}).

We first state basic properties of the accessible information, useful for its later optimization:
\begin{lemma}[Data processing and classical registers]\label{lem:flags}
For a family of states $\{\rho(\btheta)\}$ let the accessible information be $\Iacc(\pi;\rho):=\sup_{\rm POVM}I_\pi(\bTheta:Z)$. The following properties hold:
\begin{enumerate}[label=(\roman*)]
    \item If $\rho(\btheta)=\Lambda(\tau(\btheta))$ for a parameter-independent channel $\Lambda$, then $\Iacc(\pi;\rho^{\otimes n})\leq\Iacc(\pi;\tau^{\otimes n})$ for every $\pi$ and $n$, and the same holds for the Holevo information.
    \item For classical--quantum states $\rho_{CQ}(\btheta)$ with a classical register $C$, $\Iacc(\pi;\rho_{CQ})=I(\bTheta:C)+\Iacc(\bTheta|C)$, where in the last term the POVM on $Q$ may depend on $C$.
    \item If $\tau(\btheta)=\sum_aq_a\proj a\otimes\tau_a(\btheta)$ with probabilities $q_a$ independent of $\btheta$, then $\Iacc(\pi;\tau)=\sum_aq_a\Iacc(\pi;\tau_a)$.
\end{enumerate}
\end{lemma}
\begin{proof}
(i) For a POVM $\{F_z\}$ on the output, $\{(\Lambda^{\otimes n})^*(F_z)\}$ is a POVM on the input with the same statistics. (ii) Any measurement can be implemented by reading the classical register and measuring the corresponding quantum block, and retaining the register cannot decrease the information; the chain rule gives the claim. (iii) follows from (ii): the flag carries no information, the conditional prior is $\pi$ in every block, and the blocks can be optimized separately.
\end{proof}

\subsection{The flagged ensemble}\label{sec:reference}

Let $p\equiv p_{AB}(a,\bb)$ be a probability distribution of a binary flag $a\in\{0,1\}$ and of $\bb\in\{0,1\}^m$, with marginal $p_A(a)$ and conditional $p_{B|A}(\bb|a)$, as in the main text: the flag will be the outcome of a measurement of Alice's qubit. We call \emph{flagged ensemble} of $p$ the family of states of a classical flag and $m$ qubits
\begin{equation}\label{eq:reference}
 \tau_p(\btheta):=\sum_{a=0,1}p_A(a)\,\proj a\otimes\proj{\chi_a(\btheta)},\qquad
 \ket{\chi_a(\btheta)}:=\sum_{\bb}\sqrt{p_{B|A}(\bb|a)}\,e^{i\bb\cdot\btheta}\ket{\bb}.
\end{equation}
It dominates what any receiver holding the Bobs' qubits and the purification can have, with a distribution that is given by the check data:
\begin{lemma}[Flag domination]\label{lem:flag}
Let $\ket\Psi_{ABE}$ purify $\rho_{AB}$, let $\{\ket a\}_{a=0,1}$ be an orthonormal basis of Alice's qubit and
\begin{equation}\label{eq:sigma_b}
 p_{AB}(a,\bb):=\bra{a,\bb}\rho_{AB}\ket{a,\bb}=\bra a\cst{\bb}\ket a,\qquad\cst{\bb}:={}_B\!\bra{\bb}\rho_{AB}\ket{\bb}_B,
\end{equation}
where $\cst{\bb}$ is the unnormalized state of Alice's qubit conditional on the outcomes $\bb$ of a $\sigma_z$ measurement of the Bobs. There is a parameter-independent channel $\cD$ such that $U(\btheta)\rho_{BE}U(\btheta)^\dagger=\cD(\tau_p(\btheta))$ for all $\btheta$. If moreover all the $\cst{\bb}$ are diagonal in the basis $\{\ket a\}$, there is also a parameter-independent channel $\cD'$ with $\tau_p(\btheta)=\cD'(U(\btheta)\rho_{BE}U(\btheta)^\dagger)$, i.e., the two families are equivalent.
\end{lemma}
\begin{proof}
Expand $\ket\Psi=\sum_{a,\bb}\sqrt{p_{AB}(a,\bb)}\ket a_A\ket{\bb}_B\ket{e_{a,\bb}}_E$, with unit vectors $\ket{e_{a,\bb}}$ that need not be orthogonal. For each $a$ the map $V_a\ket{\bb}:=\ket{\bb}_B\ket{e_{a,\bb}}_E$ is an isometry, because of the orthogonality of the $B$ factors, and $\cD(\cX):=\sum_aV_a\bra a\cX\ket aV_a^\dagger$ is a channel. Tracing out $A$ in the basis $\{\ket a\}$ and using that $U(\btheta)$ is diagonal,
\begin{equation}\mck{\mcN{22}}\label{eq:reference_proof}
 U(\btheta)\rho_{BE}U(\btheta)^\dagger=\sum_ap_A(a)\,V_a\proj{\chi_a(\btheta)}V_a^\dagger=\cD(\tau_p(\btheta)).
\end{equation}
Moreover $\sqrt{p_{AB}(a,\bb)p_{AB}(a',\bb)}\,\braket{e_{a',\bb}}{e_{a,\bb}}=\bra a\cst{\bb}\ket{a'}$. If this vanishes for $a\neq a'$ and every $\bb$, the ranges of $V_0$ and $V_1$ are orthogonal, and $\cD'$ measures to which of them the state belongs, writes the result in the flag and applies $V_a^\dagger$.
\end{proof}
In words, the holder of $BE$ is told in addition the outcome $a$ of a measurement of Alice's qubit, which makes its state pure; when the $\cst{\bb}$ commute it could have learned $a$ by itself. By Lemma~\ref{lem:flags}(i), its accessible information is then at most $\Iacc(\pi;\tau_p^{\otimes n})$, which we now evaluate for a generic distribution $p$. The basis $\{\ket a\}$ is arbitrary: every choice gives an upper bound, which can therefore be optimized over the basis of Alice's qubit, as mentioned in the main text; when the $\cst{\bb}$ commute, their common eigenbasis is optimal, because it gives an equality.

\paragraph*{Compression of $n$ rounds.} Let $G_a(\bz):=\sum_{\bb}p_{B|A}(\bb|a)\,\bz^{\bb}$ be the generating functions of the two conditional distributions, and let $P_{k,p}$ be the distribution on $\{0,\ldots,n\}^m$ of the sum of $k$ independent variables drawn from $p_{B|A}(\cdot|0)$ and $n-k$ from $p_{B|A}(\cdot|1)$,
\begin{equation}\mck{\mcN{21}}\label{eq:Pk}
 \sum_{\bell}P_{k,p}(\bell)\,\bz^{\bell}=G_0(\bz)^kG_1(\bz)^{n-k},\qquad
 \ket{\zeta_{k,p}(\btheta)}:=\sum_{\bell\in\{0,\ldots,n\}^m}\sqrt{P_{k,p}(\bell)}\,e^{i\bell\cdot\btheta}\ket{\bell}.
\end{equation}
Here $k$ is the number of flags $a=0$ and $\bell$ are the excitation counts of the $m$ qubits in the $n$ rounds. For $m=1$, $P_{k,p}={\rm Bin}(k,p_{B|A}(1|0))*{\rm Bin}(n-k,p_{B|A}(1|1))$ is the law of the number of outcomes $b=1$ in the $n$ rounds, as in the main text.

\begin{proposition}[Exact compression]\label{prop:compression}
For every prior and every $n$,
\begin{equation}\mck{\mcN{21}}\label{eq:compression}
 \Iacc\bigl(\pi;\tau_p^{\otimes n}\bigr)=\sum_{k=0}^n\binom nkp_A(0)^kp_A(1)^{n-k}\,\Iacc\bigl(\pi;\proj{\zeta_{k,p}(\btheta)}\bigr),
\end{equation}
which is the accessible information of the ensemble $\{\pi(\btheta),\sum_k{\rm Bin}(k;n,p_A(0))\proj k\otimes\proj{\zeta_{k,p}(\btheta)}\}$; every block has dimension at most $(n+1)^m$.
\end{proposition}
\begin{proof}
By Lemma~\ref{lem:flags}(iii) the flag string can be read first; conditionally on it the state is $\bigotimes_i\ket{\chi_{a_i}(\btheta)}$, and strings with the same number $k$ of flags $a_i=0$ are related by a permutation. Expanding the product in the $\sigma_z$ basis, the terms with total $\bell=\sum_i\bb_i$ acquire the same phase $e^{i\bell\cdot\btheta}$, belong to orthogonal subspaces for different $\bell$, and have squared norm $P_{k,p}(\bell)$. A parameter-independent isometry maps the normalized component of each sector to $\ket{\bell}$, and its inverse recovers the original family on its support, so that the accessible information is preserved.
\end{proof}

\paragraph*{Holevo bound.} For a prior $\pi$ let $\hat\pi_{\br}:=\int e^{i\br\cdot\btheta}\pi(d\btheta)$, $\br\in\Z^m$. The average state of the $k$-th block is
\begin{equation}\mck{\mcN{24}}\label{eq:Bmatrix}
 \bar\zeta_{k,p,\pi}:=\int\pi(d\btheta)\proj{\zeta_{k,p}(\btheta)},\qquad[\bar\zeta_{k,p,\pi}]_{\bell\bell'}=\sqrt{P_{k,p}(\bell)P_{k,p}(\bell')}\;\hat\pi_{\bell-\bell'}.
\end{equation}
\begin{proposition}[Holevo bounds of the flagged ensemble]\label{thm:hierarchy}
For every prior $\pi$ and every $n\geq1$, $\Iacc(\pi;\tau_p^{\otimes n})\leq\chi_\pi(p)\leq\chi_{\rm unif}(p)$, where
\begin{equation}\mck{\mcN{24}}\label{eq:chi_defs}
 \chi_\pi(p):=\sum_{k=0}^n\binom nkp_A(0)^kp_A(1)^{n-k}\,S\bigl(\bar\zeta_{k,p,\pi}\bigr),\qquad
 \chi_{\rm unif}(p)=\sum_{k=0}^n\binom nkp_A(0)^kp_A(1)^{n-k}\,H\bigl(P_{k,p}\bigr)
\end{equation}
are the Holevo information of $\{\pi,\tau_p^{\otimes n}\}$ and its value for the uniform prior.
\end{proposition}
\begin{proof}
Apply the Holevo bound~\cite{HolevoBound1973} to each block of \eqref{eq:compression}: the signals are pure, so the Holevo quantity is the entropy of the average state. For the second inequality, let $\Delta$ be the complete dephasing in the basis $\{\ket{\bell}\}$. Since $\hat\pi_{\bzero}=1$, $\Delta(\bar\zeta_{k,p,\pi})={\rm diag}(P_{k,p})$, which is the average state for the uniform prior, $\hat\pi_{\br}=\delta_{\br,\bzero}$; dephasing is unital and cannot decrease the entropy~\cite{Wehrl1978}.
\end{proof}
The prior enters \eqref{eq:Bmatrix} through its Fourier coefficients: a localized prior preserves the coherences between charge sectors, a broad one suppresses them (e.g., $\hat\pi_r=e^{ir\theta_0}e^{-r^2\sigma^2/2}$ for a wrapped Gaussian), and the uniform prior removes them. The uniform prior is extremal at the level of the Holevo quantity only: the same ordering of the accessible information does not follow.

\paragraph*{Uniform prior: covariant lower bound.}
For a uniform prior the Holevo bound can be complemented from below. Each block of \eqref{eq:compression} is the orbit of $\ket{\zeta_{k,p}(\bzero)}$ under the representation $U_{\btheta}=\sum_{\bell}e^{i\bell\cdot\btheta}\proj{\bell}$ of $U(1)^m$, and the optimal POVM can be taken covariant~\cite{Davies1978IT,HolevoCovariant1979,Decker2009IT}. An optimal covariant measurement is in general specified by several seeds; we evaluate the simplest one, with the single rank-one \emph{standard seed},
\begin{equation}\label{eq:standard_povm}
 E(d\bphi)=\frac{d\bphi}{(2\pi)^m}\proj{e_{\bphi}},\qquad\ket{e_{\bphi}}=\sum_{\bell\in\{0,\ldots,n\}^m}e^{i\bell\cdot\bphi}\ket{\bell},
\end{equation}
applied after reading the flag count $k$.

\begin{proposition}[Covariant lower bound]\label{prop:cov}
The POVM \eqref{eq:standard_povm} on $\ket{\zeta_{k,p}(\btheta)}$ returns $\bphi$ with density $f_{k,p}(\bphi-\btheta)$, where
\begin{equation}\mck{\mcN{25}}\label{eq:f_cov}
 f_{k,p}(\bdelta):=\frac1{(2\pi)^m}\Bigl|\sum_{\bell}\sqrt{P_{k,p}(\bell)}\,e^{i\bell\cdot\bdelta}\Bigr|^2,\qquad\bdelta\in[-\pi,\pi)^m,
\end{equation}
and for the uniform prior its information is $I^{\rm cov}_k(p)=\int f_{k,p}\log[(2\pi)^mf_{k,p}]\,d\bdelta$. Hence
\begin{equation}\mck{\mcN{25}}\label{eq:cov_sandwich}
 \cJ^{\rm cov}(p):=\sum_{k=0}^n\binom nkp_A(0)^kp_A(1)^{n-k}\,I^{\rm cov}_k(p)\;\leq\;\Iacc\bigl({\rm unif};\tau_p^{\otimes n}\bigr)\;\leq\;\chi_{\rm unif}(p).
\end{equation}
\end{proposition}
\begin{proof}
The outcome density is $|\braket{e_{\bphi}}{\zeta_{k,p}(\btheta)}|^2/(2\pi)^m=f_{k,p}(\bphi-\btheta)$, since $f_{k,p}$ is even. For uniform $\bTheta$ the marginal of the outcome is uniform, whence the information; averaging over $k$ gives a measurement on the ensemble of Proposition~\ref{prop:compression}.
\end{proof}
Propositions~\ref{thm:hierarchy} and~\ref{prop:cov} hold block by block: $I^{\rm cov}_k(p)\leq\Iacc\bigl({\rm unif};\proj{\zeta_{k,p}(\btheta)}\bigr)\leq H(P_{k,p})$, which for $m=1$ is \MTeqQubit\ of the main text, where $I^{\rm cov}_k(p)$ is denoted by $I_{\rm cov}({\rm unif};\ket{\zeta_{k,p}(\theta)})$.

Numerically, $P_{k,p}$ is obtained by evaluating $G_0^kG_1^{n-k}$ on a grid of roots of unity and inverting the discrete Fourier transform, and $I^{\rm cov}_k$ from a discrete Fourier transform of $\sqrt{P_{k,p}}$ on a grid finer than $2n+1$ points per phase, for which the periodic quadrature converges rapidly.

\paragraph*{Alice's information and privacy ratio.} In both examples Alice's information comes from a parity fringe: the product $w=\pm1$ of the outcomes of Alice and of the Bobs in an estimation round has the law
\begin{equation}\label{eq:parity}
 P(w|\btheta)=\frac12\bigl[1+w\,t\cos\vartheta(\btheta)\bigr],
\end{equation}
with a visibility $t\in[0,1]$ and a phase $\vartheta(\btheta)$ that is uniform on the circle under the prior. Then $I(\bTheta:W^n)=H(W^n)-nH(W|\bTheta)$ and, with $q_{n,k}$ the probability of $k$ outcomes $w=+1$ in $n$ rounds,
\begin{equation}\mck{\mcN{20}}\label{eq:IA_closed}
\begin{gathered}
 I(\bTheta:W^n)=A_n(t):=-\sum_{k=0}^nq_{n,k}\log\frac{q_{n,k}}{\binom nk}-n\,\bar H(t),\\
 \bar H(t):=\int_0^{2\pi}\frac{d\vartheta}{2\pi}h_2\Bigl(\frac{1+t\cos\vartheta}{2}\Bigr)=\sqrt{1-t^2}-1+\log\frac{4}{1+\sqrt{1-t^2}},
\end{gathered}
\end{equation}
\begin{equation}\mck{\mcN{20}}\label{eq:qnk}
 q_{n,k}=\binom nk2^{-n}\sum_{i=0}^k\sum_{j=0}^{n-k}\binom ki\binom{n-k}j(-1)^j\,t^{i+j}M_{i+j},\qquad M_{2r}=\binom{2r}r4^{-r},\quad M_{2r+1}=0,
\end{equation}
where $h_2$ is the binary entropy and $M_r$ are the moments of $\cos\vartheta$. For the uniform prior, Alice's information $A_n(t)$ and a receiver whose ensemble is the flagged one of $p$, the factor $\exp[\frac2d(I_A-\Iacc)]$ of Theorem~\ref{thm:privacy}, with $d=m$, is
\begin{equation}\label{eq:Rq}
 {\cal R}_q:=\exp\Bigl[\frac2m\Bigl(A_n(t)-\Iacc\bigl({\rm unif};\tau_p^{\otimes n}\bigr)\Bigr)\Bigr],
\end{equation}
and by Proposition~\ref{prop:cov} it is bracketed as
\begin{equation}\label{eq:R_bounds}
 {\cal R}_\chi\leq{\cal R}_q\leq{\cal R}_{\rm cov},\qquad{\cal R}_\chi:=\exp\Bigl[\frac2m\bigl(A_n(t)-\chi_{\rm unif}(p)\bigr)\Bigr],\qquad{\cal R}_{\rm cov}:=\exp\Bigl[\frac2m\bigl(A_n(t)-\cJ^{\rm cov}(p)\bigr)\Bigr].
\end{equation}
As for \eqref{eq:privband} in the CV case, the left end is an unconditional certificate and the right end is the value against the standard covariant measurement. The prefactor $\kappa_A$ of \eqref{eq:privacy} is not included: for a phase with a uniform prior on the whole circle it vanishes for $n\to\infty$, an artefact of the Euclidean error volume that is discussed after Remark~\ref{rem:kappa_limit}.

\subsection{Examples}
\subsubsection{Eavesdropper and one Bob}\label{sec:qubit_example}

This is the setting of \MTfigQubitEve\ of the main text. Here $m=1$ and Bob is honest: his public measurement is a parameter-independent channel $\mathcal M_B:B\to C$ with classical output, which includes settings chosen independently of $\theta$, and Eve's state for one round is $\rho_{CE}(\theta)=(\mathcal M_B\otimes{\rm id}_E)[U(\theta)\rho_{BE}U(\theta)^\dagger]$. The check rounds provide the $\sigma_z$-basis statistics $p_{AB}(a,b)=\bra{a,b}\rho_{AB}\ket{a,b}$, where $a,b\in\{0,1\}$ label the outcomes $(-1)^a$ and $(-1)^b$ of $\sigma_{z,A}$ and $\sigma_{z,B}$. By Lemma~\ref{lem:flag} with the $\sigma_z$ basis of Alice, $\rho_{CE}(\theta)=(\mathcal M_B\otimes{\rm id}_E)\circ\cD(\tau_p(\theta))$ when Eve holds the purification, and any other extension follows from a collective channel on $E^n$. Hence, by Lemma~\ref{lem:flags} and Proposition~\ref{thm:hierarchy}, for every prior $\pi$, every $n\geq1$ and every collective attack with $\sigma_z$ statistics $p$,
\begin{equation}\label{eq:hierarchy}
 \Iacc_E(\Theta|C^n)\;\lab{a}{\leq}\;\Iacc_E(\Theta)\;\lab{b}{\leq}\;\Iacc\bigl(\pi;\tau_p^{\otimes n}\bigr)\;\lab{c}{\leq}\;\chi_\pi(p)\;\lab{d}{\leq}\;\chi_{\rm unif}(p),
\end{equation}
with \labref{a} Lemma~\ref{lem:flags}(ii), \labref{b} Lemmas~\ref{lem:flag} and~\ref{lem:flags}(i), and \labref{c}, \labref{d} Proposition~\ref{thm:hierarchy}. Here $\Iacc_E(\Theta)=I(\Theta:C^n)+\Iacc_E(\Theta|C^n)$ is her total information \eqref{eq:IaccU}, denoted by $\Iacc_{E,n}$ in the main text. The flagged ensemble is here a virtual enlargement of Eve's experiment: she is told Alice's $\sigma_z$ outcome, which is invisible after tracing out $A$, and she is given Bob's qubit before its measurement. The bound is nevertheless attained:
\begin{mainprop}[Attainability]\label{thm:reference}
If Bob performs an equatorial projective measurement, with any known, phase-independent choice of basis, then for every prior and every $n$ the first two inequalities in \eqref{eq:hierarchy} are saturated by the twirled state $\rho^{\rm d}_{AB}=\sum_{a,b}p_{AB}(a,b)\proj{a,b}$ with a purifying Eve.
\inwords{The flagged ensemble is not only an upper bound: when Bob measures in the equatorial plane, a concrete attack gives Eve exactly this ensemble, so that the first two inequalities of \eqref{eq:hierarchy} cannot be improved from the $\sigma_z$ statistics alone.}
\end{mainprop}
\begin{proof}
Take $\ket{D_p}=\sum_{a,b}\sqrt{p_{AB}(a,b)}\ket{a,b}_{AB}\ket{a,b}_E$ with orthonormal Eve labels. Bob projects on $(\ket0+y\,e^{i\beta}\ket1)/\sqrt2$, $y=\pm1$, whose overlaps with the $\sigma_z$ eigenstates have modulus $2^{-1/2}$ and known phases $\epsilon_{y,\beta}(b)$. The unnormalized post-measurement vector of $AE$ is
\begin{equation}\mck{\mcN{23}}\label{eq:postAE}
 2^{-1/2}\sum_{a,b}\sqrt{p_{AB}(a,b)}\;\epsilon_{y,\beta}(b)\,e^{ib\theta}\,\ket a_A\ket{a,b}_E;
\end{equation}
its norm is independent of $\theta$, so the public record is parameter independent, and after tracing out $A$ and removing the known phases with a diagonal unitary, Eve holds exactly $\tau_p(\theta)$. Total and conditional information then coincide.
\end{proof}
By Proposition~\ref{prop:compression}, the value $\Iacc(\pi;\tau_p^{\otimes n})$ attained in this way is the expression of $\Iacc_{E,n}$ given in the main text.

In the main text Alice and Bob measure equatorial observables. For an angle $\gamma$ let $\sigma_\gamma:=\cos\gamma\,\sigma_x+\sin\gamma\,\sigma_y$: in an estimation round Alice measures $\sigma_{\alpha,A}$ and Bob measures $\sigma_{\beta,B}$ after the encoding, which is equivalent to measuring $\sigma_{\beta-\theta,B}$ on the unencoded state. Expanding each projector as $(\1+oO)/2$, with $o$ the outcome and $O$ the measured observable, the law of the outcomes $x,y$ is $\frac14[1+x\langle\sigma_{\alpha,A}\rangle+y\langle\sigma_{\beta-\theta,B}\rangle+xy\,C(\theta)]$, with $C(\theta):=\langle\sigma_{\alpha,A}\sigma_{\beta-\theta,B}\rangle$ and the expectations taken on the unencoded state. We assume that the local equatorial means vanish, as measured in the check rounds: then Bob's record is uniform and parameter independent, the parity $w=xy$ is a sufficient statistic, and the information entering \eqref{eq:privacy} is $I_A=I(\Theta:X^n|Y^n)=I(\Theta:W^n)$. We also assume that the correlators $\langle\sigma_{x,A}\sigma_{x,B}\rangle$ and $\langle\sigma_{y,A}\sigma_{y,B}\rangle$ have modulus $t_*$ and that the mixed ones vanish, so that matched rounds, where both parties measure $\sigma_x$ or both measure $\sigma_y$, have, up to a relabelling of the outcomes, the law \eqref{eq:parity} with $t=t_*$ and $\vartheta=\theta$, and $I_A=A_n(t_*)$ for the uniform prior. This fringe fixes only $\cos\theta$; non-matched rounds, where one party measures $\sigma_x$ and the other $\sigma_y$, have a fringe proportional to $\sin\theta$, which removes the ambiguity on the sign of $\theta$ but not the artefact in $\kappa_A$ mentioned above. Finally, we take unbiased $\sigma_z$ outcomes with $t_z=\langle\sigma_{z,A}\sigma_{z,B}\rangle$, i.e.,
\begin{equation}\mck{\mcA{13}}\label{eq:p_eve}
 p_{AB}(a,b)=\frac{1+(-1)^{a+b}\,t_z}4,\qquad p_A(a)=\frac12,\qquad p_{B|A}(1|a)=\frac{1-(-1)^at_z}2,
\end{equation}
so that $P_{k,p}={\rm Bin}(k,\frac{1-t_z}2)*{\rm Bin}(n-k,\frac{1+t_z}2)$. By \eqref{eq:hierarchy} and Proposition~\ref{thm:reference}, for every collective attack compatible with these data the factor $\exp[2(I_A-\Iacc_E(\Theta|C^n))]$ of \eqref{eq:privacy} is at least ${\cal R}_q$ of \eqref{eq:Rq}, with $m=1$, $t=t_*$ and the distribution \eqref{eq:p_eve}, and this value is attained. The two ends of \eqref{eq:R_bounds} are the dashed and solid curves of \MTfigQubitEve\ of the main text, where $n=100$ and $t_z\in[-1,-0.8]$, a range in which the positivity constraint $t_z\leq1-2t_*$ of a Bell-diagonal state with $t_x=t_y=t_*$ holds for all the plotted $t_*\leq0.9$.

\subsubsection{Two untrusted Bobs}\label{sec:bobs_qubit}

This is the setting of \MTfigQubitBobs\ of the main text. Here $m=2$, $\bb=(b_1,b_2)$, and, as in \eqref{eq:monotone_U}, we bound the information of the Bobs by granting their coalition the purifying system of $\ket\Psi_{ABE}$, independently in each round, so that the receiver holds $[U(\btheta)\rho_{BE}U(\btheta)^\dagger]^{\otimes n}$, with total accessible information $\Iacc_{BE}(\bTheta)$. Here $\rho_{AB}$ is the state characterized by the check rounds, in which the Bobs follow the protocol. We assume that they return vanishing single-qubit means and the correlators
\begin{equation}\mck{\mcA{12}\\\mcN{26}}\label{eq:table}
\begin{aligned}
 &\langle\sigma_{z,1}\sigma_{z,2}\rangle=s,\qquad\langle\sigma_{x,A}\sigma_{z,j}\rangle=\langle\sigma_{y,A}\sigma_{z,j}\rangle=q/\sqrt2,\qquad\langle\sigma_{z,A}\sigma_{z,j}\rangle=0,\\
 &\langle\sigma_{x,A}\sigma_{z,1}\sigma_{z,2}\rangle=\langle\sigma_{y,A}\sigma_{z,1}\sigma_{z,2}\rangle=\langle\sigma_{z,A}\sigma_{z,1}\sigma_{z,2}\rangle=0,\\
 &\langle\sigma_{z,A}\sigma_{x,1}\sigma_{x,2}\rangle=-\langle\sigma_{z,A}\sigma_{y,1}\sigma_{y,2}\rangle=v,\qquad\langle\sigma_{z,A}\sigma_{x,1}\sigma_{y,2}\rangle=\langle\sigma_{z,A}\sigma_{y,1}\sigma_{x,2}\rangle=0,
\end{aligned}
\end{equation}
with $j=1,2$, all other correlators being unspecified. This is the list referred to in the main text, with the vanishing correlators written out. The first two lines contain all the correlators with $\1$ or $\sigma_z$ on each Bob: together with the single-qubit means they fix the operators $\cst{\bb}$ of \eqref{eq:sigma_b}, hence the ensemble of the coalition. The third line contains the correlators with $\sigma_x$ or $\sigma_y$ on both Bobs that fix Alice's fringe in an honest run. Let $\sigma_{\pi/4,A}=(\sigma_{x,A}+\sigma_{y,A})/\sqrt2$, in the notation of Sec.~\ref{sec:qubit_example}, with eigenstates $\sigma_{\pi/4,A}\ket{q_a}=(-1)^a\ket{q_a}$, $a\in\{0,1\}$, and $\ket{q_1}=\sigma_{z,A}\ket{q_0}$. The ideal resource, $s=q=v=1$, is the GHZ state $(\ket{q_0}\ket{00}+\ket{q_1}\ket{11})/\sqrt2$, which encodes only $\theta_1+\theta_2$.

\begin{mainprop}[Two untrusted Bobs]\label{prop:table}
(i) The data \eqref{eq:table} are compatible with a state if and only if $-1\leq s\leq1$, $|q|\leq(1+s)/2$ and $|v|\leq(1+s)/2$.
(ii) For every compatible state the operators \eqref{eq:sigma_b} commute,
\begin{equation}\mck{\mcA{12}}\label{eq:sigma_table}
 8\cst{\bb}=(1+sz_1z_2)\1+q(z_1+z_2)\,\sigma_{\pi/4,A},\qquad z_j=(-1)^{b_j},
\end{equation}
so that the ensemble of the receiver is equivalent to the flagged ensemble of
\begin{equation}\mck{\mcA{12}}\label{eq:p_bobs}
\begin{gathered}
 p_{AB}(a,\bb)=\frac{1+sz_1z_2+(-1)^aq(z_1+z_2)}8,\qquad p_A(a)=\frac12,\\
 G_a(x,y)=\frac{1+s+2(-1)^aq+(1-s)(x+y)+\bigl(1+s-2(-1)^aq\bigr)xy}4,
\end{gathered}
\end{equation}
where the flag $a\in\{0,1\}$ labels the eigenvalue $(-1)^a$ of $\sigma_{\pi/4,A}$: $\Iacc_{BE}(\bTheta)=\Iacc(\pi;\tau_p^{\otimes n})$ for every prior and every $n$, independently of $v$ and of the unspecified correlators.
(iii) If Alice measures $\sigma_{z,A}$ and the Bobs $\sigma_{x,1},\sigma_{x,2}$, the product $w$ of the three outcomes has the law \eqref{eq:parity} with $t=v$ and $\vartheta=\theta_1+\theta_2$ for every compatible state, so that for the uniform prior Alice's total information obeys $I(\bTheta:X^n,Y^n)\geq A_n(v)$.
\inwords{The check data \eqref{eq:table} fix the ensemble of a coalition of the two Bobs with the purification: it is the flagged ensemble of \eqref{eq:p_bobs}, whatever the value of the unspecified correlators, while Alice's information is at least that of a parity fringe of visibility $v$.}
\end{mainprop}
\begin{proof}
(ii) Expanding the projectors of the Bobs as $\proj{b_j}=(\1+z_j\sigma_{z,j})/2$, $8\cst{\bb}$ is the sum over $i\in\{0,x,y,z\}$, with $\sigma_{0,A}:=\1$, of $\sigma_{i,A}$ times $\langle\sigma_{i,A}\rangle+z_1\langle\sigma_{i,A}\sigma_{z,1}\rangle+z_2\langle\sigma_{i,A}\sigma_{z,2}\rangle+z_1z_2\langle\sigma_{i,A}\sigma_{z,1}\sigma_{z,2}\rangle$, which for \eqref{eq:table} is \eqref{eq:sigma_table}; the rest is Lemma~\ref{lem:flag} with the eigenbasis $\{\ket{q_a}\}$ of $\sigma_{\pi/4,A}$ and Lemma~\ref{lem:flags}(i). 
(i) Necessity: by \eqref{eq:sigma_table}, $\cst{00},\cst{11}$ have eigenvalues $(1+s\pm2q)/8$ and $\cst{01}=\cst{10}=(1-s)\1/8$; moreover $O:=\sigma_{z,A}\otimes(\sigma_{x,1}\sigma_{x,2}-\sigma_{y,1}\sigma_{y,2})/2$ has eigenvalues $\pm1$ on the even-parity subspace of the Bobs, with projector $P_{\rm e}=(\1+\sigma_{z,1}\sigma_{z,2})/2$, and vanishes on the odd one, so that $|\langle O\rangle|=|v|\leq\langle P_{\rm e}\rangle=(1+s)/2$. Sufficiency: for $s>-1$, in the Bob basis $(00,11,01,10)$ let $\mathsf A:=[(1+s)\1+2q\,\sigma_{\pi/4,A}]/8$, $\lambda:=2v/(1+s)$, and take the block matrix with even block $\bigl(\begin{smallmatrix}\mathsf A&\lambda\mathsf A\sigma_{z,A}\\\lambda\sigma_{z,A}\mathsf A&\sigma_{z,A}\mathsf A\sigma_{z,A}\end{smallmatrix}\bigr)$ and odd block $\frac{1-s}8\1\oplus\frac{1-s}8\1$. The even block is unitarily equivalent to $\bigl(\begin{smallmatrix}\mathsf A&\lambda\mathsf A\\\lambda\mathsf A&\mathsf A\end{smallmatrix}\bigr)\simeq(1+\lambda)\mathsf A\oplus(1-\lambda)\mathsf A\succeq0$; the matrix has unit trace and reproduces \eqref{eq:table}; for $s=-1$ the odd blocks alone suffice. This state only proves feasibility, and it is not the only compatible one. (iii) $\langle\sigma_{z,A}\otimes U(\btheta)^\dagger\sigma_{x,1}\sigma_{x,2}U(\btheta)\rangle=v(\cos\theta_1\cos\theta_2-\sin\theta_1\sin\theta_2)$, the parity is a function of the records, and $\theta_1+\theta_2$ is uniform on the circle.
\end{proof}
Hence, for every compatible resource, the factor $\exp[I(\bTheta:X^n,Y^n)-\Iacc_{BE}(\bTheta)]$ of Theorem~\ref{thm:privacy} is at least ${\cal R}_q$ of \eqref{eq:Rq}, with $m=2$, $t=v$ and the distribution \eqref{eq:p_bobs}. The two ends of \eqref{eq:R_bounds} are the dashed and solid curves of \MTfigQubitBobs\ of the main text, plotted for $n=100$ and $v=q$ versus $s\geq2q-1$.

Two points may help to compare this example with the main text. First, the flag $a$ is not an outcome that Alice has to produce: the bound of Lemma~\ref{lem:flag} holds for every basis of her qubit, and the eigenbasis of $\sigma_{\pi/4,A}$ is the one for which it is an equality. This is the optimization over Alice's measurement basis mentioned in the main text; her actual measurement in an honest run, $\sigma_{z,A}$, enters only through the fringe of Proposition~\ref{prop:table}(iii). Second, Alice's fringe carries information on $\theta_1+\theta_2$ only, the function that the network is designed to estimate, whereas the coalition may measure both phases: ${\cal R}_q$ compares the total informations on $\bTheta=(\theta_1,\theta_2)$, with $d=2$, and by Lemma~\ref{lem:difference}, i.e., \MTeqDiff\ of the main text, it bounds from below the error volume of the coalition on the two phases, in units of the entropy power left to Alice.

\section{Machine checks}\label{sec:checks}

The closed-form expressions of Secs.~\ref{sec:cv} and~\ref{sec:qubit}, and a few identities of Secs.~\ref{sec:general} and~\ref{sec:asymptotics}, have been checked by computer. The scripts are available at \repoURL; the command \texttt{python run\_all.py} runs all of them in a few seconds and reproduces Table~\ref{tab:checks}. Two kinds of check are used, and they should not be confused:
\begin{itemize}
\item \textsf{\textcolor{symC}{\ding{51}\,A$k$} (symbolic)}: the expression is a rational identity in its parameters, possibly after squaring or after an explicit parametrization, and it is verified exactly with a computer-algebra system. This is a proof of the identity.
\item \textsf{\textcolor{numC}{\ding{51}\,N$k$} (numerical)}: the identity or inequality is tested in floating point on random instances with a fixed seed, including the boundaries of the physical region. This is evidence, not proof. Where an explicit purification is needed, the one of Sec.~\ref{sec:cv_tools} is built numerically, and purification independence is tested by applying random Gaussian unitaries to the purifying modes.
\end{itemize}
A mark in the margin of an equation refers to the corresponding row of Table~\ref{tab:checks} and certifies only what that row describes. \emph{What is not machine-checked:} every analytic step, i.e., exchanges of limits, continuity and uniformity arguments, and the applicability of the theorems cited from the literature (Theorems~\ref{thm:continuity}, \ref{thm:extremality} and~\ref{thm:asymptotic}, Lemmas~\ref{lem:div} and~\ref{prop:acc_limit}, the GMO statements of Remarks~\ref{rem:GMO_abc} and~\ref{rem:GMO_BE}), and every statement without a mark. The optimality parts of Theorems~\ref{thm:abc} and~\ref{thm:IG_BE} are proved in the text; checks N7 and N8 only confirm that no Gaussian measurement found by random sampling or by numerical optimisation exceeds the closed forms.

\begin{heretab}
\caption{Machine checks. A$k$: symbolic (exact); N$k$: numerical (random instances).}\label{tab:checks}
\small
\begin{tabular}{@{}p{0.8cm}p{3.3cm}p{8.6cm}p{4.5cm}@{}}
\toprule
\textbf{Id} & \textbf{Covers} & \textbf{What is checked} & \textbf{Script::function} \\
\midrule
\chkrow{A1}{\eqref{eq:abc_ids}}{the three identities expressing the physicality and separability conditions through $\xi$}{\texttt{check\_cv\_symbolic.py::a1}}\\
\chkrow{A2}{\eqref{eq:abc_invariants}}{symplectic invariants of $\Gamma(a,b,c)$; the three expressions of $\det(\Gamma+i\Omega)$; $\nu_2=1$ for pure loss, $\nu_1=1$ for quantum-limited amplification}{\texttt{check\_cv\_symbolic.py::a2}}\\
\chkrow{A3}{\eqref{eq:k_def}}{loss and amplifier decomposition: $k_1+k_2-k_3=1$, output variance $b$, correlation $c$}{\texttt{check\_cv\_symbolic.py::a3}}\\
\chkrow{A4}{\eqref{eq:phi_def}, \eqref{eq:exact_xi0}}{the two forms of $\varphi(\mu)$ (partial fractions), the case $a=1$, and $\varphi(1)$ for pure loss}{\texttt{check\_cv\_symbolic.py::a4}}\\
\chkrow{A5}{\eqref{eq:IA_abc}}{Alice's precision for the standard form: $b+1-c^2/(a+1)=2+\tau\xi$}{\texttt{check\_cv\_symbolic.py::a5}}\\
\chkrow{A6}{\eqref{eq:r_s}, \eqref{eq:u_def}, \eqref{eq:GEB}}{the polynomial $r_s$ of Eve's spectra, its factorisation at $s=1$ with root $-u$, and the coefficient of the average CM}{\texttt{check\_cv\_symbolic.py::a6}}\\
\chkrow{A7}{\eqref{eq:cubic}, \eqref{eq:pq_phi}}{the cubic $p(\nu)$ of the untrusted Bob's average state and its factorisation at $a=1$}{\texttt{check\_cv\_symbolic.py::a7}}\\
\chkrow{A8}{\eqref{eq:xstar}, \eqref{eq:Iacc_boundary}, \eqref{eq:Fx}}{algebra of $x_\star$: quadratic equation, discriminant $=\det(\Gamma+i\Omega)$, $f=\det(\Gamma_x-T_\vartheta)$, values on the boundary}{\texttt{check\_cv\_symbolic.py::a8}}\\
\chkrow{A9}{\eqref{eq:u_opt}, \eqref{eq:F_homodyne}, \eqref{eq:IG_BE}}{matched-filter weights: commutator $=-\varphi'/2$, signal $w=\varphi/2$, noise $=\varphi/2$; $\mu_\star$ and $\varphi^\star$ for $a=1$}{\texttt{check\_cv\_symbolic.py::a9}}\\
\chkrow{A10}{\eqref{eq:balanced}, \eqref{eq:minus_sector}, \eqref{eq:IA_balanced}}{two Bobs: beam-splitter congruence of the exchange-symmetric CM; the $-$ sector}{\texttt{check\_cv\_symbolic.py::a10}}\\
\chkrow{A11}{\eqref{eq:schur_sandwich}}{Schur complements of the optimality proof: $x(\mu)+\mu=(1-\mu^2)/\varsigma(\mu)$; a TMSV has constant $x(\mu)$}{\texttt{check\_cv\_symbolic.py::a11}}\\
\chkrow{A12}{\eqref{eq:table}, \eqref{eq:sigma_table}, \eqref{eq:p_bobs}}{two untrusted Bobs: an explicit state reproduces the correlators; $\cst{\bb}$, $p_{AB}(a,\bb)$, $G_a$ and the parity fringe $v\cos(\theta_1+\theta_2)$}{\texttt{check\_qubit.py::a12}}\\
\chkrow{A13}{\eqref{eq:p_eve}}{eavesdropper: Bell-diagonal data, positivity $t_z\leq1-2t_*$, conditional $\sigma_z$ statistics, equatorial fringe}{\texttt{check\_qubit.py::a13}}\\
\chkrow{N1}{\eqref{eq:resolvent}}{purification-independent resolvent on random multi-mode pure states, real and complex $\mu$}{\texttt{check\_cv\_numeric.py::n1}}\\
\bottomrule
\end{tabular}
\end{heretab}

\begin{heretab}
{\small TABLE~\ref{tab:checks} (continued).}\par\smallskip
\small
\begin{tabular}{@{}p{0.8cm}p{3.3cm}p{8.6cm}p{4.5cm}@{}}
\toprule
\textbf{Id} & \textbf{Covers} & \textbf{What is checked} & \textbf{Script::function} \\
\midrule
\chkrow{N2}{\eqref{eq:normal_form}, \eqref{eq:k_def}}{explicit purification: reproduces $\Gamma(a,b,c)$, is pure, and has the three-copy normal form}{\texttt{check\_cv\_numeric.py::n2}}\\
\chkrow{N3}{\eqref{eq:phi_blocks}, \eqref{eq:det_identity}}{eigenvalues of $[(\Gamma_S+i\mu\Omega)^{-1}]_B$ and the determinant identity, for two different purifications}{\texttt{check\_cv\_numeric.py::n3}}\\
\chkrow{N4}{\eqref{eq:r_s}, \eqref{eq:u_def}, \eqref{eq:chiE_abc}, \eqref{eq:GEB}}{Eve: symplectic spectra of $\Gamma_{E|B}$ and $\bar\Gamma_E$, and $\chi_E$, against the purification}{\texttt{check\_cv\_numeric.py::n4}}\\
\chkrow{N5}{\eqref{eq:cubic}, \eqref{eq:viete}, \eqref{eq:chiBE_explicit}}{untrusted Bob: spectrum of $\bar\Gamma_S$ against the roots of the cubic; trigonometric root formula; $\chi_{BE}$}{\texttt{check\_cv\_numeric.py::n5}}\\
\chkrow{N6}{\eqref{eq:xstar}, \eqref{eq:IG_abc}}{$x_\star=\sup_\mu x(\mu)$; the TMSV of local variance $x_\star$ is below $\Gamma$ and no less entangled one is}{\texttt{check\_cv\_numeric.py::n6}}\\
\chkrow{N7}{\eqref{eq:price_all}, \eqref{eq:price_eve}}{price lemma on random seeds: $\Tr F\leq\varphi^\star$ (any seed) and $\Tr F\leq2/(x_\star+1)$ (seeds $\1_B\oplus M_E$)}{\texttt{check\_cv\_numeric.py::n7}}\\
\chkrow{N8}{\eqref{eq:IG_BE}, \eqref{eq:IG_abc}}{numerical optimisation over pure Gaussian seeds approaches, and never exceeds, the two closed forms}{\texttt{check\_cv\_numeric.py::n8}}\\
\chkrow{N9}{\eqref{eq:qxqp}, \eqref{eq:F_homodyne}, \eqref{eq:u_opt}}{achievability for the untrusted Bob: commuting collective quadratures with precision $\varphi^\star/2$, including $\mu_\star=\pm1$ and $a=1$}{\texttt{check\_cv\_numeric.py::n9}}\\
\chkrow{N10}{\eqref{eq:Jsplit}, \eqref{eq:Mdefs}}{decoupling lemma for Gaussian measurements: information of $(Y_{\mathsf H},Z)$ computed directly against public term plus conditional term}{\texttt{check\_cv\_numeric.py::n10}}\\
\chkrow{N11}{\eqref{eq:LG_steering}}{steering form: public plus conditional term against $I_{\rm het}(\gamma_B)$, with $\gamma\in\cC(\Gamma)$, for random Gaussian measurements of Eve}{\texttt{check\_cv\_numeric.py::n11}}\\
\chkrow{N12}{\eqref{eq:WA}, \eqref{eq:IA_het}}{Alice: $F_A$ is the Bobs' block of $(\Gamma+\1)^{-1}$; posterior covariance for the Gaussian source; $N(\btheta)/V_A^{\rm lin}=e^{I_A^{\rm het}/m}$}{\texttt{check\_cv\_numeric.py::n12}}\\
\chkrow{N13}{\eqref{eq:privband}, \eqref{eq:privband_bobs}}{sanity of the sandwich: Gaussian value $\leq$ Holevo bound for both receivers; $\varphi^\star\geq2/(x_\star+1)$}{\texttt{check\_cv\_numeric.py::n13}}\\
\chkrow{N14}{\eqref{eq:isotropic}}{isotropic-prior lemma: the two inequalities on random precision matrices}{\texttt{check\_cv\_numeric.py::n14}}\\
\chkrow{N15}{\eqref{eq:Gamma_abc}}{standard form: $\Gamma+i\Omega\succeq0$ iff the stated bound on $c^2$; $\Gamma\succeq\1$ iff PPT iff $\xi\geq2$}{\texttt{check\_cv\_numeric.py::n15}}\\
\bottomrule
\end{tabular}
\end{heretab}

\begin{heretab}
{\small TABLE~\ref{tab:checks} (continued).}\par\smallskip
\small
\begin{tabular}{@{}p{0.8cm}p{3.3cm}p{8.6cm}p{4.5cm}@{}}
\toprule
\textbf{Id} & \textbf{Covers} & \textbf{What is checked} & \textbf{Script::function} \\
\midrule
\chkrow{N16}{\eqref{eq:Iacc_boundary}}{boundary: Eve holds one mode, thermal of variance $u$, displaced by a multiple of $\btheta$ or $\sigma_z\btheta$; heterodyne detection reaches the Gaussian optimum}{\texttt{check\_cv\_numeric.py::n16}}\\
\chkrow{N17}{\eqref{eq:kappa_exact}}{toy model (Beta prior, binomial data): $\kappa_A=e^{-2\Delta_A}$ with $\Delta_A$ by quadrature; both terms non-negative}{\texttt{check\_general.py::n17}}\\
\chkrow{N18}{\eqref{eq:kappa_infty}}{same toy model: $\kappa_A\to\kappa_\infty$ as $n$ grows (finite-$n$ evidence, $n\leq10^5$)}{\texttt{check\_general.py::n18}}\\
\chkrow{N19}{\eqref{eq:variational}}{$\det(\Sigma)^{1/d}=\frac1d\min_{\det W=1}\Tr[W\Sigma]$: equality at the stated $W$, inequality on random $W$}{\texttt{check\_general.py::n19}}\\
\chkrow{N20}{\eqref{eq:IA_closed}, \eqref{eq:qnk}}{closed forms of $\bar H(t)$ and $q_{n,k}$ against quadrature; $A_n(t)$ against the mutual information computed directly}{\texttt{check\_qubit.py::n20}}\\
\chkrow{N21}{\eqref{eq:Pk}, \eqref{eq:compression}}{exact compression: the $n$-round product states and $\ket{\zeta_{k,p}}$ have the same Gram matrix; sector weights $=P_{k,p}$}{\texttt{check\_qubit.py::n21}}\\
\chkrow{N22}{\eqref{eq:reference_proof}}{flag domination: $U\rho_{BE}U^\dagger=\cD(\tau_p(\btheta))$ for random purifications; orthogonal ranges when the $\cst{\bb}$ commute}{\texttt{check\_qubit.py::n22}}\\
\chkrow{N23}{\eqref{eq:postAE}}{attainability: after Bob's equatorial measurement Eve holds exactly $\tau_p(\theta)$; the public record is $\theta$-independent}{\texttt{check\_qubit.py::n23}}\\
\chkrow{N24}{\eqref{eq:Bmatrix}, \eqref{eq:chi_defs}}{average block state for a wrapped-Gaussian prior against quadrature; its entropy is at most $H(P_{k,p})$}{\texttt{check\_qubit.py::n24}}\\
\chkrow{N25}{\eqref{eq:f_cov}, \eqref{eq:cov_sandwich}}{covariant measurement: outcome density $f_{k,p}$, its normalisation, and $I^{\rm cov}_k\leq H(P_{k,p})$, for $m=1,2$}{\texttt{check\_qubit.py::n25}}\\
\chkrow{N26}{\eqref{eq:table}}{two untrusted Bobs: the explicit state is positive exactly for $|q|,|v|\leq(1+s)/2$}{\texttt{check\_qubit.py::n26}}\\
\bottomrule
\end{tabular}
\end{heretab}

\end{document}